\documentclass[11pt]{article}
\usepackage[utf8]{inputenc}
\usepackage{amsmath}
\usepackage{tikz}
\usetikzlibrary{arrows.meta,positioning,calc}
\usepackage{placeins}
\usepackage{forest}
\usepackage{float}
\usepackage{xcolor}
\usepackage{authblk}
\usepackage{amssymb}
\usepackage[english]{babel}
\usepackage{setspace}
\usepackage{hyperref}
\IfFileExists{apacite.sty}{%
    \usepackage{apacite}%
}{%
    \usepackage[round,authoryear]{natbib}%
    \let\citeA\citet
    \let\cite\citep
    \setlength{\bibsep}{1pt}%
}
\usepackage{ragged2e}
\usepackage{enumerate}
\usepackage{enumitem}
\usepackage{authblk}
\usepackage{graphicx}
\usepackage{geometry}
\usepackage{pifont}
\usepackage{subcaption}
\usepackage{booktabs}
\usepackage{xcolor}
\usepackage{multirow}
\usepackage{array}
\hypersetup{colorlinks=true,linkcolor=blue,anchorcolor=blue,citecolor=blue}
\usepackage{caption}
\usepackage[titles]{tocloft}
\newtheorem{example}{Example}

\newtheorem{remark}{Remark}
\newtheorem{theorem}{Theorem}
\newtheorem{lemma}{Lemma}
\newtheorem{proposition}{Proposition}

\newtheorem{assumption}{Assumption}
\newtheorem{corollary}{Corollary}
\newcommand{\s}{\mathbf{s}}
\newcommand{\e}{\mathbf{e}}

\newcommand{\x}{\mathbf{x}}

\newcommand{\M}{\mathbf{M}}

\newcommand{\R}{\mathbb{R}}
\newcommand{\1}{\mathbf{1}}

\newcommand{\F}{\mathcal F_S(\varepsilon_0,M_S,\rho_S)}

\newcommand{\cv}{\operatorname{cv}}

\renewcommand{\P}{\mathbb{P}}
\renewcommand{\r}{\mathbf{r}}

\newcommand{\E}{\mathbb{E}}

\newcommand{\sdDA}{\widehat{\mathrm{sd}}_{\mathrm{DA}}}

\newcommand{\za}{z_{1-\alpha/2}}

\newcommand{\Sn}{\mathcal S_n}
\newcommand{\Dn}{\mathcal D_n}
\newcommand{\sdind}{\widehat{\mathrm{sd}}_{\mathrm{ind}}}
\newcommand{\cube}{[-1,1]^d}
\newcommand{\bu}{\mathbf{u}}

\newcommand{\y}{\mathbf{y}}
\newcommand{\mnDA}{m_n^{\mathrm{DA}}}
\newcommand{\lnDA}{l_n^{\mathrm{DA}}}
\newcommand{\snDA}{s_n^{\mathrm{DA}}}
\newcommand{\rnDA}{r_n^{\mathrm{DA}}}
\newcommand{\Leb}{\mathrm{Leb}}
\newcommand{\Nrate}{n^{\frac{2S}{2S+d}}}

\title{Valid Spatial Regression Discontinuity Inference\\ without Modeling Spatial Dependence and Regional Shock\thanks{I gratefully thank participants of the panel data theory session during the 2026 European Winter Meeting of the Econometric Society for their valuable comments on this paper and for helpful discussions. All remaining errors are my own. I also acknowledge the financial support by German Research Foundation (DFG) \textit{Debiased/ double machine learning under non-standard settings} (555312726).}}
\author[1]{Zihao Yuan}
\affil[1]{University of Hamburg}
\date{}

\begin{document}
\maketitle
\addtocontents{toc}{\protect\setcounter{tocdepth}{-1}}
\begin{abstract}
A long-standing debate in persistence studies concerns how to model spatial dependence for reliable inference. Different choices of spatial standard errors can lead to markedly different conclusions about the statistical significance of the same estimate. I first offer a new perspective on this debate in the context of spatial regression discontinuity designs (RDDs) by establishing a unified impossibility result for the approaches to inference at the center of the debate. A single regional shock suffices to generate a trilemma of conventional approaches, even when all other errors are independent and Gaussian. More specifically, an interval calibrated by the law of its own studentized estimator cannot be local, non-trivial and valid at the same time. I therefore propose a validity recovery procedure that resolves this trilemma. The procedure provides \textit{insurance} for conventional confidence intervals, including robust bias-corrected (RBC) intervals constructed under the assumptions of independence and no shocks. Under a mild variance condition that requires no distance metric, it restores their asymptotic validity without modeling spatial dependence or regional shocks. I derive the optimal choice of the key tuning parameters and establish the corresponding coverage guarantees. I also show that modeling dependence can improve coverage even when the resulting standard error is inconsistent. Modeling dependence thus becomes a boost rather than a necessity. In simulations, validity recovery brings the coverage of RBC intervals much closer to the nominal level with both independence-based and dependence-aware standard errors. With a spatial HAC standard error, the recovered interval is also close in length to the oracle interval. Without adopting a new inferential framework, researchers can retain their preferred estimator and obtain these coverage guarantees simply by applying validity recovery to the confidence interval they would otherwise report.
\end{abstract}

\newpage
\section{Introduction}
\label{sec 1}

A large literature in economics, political science and development economics links events from decades or centuries ago to outcomes measured today \cite{acemoglu2001colonial,nunn2008long,voigtlander2012persecution}. This literature is often called persistence studies. Many of its most credible findings come from spatial regression discontinuity designs (SRDD), which compare places inside and outside a historical boundary. A prominent example comes from economic history. The mining mita was a forced-labour system that the Spanish imposed in Peru and Bolivia between 1573 and 1812. \citeA{dell2010persistent} compares places on the two sides of its boundary and finds that household consumption today is lower inside the boundary. Other boundary designs of this kind use the frontier between the historical Dai Viet state and the Khmer empire \cite{dell2018historical}, national borders that partition ethnic homelands in Africa \cite{michalopoulos2014national}, and the boundaries of colonial concessions in the Congo Free State \cite{lowes2021concessions}. In all of them the treatment is assigned by location, and identification rests on the continuity of everything else across the border \cite{keele2015geographic,cattaneo2025location}. However, valid inference in such designs with spatially correlated outcomes and regional random shocks remains an open problem in causal inference.

In this paper, we address a central question in the long-standing debate on persistence studies (reviewed below). Can a suitable choice of spatial standard errors and critical values deliver valid inference under spatial dependence and regional shocks? Working with a standard nonparametric SRDD model, we establish a unified impossibility result for the approaches to inference at the center of this debate. The result reveals a trilemma of endogenous calibration. An interval calibrated by the law of its own estimator cannot be local, non-trivial and valid under regional shocks at the same time. We develop a procedure that escapes this trilemma at a cost in precision and establish the inevitability of this cost. We focus on pointwise inference at given boundary points, such as key towns, cities or crossings on the border, which are often the objects of substantive interest.

The \textit{first difficulty} is \textit{modeling complex spatial dependence}, and the debate on persistence studies turns on exactly this point. \citeA{kelly2019standard} shows that regressing one spatial noise series on another produces severely inflated $t$-statistics. \citeA{kelly2020understanding} reruns 25 published persistence studies with three simple checks against spatial trends, and the mita boundary design of \citeA{dell2010persistent} is one of them. For this design, Kelly makes two points. First, consumption changes strongly from north to south, and this gradient alone can produce the difference across the boundary. Second, the sampled households are clustered in towns that lie close to each other, so the standard errors originally reported are much too small. \citeA{conley2025standard} recommend adding a low-dimensional spatial basis to the regression and computing standard errors from a small number of large clusters. Of the 30 persistence studies they examine, few approach conventional significance after these corrections. \citeA{voth2021persistence} surveys the same literature, concludes that persistence is real and questions the validity of these critiques. The two sides disagree about how spatial dependence should be modeled, including the level at which standard errors are clustered, the kernel and the bandwidth of a spatial HAC estimator \cite{conley1999gmm}, and the spatial trends to be removed. These choices change the conclusions. \citeA{kelly2021persistence} notes that different standard-error adjustments give markedly different estimates for the same spatial regression. \citeA{lehner2026bandwidth} shows that spatial HAC standard errors can first rise and then fall as the bandwidth grows. \citeA{muller2024spatial} show that strongly persistent spatial processes can produce spuriously significant results even with spatial HAC or cluster-robust standard errors.

The \textit{second difficulty} is \textit{the existence of random shocks}. Between a historical treatment and a modern outcome lie decades or centuries of random shocks, including wars, epidemics, famines, migrations and later regional policies. Such shocks rarely hit isolated places. They hit a province, a river valley, a metropolitan area, or a set of places linked by trade, migration or ownership \cite{conley2002socio}. They are few and can be large, and they are shared by the units closest to the border. These are precisely the units that drive the location-based estimator of the jump at a boundary point.

The two difficulties are closely related. A single regional shock suffices to expose a common limitation of the various approaches to modeling spatial dependence. Consider a shock shared by the treated units in the estimation window, and suppose that all other errors are independent and Gaussian. The shock enters the estimator with its full weight and is not averaged out, no matter how many units the window contains. Yet it shifts the fitted regression on the treated side by a constant and leaves every residual unchanged. Within the window, it is indistinguishable from a slightly different regression function. Every standard error built from these residuals is therefore computed as if the shock were absent. This holds for consistent spatial HAC and cluster-robust estimators and equally for the fixed-smoothing and large-cluster methods that dispense with consistency \cite{kiefer2005new,bester2011inference,ibragimov2010t}. Section~\ref{sec 2} shows that a shock that vanishes at the convergence rate of the estimator already suffices to generate the impossibility.

Existing methods for boundary discontinuity designs assume independent observations. \citeA{cattaneo2025location} develop location-based local polynomial estimators and robust bias-corrected inference for boundary discontinuity designs under independent and identically distributed observations (their Assumption 1(i)). In their Section 8.5, they note that these estimators can in principle be combined with cluster-robust or spatially robust covariance estimators when the dependence structure is known or can be consistently approximated. They regard dependence-robust inference for these designs as an important direction for future work. Robust bias correction addresses the smoothing bias, but the two difficulties above concern the calibration of the interval under dependence. These issues remain even after perfect bias correction, and Section \ref{sec 2} works in exactly this setting.

\paragraph{Contribution} We first establish the limits of endogenous calibration under regional shocks. We then develop validity recovery, which can be viewed as a mapping (see \eqref{eq VR mapping}). It takes as input the anchor, the confidence interval constructed under the assumptions of independence and no shocks, and returns a valid interval that preserves the baseline estimator, bandwidth and standard error of the anchor. In this sense, validity recovery is insurance for the anchor. More specifically, our contributions are as follows.
\begin{itemize}
    \item \textbf{A unified impossibility result and the trilemma of endogenous calibration.} Section~\ref{sec 2} shows that ignoring a regional shock leads to undercoverage at every nominal level, even when the bias is corrected perfectly and the variance of all other errors is known (Proposition~\ref{prop ignore GRD}). Nor can the shock be estimated from the data that local inference uses (Proposition~\ref{prop window GRD}). More generally, consider any \textit{window-residual-based} interval whose radius shrinks at the estimator's convergence rate. Whether its critical values come from a Gaussian limit, fixed-smoothing asymptotics, a few large clusters, or the bootstrap, a Gaussian regional shock of sufficiently large but fixed strength can drive its coverage arbitrarily close to zero (Theorems~\ref{th endogenous GRD} and~\ref{th standard rate}). Corollary~\ref{cor trivial} goes further. A local, endogenously calibrated interval that is asymptotically valid for every fixed strength of a Gaussian regional shock must be trivially wide even in the absence of the shock. Corollary~\ref{cor trilemma} then reveals the \textit{trilemma of endogenous calibration}. Locality, non-triviality and validity are pairwise compatible, but no endogenously calibrated interval can satisfy all three simultaneously.

    \item \textbf{Validity recovery and its unavoidable cost.} The recovered interval is local, non-trivial and asymptotically valid. Theorem~\ref{th 1 GRD} shows that, with a diverging factor $\sqrt{l_n}$ in its radius relative to the anchor, the recovered interval attains asymptotic coverage of $1-\alpha$ uniformly over the class of regression functions, without modeling spatial dependence or regional shocks. Validity recovery requires no choice of cluster level, spatial covariance kernel or spatial bandwidth, and it does not require the dependence to decay with geographic distance. It therefore covers the widely used spatial autoregressive models, whose weight matrices can be asymmetric and built on economic distances. Conversely, Theorem~\ref{th inevitability} shows that, in Example~\ref{ex shock GRD} with a continuously distributed shock, validity of the recovered interval for every fixed shock strength requires $l_n\to\infty$.

    \item \textbf{Recovery of the optimal rate and finite-sample protection.} Section~\ref{sec ln selection} shows that a constant can replace $l_n$ under a restriction on a single second moment and an arbitrarily small fixed coverage tolerance $\gamma>0$. We derive the optimal constant $l^*(\alpha,\gamma)$ that guarantees asymptotic coverage of at least $1-\alpha-\gamma$ (Theorem~\ref{th ln selection}) and, if the studentizer is bounded in probability, also recovers the $S$-optimal rate (Remark~\ref{rem rate recovery}). Section~\ref{sec 4} studies small noise injection. Reducing the variance of the injected Gaussian noise stabilizes the center without changing the length of the interval. At every sample size, this reduction also widens the range of estimation errors for which coverage conditional on the data is at least $1-\alpha$ (Theorem~\ref{th small noise}). With $l^*(\alpha,\gamma)$ fixed, Theorem~\ref{th small ln} shows how far the noise variance can be reduced while preserving the asymptotic coverage guarantee of $1-\alpha-\gamma$. Both tuning parameters can be computed once from $\alpha$ and $\gamma$ alone.

    \item \textbf{The role of modeling dependence.} Modeling the dependence remains available, but its role changes. Theorem~\ref{prop DA GRD} and Corollary~\ref{corollary DA GRD} show that a dependence-aware standard error, such as a spatial HAC or a cluster-robust estimator, raises the coverage for all sufficiently large samples whenever it lowers the limiting second moment of the standardized estimation error, even when it is inconsistent. Section~\ref{sec 5} reports simulations under spatial correlation of increasing strength and under regional shocks, with two findings. First, with a spatial HAC standard error, applying validity recovery to the anchor brings its coverage close to the nominal level in all settings, whereas the anchor alone, with the same estimator, bandwidth and standard error, stays far below it. Second, the average length of the recovered interval is close to that of the oracle interval computed from the exact distribution.
\end{itemize}

For \textit{persistence studies}, these results have a direct implication. Much of the debate has concerned which model of spatial dependence delivers reliable inference. Our impossibility result identifies a common limitation of the competing approaches, even in a simple nonparametric model with a single regional shock. Validity recovery allows the researcher to conduct valid inference without settling these modeling choices. It keeps the estimator, the bandwidth and the standard error that applied work already computes, and it remains valid under the regional shocks that separate a historical treatment from a modern outcome. It thus provides \textit{insurance} against misspecification of the dependence structure and the existence of shocks. Modeling dependence and shocks is therefore no longer a necessity but a boost.

\paragraph{Related literature} Our setting is similar to that of \citeA{cattaneo2025location}. Their location-based methods use the bivariate location directly, and the parallel distance-based methods of \citeA{cattaneo2026distance} use the distance to the boundary as a scalar score. In their review, \citeA{cattaneo2025theory} recommend location-based methods as the most robust and general approach, since higher-order bias reduction with distance-based methods requires a smooth boundary. See also \citeA{keele2015geographic} and, for robust bias correction, \citeA{calonico2014robust,calonico2018effect,calonico2022coverage}. Validity recovery combines the exogenous Gaussian randomization of data fission \cite{leiner2025data} with a basic property of the folded normal distribution \cite{donoho1994statistical}. Spatial dependence in econometrics is surveyed in \citeA{anselin1988spatial}. See \citeA{kelejian1998generalized,kelejian2007hac} and \citeA{lee2004asymptotic} for spatial autoregressions and spatial HAC estimation, \citeA{jenish2009central,jenish2012spatial} for limit theory for random fields, \citeA{kojevnikov2021limit} for network dependence, and \citeA{mackinnon2023cluster}, \citeA{bester2011inference}, \citeA{ibragimov2010t} and \citeA{shimizu2025nonparametric} for clustered data. Nonparametric regression with spatial data under increasing-domain or stochastic sampling designs is studied by \citeA{hallin2004local}, \citeA{lahiri2003central}, \citeA{lahiri2006resampling}, \citeA{kurisu2019nonparametric,kurisu2022nonparametric} and \citeA{kurisu2024local}, among others. \citeA{muller2022spatial,muller2023spatial} construct spatial-correlation-robust tests for means and regression coefficients from a worst-case correlation model. Our problem differs in that only the units near the boundary point matter, and our approach does not model the correlation at all.

\paragraph{Notation} Throughout, for a vector $\bu\in\R^d$, $\|\bu\|$ is the Euclidean norm, and $B(\s,r)$ is the closed Euclidean ball with center $\s$ and radius $r$. $\Leb$ denotes the Lebesgue measure and $v_d:=\Leb(B(\mathbf 0,1))$. For a matrix $\M$, $\|\M\|$ is the spectral norm and $\lambda_{\min}(\M)$, $\lambda_{\max}(\M)$ are the extreme eigenvalues of a symmetric $\M$. $\Phi$ and $\phi$ are the standard normal distribution function and density, $z_{1-\alpha/2}=\Phi^{-1}(1-\alpha/2)$, and $\cv_{1-\alpha}(t)$ is the $(1-\alpha)$-quantile of the folded normal distribution $|N(t,1)|$, $t\geq0$.

\filbreak
\section{Impossibilities Arising from Regional Shocks}
\label{sec 2}

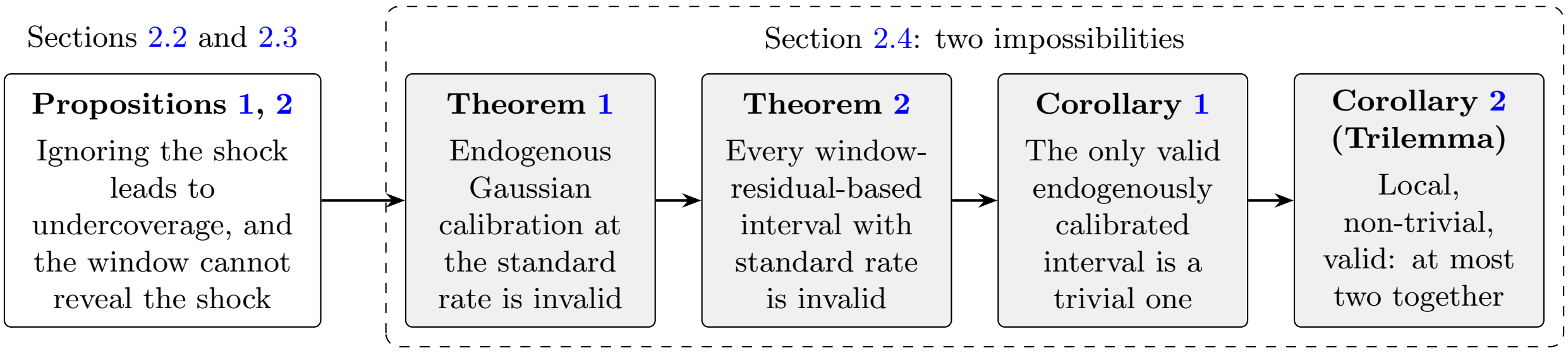
\begin{figure}[H]
\centering
\begin{tikzpicture}[
    box/.style={draw,rounded corners=2pt,align=center,font=\footnotesize,text width=2.4cm,minimum height=2.65cm,inner sep=3pt},
    arr/.style={-{Stealth[length=2mm]},thick}
]
\node[box,text width=3.1cm] (p1) at (0,0) {\textbf{Propositions~\ref{prop ignore GRD},~\ref{prop window GRD}}\\[3pt] Ignoring the shock\\ leads to\\ \mbox{undercoverage}, and\\ the window cannot\\ reveal the shock};
\node[box,fill=gray!12] (t1) at (3.85,0) {\textbf{Theorem~\ref{th endogenous GRD}}\\[3pt] Endogenous Gaussian calibration at the standard rate is invalid};
\node[box,fill=gray!12] (t2) at (6.95,0) {\textbf{Theorem~\ref{th standard rate}}\\[3pt] Every window-residual-based interval with standard rate is invalid};
\node[box,fill=gray!12] (c1) at (10.05,0) {\textbf{Corollary~\ref{cor trivial}}\\[3pt] The only valid endogenously calibrated interval is a trivial one};
\node[box,fill=gray!12] (tr) at (13.15,0) {\textbf{Corollary~\ref{cor trilemma}}\\ \textbf{(Trilemma)}\\[3pt] Local,\\ \mbox{non-trivial},\\ valid: at most\\ two together};
\draw[arr] (p1) -- (t1);
\draw[arr] (t1) -- (t2);
\draw[arr] (t2) -- (c1);
\draw[arr] (c1) -- (tr);
\node[font=\footnotesize,above=4pt of p1] {Sections~\ref{sec 2.1} and~\ref{sec 2.2}};
\draw[dashed,rounded corners=4pt] ($(t1.south west)+(-0.2,-0.2)$) rectangle ($(tr.north east)+(0.2,0.7)$);
\node[font=\footnotesize,anchor=north] at ($(t2.north)!0.5!(c1.north)+(0,0.62)$) {Section~\ref{sec two impossibilities}: two impossibilities};
\end{tikzpicture}
\caption{Structure of Section~\ref{sec 2}.}
\label{fig sec2}
\end{figure}

Section~\ref{sec 2} shows the bottlenecks of conventional approaches when regional shocks occur in spatial regression discontinuity inference. First, we define the following four terms.
\begin{itemize}
    \item \textbf{Standard rate.} The radius of an interval is of the \textit{standard rate} if it shrinks at the convergence rate of the RDD estimator.
    \item \textbf{Endogenous calibration.} An interval is \textit{calibrated endogenously} if it is centered at the estimator and its critical values are computed from the local residuals and approximate the law of the estimator itself, through weak convergence or resampling.
    \item \textbf{Trivial/non-trivial interval.} An interval of nominal level $1-\alpha$ is called a \textit{trivial interval} if, with limiting probability at least $1-\alpha$, its radius exceeds every fixed multiple of the order of the error of its center. Conversely, an interval is called \textit{non-trivial} if its radius is of the same order as the error of its center. For an interval centered at the RDD estimator, this order is the standard rate.
    \item \textbf{Window-based/window-residual-based intervals} An \textit{window-based interval} means it is centered at an RDD estimator and its endpoints depend only on the sampling locations, the responses of units within the window determined by the bandwidth, and independent auxiliary randomness. We further call it \textit{window-residual-based} if these responses enter the calibration only through the residuals from the local polynomial fits.
\end{itemize}
Figure~\ref{fig sec2} shows the structure of this section.

\subsection{Model setting}
\label{sec model}

Let $\s_1,\ldots,\s_n$ denote the sampling locations, expressed in rescaled coordinates on $\cube$. We observe $\Dn:=\{(\s_i,Y_i)\}_{i=1}^n$ with
\begin{align}
\label{model GRD}
    Y_i=m_1(\s_i)\1[\s_i\in A]+m_2(\s_i)\1[\s_i\in A^c]+e_i,\qquad i=1,\ldots,n,
\end{align}
where $A\subset\cube$ is the treated region and $A^c:=\cube\setminus A$. We suppress the dependence of $e_i=e_{in}$ on $n$: the errors form a triangular array whose dependence across units is not modeled. For a given boundary point $\s_0\in\partial A$, the target parameter is
\begin{align}
\label{eq theta GRD}
    \theta(\s_0):=\lim_{\s\to\s_0,\ \s\in A}m_1(\s)-\lim_{\s\to\s_0,\ \s\in A^c}m_2(\s).
\end{align}
In the sharp design of \citeA{cattaneo2025location}, $\theta(\s_0)$ is their boundary average treatment effect curve evaluated at $\s_0$, $\E[Y_i(1)-Y_i(0)\mid\s_i=\s_0]$, where $Y_i(1)$ and $Y_i(0)$ are the potential outcomes under treatment and control. We write $f:=(m_1,m_2)$ and suppress the dependence of $\theta(\s_0)$ on $f$.

\begin{assumption}[Stochastic sampling]
\label{as design GRD}
We impose the following assumptions on the location sampling process.
\begin{itemize}
    \item[(i)] $\s_1,\ldots,\s_n$ are independent and identically distributed with a Lebesgue density $f_{\s}$ on $\cube$ such that $0<c_{\s}\leq f_{\s}(\s)\leq C_{\s}<\infty$ for all $\s\in\cube$.
    \item[(ii)] Unit $i$ is located at the physical coordinates $\lambda_n\s_i$, where $\lambda_n\to\infty$ and $n/\lambda_n^d\to C_\lambda\in(0,\infty)$.
    \item[(iii)] $\E[e_i\mid\Sn]=0$ almost surely for every $i\leq n$, where $\Sn:=\sigma(\s_1,\ldots,\s_n)$.
\end{itemize}
\end{assumption}
Assumption \ref{as design GRD} is the stochastic sampling design that is widely used for spatial data observed at irregularly spaced locations. In statistics, \citeA{lahiri2003central} and \citeA{lahiri2006resampling} develop limit theory and resampling methods under this design, and \citeA{kurisu2022nonparametric} and \citeA{kurisu2024local} use it for nonparametric and local polynomial regression with spatial data. In econometrics, the spatial correlation robust inference of \citeA{muller2022spatial} likewise treats the locations as independent draws from a sampling density. Point (ii) is the pure increasing-domain case of this design. The sampling density in physical units stays bounded, so a physical neighbourhood of fixed size contains a bounded number of units on average. A rescaled window of radius $h$, by contrast, contains of order $nh^d$ units. The constant $C_\lambda$ is unknown and is never used in implementation. Point (ii) enters only the shock example of this section and the primitive conditions of Section \ref{sec D2 sufficient}. The rescaling is a device for the asymptotics. In implementation, the locations and the bandwidth are measured in the same physical units, and the estimator and all intervals in this paper do not depend on $\lambda_n$. Equivalently, in the formulation of \citeA{kurisu2022nonparametric} and \citeA{kurisu2024local}, the physical sites are $\lambda_n\s_i$, the regression functions are evaluated at the physical sites divided by $\lambda_n$, and the treated region in physical units is $\lambda_nA$. Point (iii) holds whenever the errors are built from mean-zero random elements that are independent of the locations. This remains true when the locations determine how these elements enter the errors, and hence how the errors depend on each other. This covers Example \ref{ex shock GRD} below, the random fields of Proposition \ref{prop shocks} and the spatial autoregression of Example \ref{ex SAR}. Conditionally on $\Sn$, the sample is a fixed design. Unless stated otherwise, $\P$ and $\E$ refer to the joint law of the locations and the errors, together with the injected noise of Section \ref{sec 3}.

Under the $S$th-order smoothness condition of Assumption \ref{as smoothness GRD} below, we estimate $\theta(\s_0)$ directly by separate local polynomial regressions of order $S\geq1$ on the two sides of the border, with a kernel $K$ and a bandwidth $h>0$. The conditions on $K$ and on the boundary are collected in Assumption \ref{as geometry GRD} below. This estimator is closely related to the robust bias-corrected estimator of \citeA{cattaneo2025location}. Their estimator combines a local polynomial point estimator of order $p$ with a bias correction based on a local polynomial of order $p+1$, and $\rho$ denotes the ratio of the bandwidth of the point estimator to that of the bias correction. When $S=p+1$ and $\rho=1$, the two estimators are algebraically identical. In essence, robust bias correction moves undersmoothing from the order-$p$ fit to the order-$(p+1)$ fit: the bandwidth chosen for the former undersmooths the latter. Let $\r_S(\bu)$ collect all monomials $\bu^{\mathbf k}$ with $|\mathbf k|\leq S$, starting with the constant term, let $N_S$ denote its dimension, and let $\e_0\in\R^{N_S}$ select the constant term. Write $\bu_i:=(\s_i-\s_0)/h$, $A_1:=A$ and $A_2:=A^c$. Define
\begin{align}
    \label{eq local polynomial GRD}
    \hat\theta_h&=\sum_{i=1}^n\big(L_{ih,1}(\s_0)-L_{ih,2}(\s_0)\big)Y_i=:\sum_{i=1}^nw_{ih}Y_i,\notag\\
    L_{ih,j}(\s_0)&=\frac{1}{nh^d}K(\bu_i)\1[\s_i\in A_j]\big(\e_0^{\top}S_{0,j}^{-1}\r_S(\bu_i)\big),\qquad j=1,2,\notag\\
    S_{0,j}&=\frac{1}{nh^d}\sum_{i=1}^nK(\bu_i)\1[\s_i\in A_j]\r_S(\bu_i)\r_S^\top(\bu_i),\qquad j=1,2.
\end{align}
If $S_{0,j}$ is singular, we set $L_{ih,j}(\s_0):=0$ for all $i$. By Lemma \ref{lemma weights} in the Supplemental Appendix, this happens with probability tending to zero. In addition, Lemma \ref{lemma weights} collects other properties of the weights we use. Let $\hat m_1(\cdot\,;\s_0)$ and $\hat m_2(\cdot\,;\s_0)$ denote the two fitted local polynomials, and let
\begin{align*}
    \hat e_i:=Y_i-\hat m_1(\s_i;\s_0)\1[\s_i\in A]-\hat m_2(\s_i;\s_0)\1[\s_i\in A^c]
\end{align*}
be the associated residuals.

The next two assumptions concern the boundary and the kernel, and the regression functions.

\begin{assumption}[Boundary geometry and kernel]
\label{as geometry GRD}
We impose the following assumptions on the treated region and the kernel.
\begin{itemize}
    \item[(i)] $A$ is a closed subset of $\cube$, and $\mathrm{dist}(\partial A,\partial\cube)>0$.
    \item[(ii)] $K:\R^d\to[0,\bar K]$ is Lipschitz continuous, supported in $B(\mathbf 0,1)$, and $K(\bu)\geq c_K$ for all $\|\bu\|\leq r_K$, for some fixed $\bar K,c_K,r_K>0$.
    \item[(iii)] There exist fixed $c_A,h_A>0$ such that, for all $0<h\leq h_A$,
    \begin{align*}
        \Leb\{\bu:\|\bu\|\leq r_K,\ \s_0+h\bu\in A\}\geq c_A,\qquad \Leb\{\bu:\|\bu\|\leq r_K,\ \s_0+h\bu\in A^c\}\geq c_A.
    \end{align*}
\end{itemize}
\end{assumption}
By Point (i), for small $h$ the estimation window around $\s_0$ lies inside $\cube$, so the border is the only boundary that matters. Point (iii) requires that each side of the border occupies a non-vanishing share of the rescaled window. This holds at smooth boundary points and at corners with a positive angle, and it excludes cusps. The geometry of $\partial A$ at $\s_0$ then affects the constants of the bias and of the variance but not their rates.

\begin{assumption}[Smoothness]
\label{as smoothness GRD}
For an integer $S\geq1$ and a fixed $\varepsilon_0\in(0,\mathrm{dist}(\partial A,\partial\cube))$, assume $f=(m_1,m_2)\in\F$, where
\begin{align}
\label{eq function class GRD}
\F=\Big\{&(m_1,m_2):\ \text{each } m_j \text{ admits an extension } \bar m_j \text{ to } B(\s_0,\varepsilon_0) \text{ such that}\notag\\
&\Big|\bar m_j(\s+\bu)-\sum_{|\mathbf k|\leq S}\frac{\partial^{\mathbf k}\bar m_j(\s)}{\mathbf k!}\bu^{\mathbf k}\Big|\leq M_S\|\bu\|^S\rho_S(\|\bu\|),\notag\\
&\forall\,\s,\s+\bu\in B(\s_0,\varepsilon_0),\ j=1,2\Big\}.
\end{align}
Here $M_S>0$ is a fixed constant and $\rho_S:\R_+\to\R_+$ satisfies $\lim_{\delta\to0+}\rho_S(\delta)\downarrow0$. Both $M_S$ and $\rho_S$ are independent of $f$. Only their existence is assumed, and their values are unknown.
\end{assumption}
Without loss of generality, $\rho_S$ is non-decreasing, since it can be replaced by $\delta\mapsto\sup_{0<t\leq\delta}\rho_S(t)$. The class $\F$ requires an $S$th-order Taylor expansion whose Peano-type remainder has an envelope $\rho_S$ that exists but has no specified rate. Under Assumption \ref{as smoothness GRD}, the two limits in \eqref{eq theta GRD} exist and equal $\bar m_1(\s_0)$ and $\bar m_2(\s_0)$, so $\theta(\s_0)=\bar m_1(\s_0)-\bar m_2(\s_0)$. Because $A$ is closed, $\s_0\in A$, and the first limit is also the value $m_1(\s_0)$. If each $m_j$ has an $S$-times continuously differentiable extension to a neighbourhood of $\overline{B(\s_0,\varepsilon_0)}$, as required by Assumption 1(iii) of \citeA{cattaneo2025location} with $S=p+1$, then $f$ belongs to such a class, with $\rho_S$ given by the modulus of continuity of the $S$th derivatives.

In applied work with spatial RD designs, spatial dependence is modeled as a matter of course. Standard errors are clustered at the level of administrative units or computed with a spatial HAC estimator \cite{conley1999gmm}. \citeA{conley2025standard} combine spatial basis terms with a small number of large clusters. Fixed-smoothing versions dispense with consistency and use nonstandard critical values instead \cite{kiefer2005new,bester2011inference}. All of these standard errors are computed from the residuals of the fitted model. Normalized by the effective sample size $nh^d$, the variance they are meant to capture is
\begin{align}
\label{eq Omega GRD}
\Omega_{nh}:=nh^d\,\mathrm{Var}\big(\hat\theta_h\mid\Sn\big)=nh^d\,\mathrm{Var}\Big(\sum_{i=1}^nw_{ih}e_i\,\Big|\,\Sn\Big),
\end{align}
where $w_{ih}$ are the weights of the location-based estimator in \eqref{eq local polynomial GRD} and $\Sn$ collects the locations.

\subsection{Ignoring the shock}
\label{sec 2.1}

Throughout Sections \ref{sec 2.1}--\ref{sec two impossibilities}, the smoothing bias is assumed to be corrected perfectly. Let $B_h:=\E[\hat\theta_h\mid\Sn]-\theta(\s_0)$ denote the exact conditional bias. Every interval below is placed relative to $\hat\theta_h-B_h$, so what remains is the calibration of the interval alone. Assumptions \ref{as design GRD}(i)--(ii) and \ref{as geometry GRD} hold, $h\to0$ and $nh^d\to\infty$. Let
\begin{align}
\label{eq  en'}
    \mathcal E_n':=\big\{\text{the matrices $S_{0,1}$ and $S_{0,2}$ in \eqref{eq local polynomial GRD} are invertible}\big\}.
\end{align}

Consider a class of regional shocks that may arise in persistence studies. Suppose, for instance, that the historical treatment boundary still separates two provinces. Two locations on opposite sides of the border may be arbitrarily close to each other and yet be subject to different regional policies. Even when the two provinces experience the same event, their policy responses may differ.

Suppose that, on each side of the border, the effect of the provincial policy response on outcomes has a component common to all locations within the estimation window. We model the unexpected part of this common effect as a mean-zero random variable, denoted by $\xi_{1n}$ on the treated side and by $\xi_{2n}$ on the control side. The errors can then be written as
\begin{align*}
    e_i=g_i+\xi_{1n}D_i+\xi_{2n}(1-D_i)=g_i+\xi_{2n}+(\xi_{1n}-\xi_{2n})D_i,
\end{align*}
where $D_i:=\1[\s_i\in A]$, $\s_i\in B(\s_0,h)$ and $g_i$ collects the remaining components of the error. The two regional shocks $\xi_{1n}$ and $\xi_{2n}$ may be highly correlated. On $\mathcal E_n'$ defined in \eqref{eq  en'}, the common term $\xi_{2n}$ in the last expression shifts both fitted intercepts by the same amount, leaving $\hat\theta_h$ and all local residuals unchanged. This motivates the following~example.

\begin{example}[Regional shock]
\label{ex shock GRD}
Let $f\in\F$ be fixed. Let $\{g_i\}$ be independent $N(0,\sigma^2)$ with $\sigma^2>0$, let $\zeta$ be a random variable with $\E[\zeta]=0$ and $\E[\zeta^2]=1$, and let $\Sn$, $\{g_i\}$ and $\zeta$ be mutually independent. For $c\geq0$, the outcomes follow \eqref{model GRD} with
\begin{align*}
    e_i:=g_i+\frac{c}{\sqrt{nh^d}}\,\zeta\,\1\big[\s_i\in A\cap B(\s_0,h)\big],\qquad i=1,\ldots,n.
\end{align*}
From now on,  we write $\P_{f,c}$ for the law of $\Dn$, and $c=0$ gives the model without the shock.
\end{example}
In Example~\ref{ex shock GRD}, the difference between the two regional shocks is modeled as
\begin{align*}
    \xi_{1n}-\xi_{2n}=\frac{c}{\sqrt{nh^d}}\zeta.
\end{align*}
On $\mathcal E_n'$, the weights satisfy $\sum_iw_{ih}\1[\s_i\in A\cap B(\s_0,h)]=1$. Consequently,
\begin{align*}
    \hat\theta_h-\E[\hat\theta_h\mid\Sn]=\sum_{i=1}^nw_{ih}g_i+\frac{c}{\sqrt{nh^d}}\zeta,\ 
    \Omega_{nh}=\sigma^2Q_n+c^2,\ Q_n:=nh^d\sum_{i=1}^nw_{ih}^2.
\end{align*}
The shock enters $\hat\theta_h$ in full, no matter how many units the estimation window contains. In physical units, the radius of this window is $\lambda_nh$, which tends to infinity. Let $\varrho_n:=c^2/\Omega_{nh}$ denote the share of the shock in $\Omega_{nh}$.

The factor $(nh^d)^{-1/2}$ tends to zero, but it does not make the shock asymptotically negligible. The standard error $\sigma\{Q_n/(nh^d)\}^{1/2}$ of $\hat\theta_h$ without the shock tends to zero at the same rate. The ratio of the standard deviation of the shock to this standard error is $c/(\sigma Q_n^{1/2})$ for every $n$ on $\mathcal E_n'$. By Proposition \ref{prop ignore GRD}(i) below, this ratio and the law of $\zeta$ determine the coverage. The same scaling is standard for weak instruments \cite{staiger1997instrumental}, where a parameter shrinks at the rate of the estimation error, so its effect does not vanish in the limit. The order $(nh^d)^{-1/2}$ is the critical one. A shock of this order vanishes in the limit, so $\theta(\s_0)$ remains identified, but it still matters for inference. A shock of smaller order does not matter for inference. A shock of larger order that still tends to zero keeps $\hat\theta_h$ consistent but dominates its sampling error. A shock that does not tend to zero is confounded with $\theta(\s_0)$, and $\hat\theta_h$ is inconsistent.

Consider an interval that ignores the shock but is otherwise ideal. It knows $\sigma^2$ and uses the exact standard deviation that $\hat\theta_h$ would have without the shock, $\sigma\{Q_n/(nh^d)\}^{1/2}$. The interval is
\begin{align}
\label{eq ignore CI GRD}
    \Big[\hat\theta_h-B_h\pm z_{1-\alpha/2}\,\sigma\big\{Q_n/(nh^d)\big\}^{1/2}\Big].
\end{align}

\begin{proposition}[Ignoring a regional shock]
\label{prop ignore GRD}
Consider Example \ref{ex shock GRD} with $c>0$, and let $Z\sim N(0,1)$ be independent of $\zeta$.
\begin{itemize}
    \item[(i)] On $\mathcal E_n'$ defined in \eqref{eq  en'}, conditionally on $\Sn$, the coverage of the interval \eqref{eq ignore CI GRD} equals $\P\big(|Z+\{\varrho_n/(1-\varrho_n)\}^{1/2}\zeta|\leq z_{1-\alpha/2}\big)$, which is strictly smaller than $1-\alpha$ for every $n\geq 1$ and every fixed $\alpha\in(0,1)$.
    \item[(ii)] For every $\alpha\in(0,1)$,
    \begin{align*}
        \limsup_{n\to\infty}\P_{f,c}\big(\theta(\s_0)\in\eqref{eq ignore CI GRD}\big)\leq\P\Big(\big|Z+c\,\sigma^{-1}C_W^{-1/2}\zeta\big|\leq z_{1-\alpha/2}\Big)<1-\alpha,
    \end{align*}
    where $C_W<\infty$ is a fixed constant, depending only on $d$, $S$, $K$, $c_A$, $r_K$, $c_{\s}$ and $C_{\s}$, such that $Q_n\leq C_W$ with probability tending to one.
    \item[(iii)] If, in addition, $f_{\s}$ is continuous at $\s_0$ and $A$ coincides with a half-space in a neighbourhood of $\s_0$, then $Q_n$ converges in probability to a constant $Q\in(0,\infty)$, $\varrho_n\xrightarrow{\P}\varrho:=c^2/(\sigma^2Q+c^2)\in(0,1)$, and the coverage of \eqref{eq ignore CI GRD} converges to $\P\big(|Z+\{\varrho/(1-\varrho)\}^{1/2}\zeta|\leq z_{1-\alpha/2}\big)$.
    \item[(iv)] Parts (ii) and (iii) remain true when $\sigma\{Q_n/(nh^d)\}^{1/2}$ in \eqref{eq ignore CI GRD} is replaced by the anchor's studentizer $\sdind(nh^d)^{-1/2}$ in \eqref{eq sd ind GRD}.
\end{itemize}
\end{proposition}

The reason is simple. The interval \eqref{eq ignore CI GRD} is calibrated on $N(0,1)$, the exact law of the studentized estimator without the shock. With the shock, the studentized estimator equals this $N(0,1)$ variable plus an independent term from the shock. The interval is therefore too short at every nominal level, whatever the law of $\zeta$. For Gaussian $\zeta$ and $\varrho=1/2$, the nominal $50\%$, $90\%$, $95\%$ and $99\%$ intervals have limiting coverage $36.7\%$, $75.5\%$, $83.4\%$ and $93.1\%$. Part (iv) shows that the same undercoverage occurs when $\hat\theta_h$ is studentized by $\sdind$, the studentizer of the anchor in Section \ref{sec anchor}. In Example \ref{ex shock GRD} the errors $g_i$ are independent, so $\sdind$ is the right standard error for them and is consistent for $\sigma Q_n^{1/2}$. It still misses the shock. Section \ref{sec 2.2} shows that a better standard error built from the window would not change this.

\subsection{Unestimability}
\label{sec 2.2}

We now ask whether the shock can be estimated instead of ignored. Local inference at $\s_0$ uses the units in the estimation window $B(\s_0,h)$: the estimator, its residuals and every standard error built from them.

\begin{proposition}[A regional shock cannot be estimated from the window]
\label{prop window GRD}
 Define “window-based statistic” as a measurable function of $\Sn$ and of the window data $\{(\s_i,Y_i):\s_i\in B(\s_0,h)\}$. Consider Example \ref{ex shock GRD} with $c>0$. 
\begin{itemize}
    \item[(i)] On $\mathcal E_n'$, the shock leaves the residuals $\hat e_i$ of all units with $\s_i\in B(\s_0,h)$ unchanged. That is, these residuals stay the same when every $Y_i$ is replaced by $Y_i-c(nh^d)^{-1/2}\zeta\,\1[\s_i\in A\cap B(\s_0,h)]$. Hence every studentizer that is a function of $\Sn$ and these residuals has the same value with and without the shock.
    \item[(ii)] Conditionally on $\zeta$, the law of $\Sn$ and the window data under $\P_{f,c}$ coincides with their law under $\P_{f',0}$, where $f':=(m_1+c(nh^d)^{-1/2}\zeta,m_2)$ is evaluated at the realized value of $\zeta$ and belongs to $\F$. Consequently, if a window-based statistic $\widehat\Omega_n$ satisfies $\sup_{f\in\F}\P_{f,0}(|\widehat\Omega_n-\Omega_{nh}|>\eta)\to0$ for every $\eta>0$, then $\widehat\Omega_n-\sigma^2Q_n\xrightarrow{\P}0$ under $\P_{f,c}$, whereas $\Omega_{nh}=\sigma^2Q_n+c^2$ on $\mathcal E_n'$. In particular, no window-based statistic estimates $\Omega_{nh}$ consistently, uniformly over $\F$, both with and without the shock.
\end{itemize}
\end{proposition}

Part (i) is the mechanism. The shock moves the fitted polynomial on the treated side by a constant and leaves every residual in the window untouched. Every standard error built from these residuals is therefore computed as if there were no shock. This holds for consistent ones, such as a spatial HAC estimator or a cluster-robust estimator with a growing number of clusters, and for fixed-smoothing ones that rely on nonstandard critical values. The same holds for the group-based $t$-test of \citeA{ibragimov2010t} when each group estimate uses units in the window with a bandwidth not exceeding $h$, since every group estimate moves by the same amount.

Part (ii) extends the argument to any window-based variance estimator that is consistent without the shock, uniformly over $\F$. For each realization of $\zeta$, the shifted pair $f'$ still belongs to $\F$. The estimator therefore continues to estimate $\sigma^2Q_n$ under the shock. In Example~\ref{ex shock GRD}, $\sdind^2$ satisfies this uniform consistency condition (Step 3 in the proof of Proposition~\ref{prop ignore GRD}). For a related impossibility result on consistent long-run
variance estimation under large-cluster dependence,
see \citeA{kojevnikov2023some}.

\subsection{Two impossibilities arising from regional shocks}
\label{sec two impossibilities}

What does this imply for coverage? We ask whether any studentizer built from the local residuals can preserve endogenous Gaussian calibration under regional shocks.

\begin{theorem}[Impossible validity for endogenous Gaussian calibration]
\label{th endogenous GRD}
\leavevmode\par\nobreak\noindent In Example~\ref{ex shock GRD}, fix $f\in\F$. Let $\widehat\Omega_n>0$ be a measurable function of $\Sn$ and the residuals $\hat e_i$ for $\s_i\in B(\s_0,h)$, using the same rule for all $c\geq0$. Consider the interval
\begin{align*}
    I_n(\alpha):=\Big[\hat\theta_h-B_h\pm \za\big\{\widehat\Omega_n/(nh^d)\big\}^{1/2}\Big].
\end{align*}
Suppose that, under $\P_{f,0}$,
\begin{align*}
    \frac{(nh^d)^{1/2}\{\hat\theta_h-B_h-\theta(\s_0)\}}{\widehat\Omega_n^{1/2}}\Rightarrow N(0,1).
\end{align*}
Then, for every $\alpha\in(0,1)$, the following statements hold.
\begin{itemize}
    \item[(i)] For every law of $\zeta$ in Example~\ref{ex shock GRD} and every $\epsilon>0$, there exists a fixed $c_\epsilon>0$ such that, for every $c\geq c_\epsilon$,
    \begin{align*}
        (1-\alpha)\P(\zeta=0)\leq\limsup_{n\to\infty}\P_{f,c}\big(\theta(\s_0)\in I_n(\alpha)\big)<(1-\alpha)\P(\zeta=0)+\epsilon.
    \end{align*}
    In particular, if $\zeta\sim N(0,1)$, the upper limit is below $\epsilon$.
    \item[(ii)] If, in addition, $\widehat\Omega_n-\sigma^2Q_n\xrightarrow{\P}0$ under $\P_{f,0}$, then the bound in Proposition~\ref{prop ignore GRD}(ii) and, under its additional conditions, the limit in Proposition~\ref{prop ignore GRD}(iii) hold for $I_n(\alpha)$. In particular, for every $c>0$ and every law of $\zeta$ in Example~\ref{ex shock GRD},
    \begin{align*}
        \limsup_{n\to\infty}\P_{f,c}\big(\theta(\s_0)\in I_n(\alpha)\big)<1-\alpha.
    \end{align*}
\end{itemize}
\end{theorem}

\paragraph{Part (i). How far can coverage fall?} A standard normal limit for the studentized estimator without the shock suffices to keep the radius bounded in probability in units of $(nh^d)^{-1/2}$. In these units, the shock shifts the center by $c\zeta$ and leaves the radius unchanged. As $c$ grows, the contribution to coverage from $\zeta\neq0$ vanishes. On $\{\zeta=0\}$ the interval coincides with its no-shock counterpart, so this event contributes $(1-\alpha)\P(\zeta=0)$ in the limit. For a Gaussian shock, $\P(\zeta=0)=0$. Given any $\epsilon>0$, one can therefore choose a \emph{fixed, finite} $c$ for which the upper limit of coverage is below $\epsilon$. The shock $c\zeta/\sqrt{nh^d}$ still vanishes as $n$ grows, and $\hat\theta_h-B_h$ is exactly Gaussian conditional on $\Sn$ at every sample size. No consistency of $\widehat\Omega_n$ is needed for this conclusion.

\paragraph{Part (ii). How strong must the shock be?} If $\widehat\Omega_n$ is consistent without the shock, any fixed $c>0$ suffices, however small. On $\mathcal E_n'$, the shock raises $\Omega_{nh}$ from $\sigma^2Q_n$ to $\sigma^2Q_n+c^2$, yet $\widehat\Omega_n$ continues to estimate $\sigma^2Q_n$. The coverage of $I_n(\alpha)$ therefore differs from that of \eqref{eq ignore CI GRD} by $o(1)$. In \eqref{eq ignore CI GRD}, each nonzero realization of $\zeta$ shifts the acceptance interval for $Z$ away from zero by $c|\zeta|/(\sigma Q_n^{1/2})$ without changing its length. Every such shift strictly reduces the standard normal probability of the interval. Proposition~\ref{prop ignore GRD}(ii) shows that the loss persists asymptotically at every nominal level for every admissible law of $\zeta$.

Theorem~\ref{th endogenous GRD} restricts the calibration to the standard normal law. The next result allows any calibration computed from the residuals in the window, including the fixed-smoothing, large-cluster and bootstrap methods that use nonstandard critical values. It only requires the radius to be of the standard rate.

\begin{theorem}[Curse of the standard rate]
\label{th standard rate}
\leavevmode\par\nobreak\noindent In Example~\ref{ex shock GRD}, fix $f\in\F$ and $\alpha\in(0,1)$. Let $V$ be a random element independent of $(\Sn,\{g_i\},\zeta)$, and write $\P_{f,c}$ also for the joint law of $\Dn$ and $V$. Let $L_n(\alpha)\leq U_n(\alpha)$ be measurable functions of $\Sn$, the residuals $\hat e_i$ for $\s_i\in B(\s_0,h)$ and $V$, using the same rule for all $c\geq0$. Consider the interval
\begin{align*}
    J_n(\alpha):=\big[\hat\theta_h-B_h+L_n(\alpha),\,\hat\theta_h-B_h+U_n(\alpha)\big].
\end{align*}
Then, for every $c>0$, every law of $\zeta$ in Example~\ref{ex shock GRD} and every $C_0>0$,
\begin{align*}
    \limsup_{n\to\infty}\P_{f,c}\big(\theta(\s_0)\in J_n(\alpha)\big)
    &\leq\limsup_{n\to\infty}\P_{f,0}\Big((nh^d)^{1/2}\{U_n(\alpha)-L_n(\alpha)\}>C_0\Big)\\
    &\quad+\sup_{x\in\R}\P\big(x\leq\zeta\leq x+C_0/c\big).
\end{align*}
If, in addition, $(nh^d)^{1/2}\{U_n(\alpha)-L_n(\alpha)\}$ is bounded in probability under $\P_{f,0}$ and $\zeta$ has a continuous distribution function, then for every $\epsilon>0$ there exists a fixed $c_\epsilon>0$ such that, for every $c\geq c_\epsilon$,
\begin{align*}
    \limsup_{n\to\infty}\P_{f,c}\big(\theta(\s_0)\in J_n(\alpha)\big)<\epsilon.
\end{align*}
In particular, this holds if $\zeta\sim N(0,1)$.
\end{theorem}

\paragraph{Which intervals are covered} Theorem~\ref{th standard rate} covers every interval whose endpoints are computed from the residuals in the window and, possibly, from auxiliary randomization, whatever the law that supplies the critical value. The class includes the following intervals.
\begin{itemize}
    \item \textit{Gaussian calibration with any residual-based standard error.} These are the intervals of Theorem~\ref{th endogenous GRD}, with $U_n(\alpha)=-L_n(\alpha)=\za\{\widehat\Omega_n/(nh^d)\}^{1/2}$. Examples are spatial HAC standard errors \cite{conley1999gmm} and cluster-robust standard errors with a growing number of clusters. The standard normal limit in Theorem~\ref{th endogenous GRD} keeps the radius of the standard rate.
    \item \textit{Fixed-smoothing calibration.} HAC and spatial HAC standard errors whose bandwidth is a fixed fraction of the window, with fixed-$b$ critical values \cite{kiefer2005new}, and the spatial-correlation-robust tests of \citeA{muller2022spatial,muller2023spatial}.
    \item \textit{A few large clusters.} Cluster-robust standard errors from a fixed number of large clusters with $t$ critical values \cite{bester2011inference,conley2025standard}, and the group-based $t$-test of \citeA{ibragimov2010t} when each group estimate is a local polynomial fit of order $S$ to units in the window. Such a fit reproduces the polynomial fitted in the window, so each group estimate equals $\hat\theta_h$ plus the same fit applied to the residuals.
    \item \textit{Bootstrap calibration.} Wild and wild cluster bootstrap intervals that perturb the residuals \cite{mackinnon2023cluster}, with the bootstrap weights in $V$.
\end{itemize}

Section~\ref{sec 1} describes how the debate on persistence studies turns on the choice among these calibrations. Theorem~\ref{th standard rate} shows that no choice among them protects against regional shocks. Whichever calibration is used, suppose its radius is of the standard rate. Then for every $\epsilon>0$, a Gaussian regional shock of fixed strength $c$ brings the upper limit of its coverage below $\epsilon$. More specifically, for a Gaussian shock, $\sup_{x\in\R}\P(x\leq\zeta\leq x+t)\leq t/\sqrt{2\pi}$ for every $t>0$. Given any $\epsilon>0$, choose $C_0$ such that the first term on the right-hand side of the first display in Theorem~\ref{th standard rate} is below $\epsilon/2$. Then choose a \emph{fixed, finite} $c>2C_0/(\epsilon\sqrt{2\pi})$. The upper limit of coverage is then below $\epsilon$, although the shock $c(nh^d)^{-1/2}\zeta$ vanishes as $n$ grows. The condition of Theorem~\ref{th standard rate} only asks $(nh^d)^{1/2}\{U_n(\alpha)-L_n(\alpha)\}$ to be bounded in probability. It therefore rules out every radius that shrinks at the standard rate or faster, and a valid radius can only shrink more slowly. 

\begin{corollary}[The only valid endogenously calibrated interval is a trivial one]
\label{cor trivial}
In Example~\ref{ex shock GRD} with $\zeta\sim N(0,1)$, fix $f\in\F$ and $\alpha\in(0,1)$. Consider an endogenously calibrated interval $[\hat\theta_h-B_h\pm R_n]$, whose radius $R_n\geq0$ is computed from $\Sn$, the residuals $\hat e_i$ for $\s_i\in B(\s_0,h)$ and $V$ as in Theorem~\ref{th standard rate}, using the same rule for all $c\geq0$. If the interval is asymptotically valid under every regional shock in Example~\ref{ex shock GRD}, that is,
\begin{align*}
    \liminf_{n\to\infty}\P_{f,c}\big(\theta(\s_0)\in[\hat\theta_h-B_h\pm R_n]\big)\geq1-\alpha\qquad\text{for every }c\geq0,
\end{align*}
then it is trivial:
\begin{align*}
    \liminf_{n\to\infty}\P_{f,0}\big((nh^d)^{1/2}R_n>M\big)\geq1-\alpha\qquad\text{for every }M>0.
\end{align*}
\end{corollary}
Corollary~\ref{cor trivial} applies to every endogenously calibrated interval, no matter whether its critical value comes from a limiting law or from resampling. If such an interval is valid for every fixed $c$ in Example~\ref{ex shock GRD}, then with probability at least $1-\alpha$ in the limit, the ratio between its radius and the error of its center exceeds any given $M>0$. As with the unbounded confidence sets of \citeA{dufour1997some}, the level $\alpha$ loses its calibration meaning, since the validity is delivered not by capturing the sampling fluctuation but by stretching the length.

\begin{corollary}[Trilemma of endogenous calibration]
\label{cor trilemma}
In Example~\ref{ex shock GRD} with $\zeta\sim N(0,1)$, fix $f\in\F$ and $\alpha\in(0,1)$. Consider the following three properties of an interval $[\hat\theta_h-B_h\pm R_n]$ with radius $R_n\geq0$.
\begin{itemize}
    \item[\textup{T1}] \textup{(Local information)} $R_n$ is computed from $\Sn$, the residuals $\hat e_i$ for $\s_i\in B(\s_0,h)$ and $V$ as in Theorem~\ref{th standard rate}, using the same rule for all $c\geq0$.
    \item[\textup{T2}] \textup{(Non-triviality)} The radius does not exceed the order of the error of its center $\hat\theta_h-B_h$, that is, $(nh^d)^{1/2}R_n$ is bounded in probability under $\P_{f,c}$ for every $c\geq0$.
    \item[\textup{T3}] \textup{(Validity)} $\liminf_{n\to\infty}\P_{f,c}\big(\theta(\s_0)\in[\hat\theta_h-B_h\pm R_n]\big)\geq1-\alpha$ for every $c\geq0$.
\end{itemize}
Therefore, no endogenously calibrated interval satisfies \textup{T1}--\textup{T3} simultaneously.
\end{corollary}
Any two of them are compatible. Conventional intervals are local and non-trivial. Trivial intervals are local and valid. An interval that knows the law of the shock is non-trivial and valid, but this knowledge is not in the window (Proposition~\ref{prop window GRD}).

All three together are impossible. The center is the estimator itself, so its error is of the standard rate, and non-triviality keeps the radius at this rate. At this rate, Theorem~\ref{th standard rate} rules out validity. In RDDs, the estimand is local by nature, so the first property cannot be given up. What remains is a dilemma: the interval is either invalid or trivially wide. An interval with all three properties has to leave endogenous calibration, and Section~\ref{sec 3} constructs one.

\section{Validity Recovery As If Under Independence and No Shocks}
\label{sec 3}
This section develops validity recovery as insurance for the anchor, the interval computed as if the errors were independent and no shock were present. The insurance keeps the anchor's estimator, bandwidth and studentizer. Under Assumption \ref{as misspecification GRD}, it remains valid even when this working assumption fails.

\subsection{An ideal but possibly invalid anchor}
\label{sec anchor}

The starting point is the confidence interval computed under the working assumption that the errors are independent and that no regional shock is present. It uses the location-based estimator $\hat\theta_h$ in \eqref{eq local polynomial GRD} with an undersmoothing bandwidth. From now on, unless stated otherwise, $h=c_hn^{-1/(2S+d)}$ for a fixed $c_h>0$, so that $nh^d=c_h^d\,\Nrate$. With the residuals $\hat e_i$ defined after \eqref{eq local polynomial GRD}, the independence-based studentizer is
\begin{align}
\label{eq sd ind GRD}
    \sdind:=\Big\{nh^d\sum_{i=1}^nw_{ih}^2\hat e_i^2\Big\}^{\frac12}.
\end{align}
Since the weights on the two sides of the border have disjoint supports, $\sdind^2/(nh^d)$ coincides with the heteroskedasticity-robust variance estimator $\widehat\Omega_{\s_0,\s_0}$ of \citeA{cattaneo2025location}, that is, with the variance of $\hat\theta_h$ computed as if the units were independent. The anchor interval is
\begin{align}
\label{eq CI feasible GRD}
    \mathbf{CI}_{\mathrm{anchor}}(\alpha):=\Big[\hat\theta_h\pm\underbrace{\sdind z_{1-\alpha/2}}_{\text{leading constant}}(nh^d)^{-\frac12}\Big].
\end{align}
It is the standard construction of an interval from an $S$th-order local polynomial under independence. With $S=p+1$ and $\rho=1$, it coincides with the robust bias-corrected interval of \citeA{cattaneo2025location}, including the corresponding variance adjustment (their Section 3.3 and Step 4 of their Section SA-9). Section \ref{sec model} explains the equivalence at the level of the estimator. Under independent and identically distributed observations, Theorem 3(i) of \citeA{cattaneo2025location} shows that the location-based $t$-statistic is asymptotically standard normal. This Gaussian limit is the law on which the anchor is calibrated.

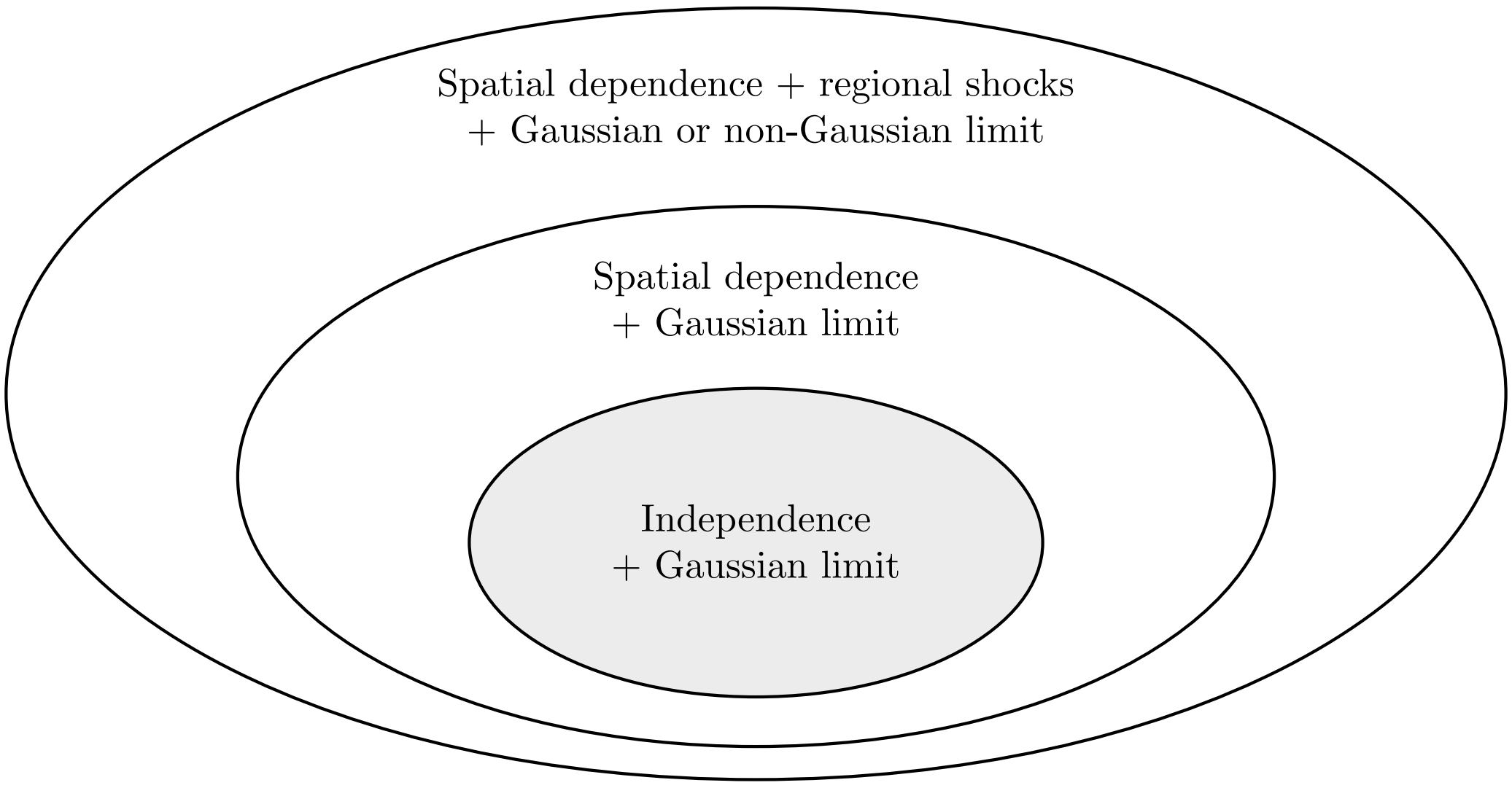
\begin{figure}[htbp]
\centering
\begin{tikzpicture}
\draw[thick] (0,0) ellipse (6.8cm and 3.5cm);
\draw[thick] (0,-0.75) ellipse (4.7cm and 2.45cm);
\draw[thick,fill=gray!15] (0,-1.35) ellipse (2.6cm and 1.4cm);
\node[align=center,font=\small] at (0,-1.35) {Independence\\ + Gaussian limit};
\node[align=center,font=\small] at (0,0.85) {Spatial dependence\\ + Gaussian limit};
\node[align=center,font=\small] at (0,2.6) {Spatial dependence + regional shocks\\ + Gaussian or non-Gaussian limit};
\end{tikzpicture}
\caption{Three regimes for the anchor \eqref{eq CI feasible GRD}. The anchor is calibrated on the innermost regime.}
\label{fig rings}
\end{figure}

Figure \ref{fig rings} places the anchor in the innermost region, where the errors are independent and the studentized estimator has the Gaussian limit $N(0,1)$ on which the anchor is calibrated. Spatial dependence moves the data into the middle region. There the estimator still has a Gaussian limit, but the independence-based studentizer has the wrong scale. In theory, dependence-aware standard errors restore the scale. This is the region on which the existing literature focuses. In practice, as Section \ref{sec 1} discusses, the result then depends on modeling choices that the data do not settle. The regional shocks of Section \ref{sec 2} move the data into the outer region. There no standard error built from the residuals recovers the limit $N(0,1)$ (Proposition \ref{prop window GRD}), so the interval is calibrated on the wrong limit. The actual limit can be Gaussian with a variance that the residuals do not reveal, or it can be non-Gaussian. What is needed is therefore a procedure whose validity does not depend on the region in which the data fall.

\subsection{Validity recovery}
\label{sec VR}

Validity recovery combines two tools. The first is exogenous Gaussian randomization of data fission \cite{leiner2025data}: noise generated within the procedure has a known law, regardless of the data's dependence. The second is a basic property of the folded normal distribution \cite{donoho1994statistical}. Replacing $z_{1-\alpha/2}$ by $\cv_{1-\alpha}(t)$ guarantees coverage of at least the nominal level whenever the standardized displacement of the center does not exceed $t$ in absolute value. Section \ref{app bias aware} of the Supplemental Appendix explains how this use differs from bias-aware inference. Validity recovery uses the first tool to supply the Gaussian part of the calibration and the second to absorb the whole data-dependent error $\hat\theta_h-\theta(\s_0)$ as a random displacement. It keeps the estimator and the studentizer of the anchor. The procedure has the following two steps.
\begin{itemize}
    \item[] \textbf{Step 1} (Noise injection). Conditionally on $\Dn$, generate
    \begin{align}
    \label{eq noise GRD}
        G_{in}\mid\Dn\overset{\mathrm{iid}}{\sim}N\big(0,\sdind^2\big),\quad i=1,\ldots,m_n,\qquad m_n=\Big\lfloor\frac{nh^d}{l_n}\Big\rfloor+1,
    \end{align}
    independently of all other randomness, where $l_n\to\infty$ is a tuning sequence whose conditions are given in Theorem \ref{th 1 GRD}. The noise has mean zero because the anchor has no separate bias correction. \footnote{\citeA{leung2022dependence} introduces a similar but essentially different approach. The Gaussian calibration for their mean-type resampling statistic is yielded by a conditional central limit theorem. Here, exogenous Gaussian randomization
makes the conditional reference distribution exact in finite samples by construction.}
    \item[] \textbf{Step 2} (Interval construction). With $\bar G_n:=m_n^{-1}\sum_{i=1}^{m_n}G_{in}$, the recovered interval is
    \begin{align}
    \label{eq CI recover GRD}
        \mathbf{CI}_{\mathrm{recover}}^{\mathrm{ind}}(\alpha):=\Big[\hat\theta_h-\bar G_n\pm\underbrace{\Big\{\sdind\,\cv_{1-\alpha}(1/\sqrt{l_n})\Big\}}_{\text{leading constant}}m_n^{-\frac12}\Big].
    \end{align}
\end{itemize}
Let $\mathcal G_{m_n}:=\{G_{in}\}_{i=1}^{m_n}$. Applied to the location-based anchor, the two steps define the validity-recovery mapping
\begin{align}
\label{eq VR mapping}
    \mathcal R\big(\mathbf{CI}_{\mathrm{anchor}}(\alpha);\mathcal G_{m_n}\big)=\mathbf{CI}_{\mathrm{recover}}^{\mathrm{ind}}(\alpha).
\end{align}
Table \ref{tab anchor recover} compares the two intervals.

\begin{table}[htbp]
\centering
\caption{The anchor and the recovered interval.}
\label{tab anchor recover}
\begin{tabular}{lcc}
\toprule
 & $\mathbf{CI}_{\mathrm{anchor}}(\alpha)$ & $\mathbf{CI}_{\mathrm{recover}}^{\mathrm{ind}}(\alpha)$\\
\midrule
Center & $\hat\theta_h$ & $\hat\theta_h-\bar G_n$\\
Studentizer & $\sdind$ & $\sdind$\\
Effective sample size & $nh^d$ & $m_n=\lfloor nh^d/l_n\rfloor+1$\\
Critical value & $z_{1-\alpha/2}$ & $\cv_{1-\alpha}(1/\sqrt{l_n})$\\
\bottomrule
\end{tabular}
\end{table}

The estimator and the studentizer are unchanged. The center now carries the average of the injected noise, the effective sample size is divided by $l_n$, and the normal quantile is replaced by a folded-normal quantile. Since $m_n^{-1/2}=\sqrt{l_n}\,(nh^d)^{-1/2}\{1+o(1)\}$ and $\cv_{1-\alpha}(t)\to z_{1-\alpha/2}$ as $t\to0$, the radius of \eqref{eq CI recover GRD} equals that of the anchor multiplied by $\sqrt{l_n}\{1+o(1)\}$. The factor $l_n$ acts as an undersmoothing factor relative to the $S$-optimal rate. Provided the studentizer is asymptotically bounded in probability, the radius shrinks at the rate $\sqrt{l_n}\,n^{-S/(2S+d)}$ rather than $n^{-S/(2S+d)}$. Theorem \ref{th inevitability} shows that such a diverging factor is inevitable, since it is necessary to guard against regional shocks. The center is random because the Gaussian part of the calibration now comes from the injected noise. Section \ref{sec 4} shows how to reduce this randomness without changing the radius.

\begin{remark}[Why Gaussian noise?]
\label{remark Gaussian GRD}
\rm{Validity recovery restores the validity of the anchor, so it has to preserve the law on which the anchor is calibrated. By Theorem 3(i) of \citeA{cattaneo2025location}, this law is the Gaussian law with scale $\sdind$ under independence. Injecting Gaussian noise with exactly this scale reproduces this law. The noise is generated within the procedure, so its distribution is known whatever the dependence of the data. Because a Gaussian law is determined by its mean and its variance, the noise is parameterized by the anchor's own quantities: its mean is the anchor's bias correction, which is zero here, and its scale is $\sdind$. The data therefore still determine the location and the scale of the noise.}
\end{remark}

\begin{remark}[Bypassing the curse of the standard rate]
\label{remark curse}
\rm{Theorem~\ref{th standard rate} rules out validity for every window-residual-based interval whose radius is of the standard rate. An endogenously calibrated interval is centered at the RDD estimator, so a non-trivial radius has to be of the standard rate, and Theorem~\ref{th standard rate} applies. The recovered interval has a different center. The error of this center is dominated by the injected noise $\bar G_n$, whose conditional standard deviation is $\sdind m_n^{-1/2}$. The radius is $\cv_{1-\alpha}(1/\sqrt{l_n})$ times this standard deviation, and $\cv_{1-\alpha}(1/\sqrt{l_n})$ tends to $z_{1-\alpha/2}$. The interval is therefore non-trivial. At the same time, its radius equals that of the anchor multiplied by $\sqrt{l_n}\{1+o(1)\}$. Since $l_n\to\infty$, it is of larger order than the standard rate, and Theorem~\ref{th standard rate} no longer rules out its validity. Both steps are needed. The new center keeps the interval non-trivial, and the diverging $l_n$ takes it beyond the standard rate. With a bounded $l_n$, the interval falls under Theorem~\ref{th standard rate} again (Theorem~\ref{th inevitability}).}
\end{remark}

\begin{remark}[Distinction from bias-aware inference]
\label{remark bias aware}
\rm{Validity recovery and the fixed-length intervals of bias-aware inference \cite{armstrong2018optimal,armstrong2020simple} share the folded-normal critical value $\cv_{1-\alpha}(t)$ \cite{donoho1994statistical}. In bias-aware inference, the Gaussian approximation applies to the centered estimation error, and $t$ bounds the standardized bias over a smoothness class. In \eqref{eq CI recover GRD}, the injected noise $\bar G_n$ is exactly Gaussian given $\Dn$. The entire estimation error $\hat\theta_h-\theta(\s_0)$ plays the role of a bias in the conditional Gaussian pivot. This bias is fixed given $\Dn$ and random across samples. Here $t=1/\sqrt{l_n}$ is the tolerance for this displacement in units of the conditional standard deviation of $\bar G_n$. Under the conditions of Theorem \ref{th 1 GRD}, this standardized displacement is $o_{\P}(1)$, yet its magnitude may exceed $t$ with nonvanishing probability. Proposition \ref{prop SA smooth} establishes validity without knowledge of the smoothness constant $M$. Even with the true $M$, the fixed-length interval in Proposition \ref{prop SA flci}(i) has worst-case conditional coverage strictly below $1-\alpha$ under the regional shock of Example \ref{ex shock GRD}.}
\end{remark}

\subsection{Key assumptions}
\label{sec assumptions}

We maintain model \eqref{model GRD}, the target \eqref{eq theta GRD}, Assumptions \ref{as design GRD}--\ref{as smoothness GRD} and the location-based estimator \eqref{eq local polynomial GRD} of Section \ref{sec model}. The remaining assumption concerns the dependence of the errors.

\begin{assumption}[Misspecified spatial dependence]
\label{as misspecification GRD}
We impose the following assumptions on the assumed and the true dependence of the errors.
\begin{itemize}
    \item [\rm{D1}] \rm{(Assumed Dependence)} \it{For the implementation of the anchor \eqref{eq CI feasible GRD} and of the recovered interval \eqref{eq CI recover GRD}, we treat $\{e_i\}_{i=1}^n$ as mean-zero and independent random variables.}
    \item [\rm{D2}] \rm{(True Dependence: variance condition)} \it{For the actual dependence structure of $\{e_i\}$,}
    \begin{align*}
        \Omega_{nh}=nh^d\,\mathrm{Var}\Big(\sum_{i=1}^nw_{ih}e_i\,\Big|\,\Sn\Big)=O_{\P}(1),
    \end{align*}
    \it{where $w_{ih}$ is defined in \eqref{eq local polynomial GRD} and $\Omega_{nh}$ in \eqref{eq Omega GRD}.}
    \item [\rm{D3}] \rm{(Non-degeneracy)} $\lim_{n\to\infty}\inf_{f\in\F}\P(\sdind>\sigma_0)=1$ holds for some fixed $\sigma_0>0$.
\end{itemize}
\end{assumption}
D1 and D2 describe two different objects. D1 is the working assumption under which both the anchor and the recovered interval are computed. D2 is the only condition on the actual dependence. Validity recovery works in the gap between D1 and D2. The implementation ignores the dependence, and validity rests on D2 alone. D2 requires that, given the locations, the variance of the stochastic part of $\hat\theta_h$ be of order $1/(nh^d)$, as under independence, with an arbitrary and unknown constant. It involves no mixing, no stationarity and no distance in which the dependence decays, so the dependence need not weaken as the geographic distance between two locations grows. Because the law of the errors does not depend on $f$, D2 holds uniformly over $\F$. Under independence with $\max_i\E[e_i^2\mid\Sn]\leq E_2^2$, D2 follows from Lemma \ref{lemma weights}, since then $\Omega_{nh}\leq E_2^2\,nh^d\sum_iw_{ih}^2=O_{\P}(1)$. D3 only asks that $\sdind$ stays away from zero. It does not ask $\sdind$ to estimate the true standard deviation consistently or to converge to any limit.

\subsubsection{Two classes of sufficient conditions for Assumption \texorpdfstring{\ref{as misspecification GRD}}{4} D2}
\label{sec D2 sufficient}

We give two classes of sufficient conditions for D2.
\begin{itemize}
    \item \textbf{Geographic dependence and shocks.} Nearby units are correlated and can be hit by common shocks, such as a county-level shock or a shock to a metropolitan area (Proposition \ref{prop shocks}, Examples \ref{ex county} and \ref{ex metro}).
    \item \textbf{Non-geographic dependence.} Units are correlated through links of any kind, such as trade, migration or ownership, regardless of their geographic distance (Proposition \ref{prop network}, Example \ref{ex SAR}).
\end{itemize}
The two classes can be combined. If $e_i=e_i^{(1)}+e_i^{(2)}$ and both components satisfy D2, so does $e_i$, since $\mathrm{Var}(X+Y\mid\Sn)\leq2\mathrm{Var}(X\mid\Sn)+2\mathrm{Var}(Y\mid\Sn)$.

\paragraph{Geographic dependence and shocks} Suppose that $e_i=e_{\lambda_n\s_i}$, where $\{e_{\x}:\x\in\R^d\}$ is a random field indexed by physical location. The field is independent of $\{\s_i\}_{i\geq1}$ and decomposes as
\begin{align}
\label{eq shock decomposition}
    e_{\x}=\varepsilon_{\x}+\sum_{r}\eta_r\1[\x\in R_r]+\sum_{j=1}^{J}\zeta_j\,\psi_j(\x/\lambda_n),\qquad \x\in\R^d,
\end{align}
where $\{\varepsilon_{\x}\}$ is a background field, $\{\eta_r\}$ are local shocks attached to countably many regions $R_r\subset\R^d$, and $\{\zeta_j\}$ are global shocks with spatial profiles $\psi_j$ defined in rescaled coordinates.

\begin{assumption}[Random shocks]
\label{as shocks}
We impose the following assumptions on the background field and the shocks in \eqref{eq shock decomposition}.
\begin{itemize}
    \item [\rm{C1}] \rm{(Background field)} $\E[\varepsilon_{\x}]=0$, $\sup_{\x}\E[\varepsilon_{\x}^2]<\infty$, the covariance $(\x,\y)\mapsto\mathrm{Cov}(\varepsilon_{\x},\varepsilon_{\y})$ is measurable, and
    \begin{align*}
        \sup_{\x\in\R^d}\int_{\R^d}|\mathrm{Cov}(\varepsilon_{\x},\varepsilon_{\x+\y})|\,d\y<\infty.
    \end{align*}
    \item [\rm{C2}] \rm{(Local shocks)} Each $R_r$ has diameter at most $D_R$, and every $\x\in\R^d$ belongs to at most $M_R$ regions, where $D_R,M_R<\infty$ are fixed and measured in physical units. The shocks $\{\eta_r\}$ have mean zero, are pairwise uncorrelated, and $\sup_r\E[\eta_r^2]<\infty$.
    \item [\rm{C3}] \rm{(Global shocks)} $J$ is fixed. Each $\psi_j:\cube\to\R$ is fixed and bounded. On $B(\s_0,\varepsilon_0)$, $\psi_j$ is one function on both sides of $\partial A$ and satisfies the bound in \eqref{eq function class GRD} with some fixed constant and envelope. In particular, $\psi_j$ has no jump across $\partial A$ near $\s_0$. Moreover, $\E[\zeta_j]=0$ and $\E[\zeta_j^2]<\infty$, while the joint law of $(\zeta_1,\ldots,\zeta_J)$ and its dependence on $\{\varepsilon_{\x}\}$ and $\{\eta_r\}$ are arbitrary.
\end{itemize}
\end{assumption}

\begin{proposition}
\label{prop shocks}
Suppose Assumptions \ref{as design GRD} (i)--(ii), \ref{as geometry GRD} and \ref{as smoothness GRD} hold and $h=c_hn^{-1/(2S+d)}$. If $e_i=e_{\lambda_n\s_i}$, where the field $\{e_{\x}\}$ is independent of $\{\s_i\}$ and admits the decomposition \eqref{eq shock decomposition} with Assumption \ref{as shocks}, then Assumption \ref{as design GRD} (iii) and Assumption \ref{as misspecification GRD} D2 hold. More precisely, writing $\Omega_{nh}^{(1)},\Omega_{nh}^{(2)},\Omega_{nh}^{(3)}$ for the contributions of the three components in \eqref{eq shock decomposition}, $\Omega_{nh}^{(1)}+\Omega_{nh}^{(2)}=O_{\P}(1)$ and $\Omega_{nh}^{(3)}=o_{\P}(1)$.
\end{proposition}

C1 and C2 are second-order conditions in physical units. The local shocks of C2 generate covariances only at physical distances of at most $D_R$, so they also satisfy the integrability in C1. They are stated separately because they correspond to shocks at the level of counties, municipalities or school districts. C3 allows global shocks whose dependence is arbitrarily strong and long-ranged, provided that their profiles are smooth across the border near $\s_0$. The estimator takes the difference of two local fits at the border, and its weights reproduce polynomials of degree at most $S$ on each side. A profile that is a polynomial of degree at most $S$ near $\s_0$ is therefore removed exactly, and a smooth profile enters $\hat\theta_h$ only through a random bias of order $o(h^S)$. Only second moments are used, so the shocks can be heavy-tailed, skewed or discrete.

Assumption \ref{as shocks} excludes a shock of fixed magnitude whose discontinuity set contains $\partial A$ near $\s_0$, such as a shock common to the whole treated region. Such a shock is confounded with $\theta(\s_0)$. It adds a random amount to the jump itself, and no inference procedure can separate it from the treatment effect in a single cross section. If the magnitude of such a shock is of the order of the sampling noise, as in Example \ref{ex shock GRD}, the shock is not confounded asymptotically and satisfies D2 (Section \ref{sec guarantee}).

The following two examples belong to this class. The first combines a background field with local shocks at the level of counties, and the second adds a global shock centered on a metropolitan area that extends across the border.

\begin{example}[County shocks]
\label{ex county}
Partition $\R^d$ into counties $R_{\mathbf r}:=D(\mathbf r+[0,1)^d)$, $\mathbf r\in\mathbb Z^d$, of side length $D>0$ in physical units, and let $e_{\x}=\varepsilon_{\x}+\sum_{\mathbf r}\eta_{\mathbf r}\1[\x\in R_{\mathbf r}]$, where the county shocks $\eta_{\mathbf r}$ are independent with mean zero and variance $\sigma_\eta^2$. The background field $\varepsilon_{\x}$ is either a nugget field, $\mathrm{Cov}(\varepsilon_{\x},\varepsilon_{\y})=\sigma_\varepsilon^2\1[\x=\y]$, or a stationary Gaussian field with covariance $\sigma_\varepsilon^2\exp(-\|\y\|/\ell)$ at physical lag $\y$. Both background fields satisfy C1, and the county shocks satisfy C2 with $D_R=\sqrt dD$ and $M_R=1$, so D2 holds by Proposition \ref{prop shocks}. Near $\s_0$, the expected number of sampled units per county is of order $C_\lambda f_{\s}(\s_0)D^d$, which is unknown. An independence-based studentizer omits the within-county covariances, and a studentizer clustered by county omits shocks at any other level.
\end{example}

\begin{example}[Cross-border metropolitan shock]
\label{ex metro}
Let $e_{\x}=\varepsilon_{\x}+\zeta\,\psi(\x/\lambda_n)$ with $\psi(\s)=\exp(-\|\s-\s_c\|^2/\omega^2)$, where $\s_c$ is the centre of a metropolitan area near $\s_0$ that extends across the border, $\omega>0$ is fixed, $\{\varepsilon_{\x}\}$ satisfies C1, and $\zeta$ is an arbitrary mean-zero random variable with finite variance, possibly dependent on $\{\varepsilon_{\x}\}$. The shock correlates all units of the metropolitan area: $\sup_{\x}\int_{\R^d}|\mathrm{Cov}(e_{\x},e_{\x+\y})|\,d\y$ grows like $\lambda_n^d$, so no covariance-summability condition holds uniformly in $n$. Since $\psi$ is infinitely differentiable, C3 holds for every $S$, and Proposition \ref{prop shocks} still yields D2.
\end{example}

\paragraph{Non-geographic dependence} Let $\Sigma_n:=\mathrm{Cov}\big((e_1,\ldots,e_n)^\top\mid\Sn\big)$ denote the conditional covariance matrix of the errors.

\begin{proposition}
\label{prop network}
Suppose Assumptions \ref{as design GRD} (i) and (iii) and \ref{as geometry GRD} hold, $h\to0$ and $nh^d\to\infty$. If $\lambda_{\max}(\Sigma_n)=O_{\P}(1)$, then Assumption \ref{as misspecification GRD} D2 holds.
\end{proposition}

The spectral bound allows each unit to be correlated with units that are arbitrarily far away in space, and the links that generate the correlations need not be symmetric. The following example is standard in spatial econometrics, with weights that need not be geographic.

\begin{example}[Spatial autoregression on economic distance]
\label{ex SAR}
Let $\mathbf Z_n$ collect unit characteristics, such as sector, ownership, trade or commuting links, and let $\mathbf W_n=\mathbf W_n(\Sn,\mathbf Z_n)$ be an $n\times n$ weight matrix with zero diagonal, measurable with respect to $(\Sn,\mathbf Z_n)$. Suppose that $\mathbf u_n=(u_1,\ldots,u_n)^\top$ has independent entries with mean zero and variance at most $\sigma_u^2$ and is independent of $(\Sn,\mathbf Z_n)$, and let
\begin{align*}
    \mathbf e_n=(\mathbf I_n-\rho\mathbf W_n)^{-1}\mathbf u_n,\quad\text{where}\quad \max_i\sum_j|(\mathbf W_n)_{ij}|\leq c_W,\quad\max_j\sum_i|(\mathbf W_n)_{ij}|\leq c_W,\quad|\rho|c_W<1,
\end{align*}
for fixed $c_W$ and $\rho$. The matrix $\mathbf W_n$ can be asymmetric: unit $i$ can load on unit $j$ without the converse, as when a supplier's shocks propagate to its customers but not back. It can link units that are far apart in space and leave neighbours unlinked. Since $\|\mathbf W_n\|\leq(\max_i\sum_j|(\mathbf W_n)_{ij}|\cdot\max_j\sum_i|(\mathbf W_n)_{ij}|)^{1/2}\leq c_W$, the Neumann series gives $\|(\mathbf I_n-\rho\mathbf W_n)^{-1}\|\leq(1-|\rho|c_W)^{-1}$, and hence
\begin{align*}
    \lambda_{\max}(\Sigma_n)\leq\E\big[\|(\mathbf I_n-\rho\mathbf W_n)^{-1}\|^2\sigma_u^2\,\big|\,\Sn\big]\leq\frac{\sigma_u^2}{(1-|\rho|c_W)^2}.
\end{align*}
Moreover, $\E[\mathbf e_n\mid\Sn]=\mathbf 0$. By Proposition \ref{prop network}, D2 holds. In this example the anchor \eqref{eq CI feasible GRD} is computed as if all off-diagonal elements of $\Sigma_n$ were zero, and validity recovery makes it valid, with D3 as the only remaining condition (Theorem \ref{th 1 GRD}).
\end{example}
The bounded column sums in Example \ref{ex SAR} are essential for the spectral bound. A hub, that is, a unit whose shock loads on a diverging number of units in the estimation window, violates it. When the loadings of a hub are a smooth function of location across the border, the hub is a global shock in the sense of C3. Proposition \ref{prop shocks} then covers it. By the rule at the start of this subsection, a sum of two components that satisfy D2 also satisfies D2, so the hub can be combined with the other components. A hub whose loadings jump at the border is a confounded shock, as discussed after Proposition \ref{prop shocks}.

\subsection{Asymptotic guarantee}
\label{sec guarantee}

We now state the asymptotic guarantee for $\mathbf{CI}_{\mathrm{recover}}^{\mathrm{ind}}(\alpha)$.

\begin{theorem}
\label{th 1 GRD}
Suppose Assumptions \ref{as design GRD}--\ref{as misspecification GRD} hold and $h=c_hn^{-1/(2S+d)}$. Let $l_n\to\infty$ with $l_n=o(nh^d)$, and let $m_n$ and $\bar G_n$ be as in \eqref{eq noise GRD} and \eqref{eq CI recover GRD}. Then, for every fixed $\alpha\in(0,1)$, the interval $\mathbf{CI}_{\mathrm{recover}}^{\mathrm{ind}}(\alpha)$ has the following properties:
\begin{itemize}
    \item \rm{(\textbf{Uniformly exact coverage})}
    \begin{align*}
        \sup_{f\in\F}\big|\P\big(\theta(\s_0)\in\mathbf{CI}_{\mathrm{recover}}^{\mathrm{ind}}(\alpha)\big)-(1-\alpha)\big|\xrightarrow[n\to\infty]{}0.
    \end{align*}
    \item (\textbf{Recovery of leading constant}) The leading constants of \eqref{eq CI feasible GRD} and \eqref{eq CI recover GRD} satisfy
    \begin{align*}
        \frac{\mathrm{leading\ constant}(\mathbf{CI}_{\mathrm{recover}}^{\mathrm{ind}}(\alpha))}{\mathrm{leading\ constant}(\mathbf{CI}_{\mathrm{anchor}}(\alpha))}=\frac{\cv_{1-\alpha}(1/\sqrt{l_n})}{z_{1-\alpha/2}}\xrightarrow[n\to\infty]{}1.
    \end{align*}
\end{itemize}
\end{theorem}

The mechanism behind Theorem \ref{th 1 GRD} is visible in the decomposition
\begin{align}
\label{eq new decomposition GRD}
    \hat\theta_h-\bar G_n-\theta(\s_0)=&\big(\hat\theta_h-\E[\hat\theta_h\mid\Sn]\big)+\big(\E[\hat\theta_h\mid\Sn]-\theta(\s_0)\big)-\bar G_n\\
    =&:\underbrace{S_{1n}+S_{2n}}_{\text{displacement (random bias)}}-\bar G_n,
\end{align}
where $S_{1n}=\sum_iw_{ih}e_i$ is the centered estimation error and $S_{2n}=B_h$ is the conditional smoothing bias. Dividing by the scale of the injected noise gives
\begin{align}
\label{eq redefine GRD}
    \frac{\hat\theta_h-\bar G_n-\theta(\s_0)}{\sdind/\sqrt{m_n}}=-\underbrace{\frac{\bar G_n}{\sdind/\sqrt{m_n}}}_{\substack{N(0,1)\mid\Dn\\\text{exogenous randomness}}}+\underbrace{\frac{S_{1n}+S_{2n}}{\sdind/\sqrt{m_n}}}_{o_\P(1)}.
\end{align}
The first term is exactly $N(0,1)$ conditionally on $\Dn$, because the noise is generated within the procedure. The second term collects the whole data-dependent error. Its scale is smaller than that of the noise by the factor $\sqrt{l_n}$, so Chebyshev's inequality and D2 make it negligible. No central limit theorem for the spatially dependent sum $S_{1n}$ and no consistent estimate of its variance are used. Because D2 involves no metric, the dependence can follow geographic distance, economic distance, a network, a mixture of these, or none of them. The folded-normal critical value absorbs the remaining displacement. In units of the injected noise, the pivot equals $-Z_n+o_{\P}(1)$, where $Z_n:=\bar G_n/(\sdind/\sqrt{m_n})$ is exactly $N(0,1)$ conditionally on $\Dn$. The coverage of the recovered interval therefore tends to $\P(|Z|\leq z_{1-\alpha/2})=1-\alpha$, with $Z\sim N(0,1)$.

Theorem \ref{th 1 GRD} therefore does not depend on the region of Figure \ref{fig rings} in which the data fall. In particular, it covers the outer region. Lemma \ref{lemma weights} shows that, with probability tending to one, $Q_n$ lies between two fixed positive constants. The upper one is the constant $C_W$ of Proposition \ref{prop ignore GRD}(ii). Hence, in Example \ref{ex shock GRD}, $\Omega_{nh}=\sigma^2Q_n+c^2\leq\sigma^2C_W+c^2$ with probability tending to one, so D2 holds. Step 3 in the proof of Proposition \ref{prop ignore GRD} shows that $\sdind^2-\sigma^2Q_n\to0$ in probability, uniformly over $\F$. Since $Q_n$ is bounded away from zero with probability tending to one, D3 holds. Theorem \ref{th 1 GRD} thus applies for every $c\geq0$ and every law of $\zeta$ with $\E[\zeta]=0$ and $\E[\zeta^2]=1$. The recovered interval needs neither the value of $\Omega_{nh}$ nor a central limit theorem for $\sum_iw_{ih}e_i$. The former cannot be estimated from the window (Proposition \ref{prop window GRD}), and the latter fails when $\zeta$ is not Gaussian. The possible inconsistency of $\sdind$ for the true standard deviation does not affect validity. It enters the coverage only at second order, and Section \ref{sec enhancement} shows how a dependence-aware studentizer raises the coverage at this order.

\begin{remark}[Joint and conditional coverage]
\label{rem conditional}
All results of this paper are stated under the joint law of the locations, the errors and the injected noise. Each of them also holds conditionally on the locations. Every guarantee starts from the exact conditional coverage given $\Dn$, which is available because the injected noise is Gaussian. Integrating it over the errors given $\Sn$, instead of over $\Dn$, yields the conditional version. For Theorem \ref{th 1 GRD}, Markov's inequality gives, for every $\epsilon>0$,
\begin{align*}
    \sup_{f\in\F}\P\Big(\Big|\P\big(\theta(\s_0)\in\mathbf{CI}_{\mathrm{recover}}^{\mathrm{ind}}(\alpha)\,\big|\,\Sn\big)-(1-\alpha)\Big|>\epsilon\Big)\xrightarrow[n\to\infty]{}0,
\end{align*}
which is the conditional form used by \citeA{muller2022spatial}. We use the joint form for two reasons. It requires only the limit of the unconditional second moment, whereas the conditional form also requires the conditional second moment to converge in probability to a constant. It is also the stronger form for the impossibility in Theorem \ref{th standard rate}.
\end{remark}

\subsection{Coverage analysis and enhancement by modeling dependence}
\label{sec enhancement}

Theorem \ref{th 1 GRD} is a first-order statement. This subsection expands the coverage of the recovered interval to second order. The expansion shows how the studentizer and $l_n$ affect the coverage in finite samples, and it shows how modeling the dependence enhances the coverage (Corollary \ref{corollary DA GRD}).

Let $\sdDA$ be any positive standard-deviation estimator that contains a dependence-aware (DA) component. A leading example is the spatial HAC estimator
\begin{align}
\label{eq sd DA GRD}
    \sdDA^2:=nh^d\sum_{i=1}^n\sum_{j=1}^nw_{ih}w_{jh}\hat e_i\hat e_j\,k_{ij},
\end{align}
where $\mathbf K_n=(k_{ij})$ is a positive semi-definite matrix with unit diagonal, so that $\sdDA^2\geq0$. Examples are the product Bartlett weights $k_{ij}=\prod_{l=1}^d(1-|x_{il}-x_{jl}|/b_n)_+$ of \citeA{conley1999gmm}, with physical coordinates $\x_i=\lambda_n\s_i$ and a distance bandwidth $b_n$ in physical units. Other examples are positive semi-definite kernels of an economic distance \cite{conley2002socio} and cluster indicators $k_{ij}=\1[i\text{ and }j\text{ are in the same cluster}]$. The choice $\mathbf K_n=\mathbf I_n$ gives $\sdind$. Let $\lnDA\to\infty$ be the dependence-aware counterpart of $l_n$, and let
\begin{align*}
    \mnDA=\Big\lfloor\frac{nh^d}{\lnDA}\Big\rfloor+1.
\end{align*}
The corresponding Gaussian generation and interval are
\begin{align}
\label{eq noise DA GRD}
    G_{in}^{\mathrm{DA}}\mid\Dn&\overset{\mathrm{iid}}{\sim}N\big(0,(\sdDA)^2\big),\qquad i=1,\ldots,\mnDA,\\
\label{eq CI recover DA GRD}
    \mathbf{CI}_{\mathrm{recover}}^{\mathrm{DA}}(\alpha)&=\Big[\hat\theta_h-\overline G_n^{\mathrm{DA}}\pm\sdDA\,\cv_{1-\alpha}\big(1/\sqrt{\lnDA}\big)(\mnDA)^{-\frac12}\Big],\qquad \overline G_n^{\mathrm{DA}}=\frac{1}{\mnDA}\sum_{i=1}^{\mnDA}G_{in}^{\mathrm{DA}}.
\end{align}
When $\sdDA=\sdind$ and $\lnDA=l_n$, \eqref{eq CI recover DA GRD} equals $\mathbf{CI}_{\mathrm{recover}}^{\mathrm{ind}}(\alpha)$. Let
\begin{align*}
    A_n:=(nh^d)^{\frac12}\big(\hat\theta_h-\theta(\s_0)\big).
\end{align*}

\begin{theorem}[General unconditional coverage expansion]
\label{prop DA GRD}
Fix $S\geq1$, $\alpha\in(0,1)$ and $f\in\F$. Suppose $\lnDA\to\infty$, $\mnDA\to\infty$, $\mnDA=o(nh^d)$, $\sdDA>0$ $\P$-a.s., and
\begin{align*}
    \sup_{n\geq1}\sup_{f\in\F}\E\big(A_n/\sdDA\big)^4<\infty.
\end{align*}
Then
\begin{align*}
&\P\big(\theta(\s_0)\in\mathbf{CI}_{\mathrm{recover}}^{\mathrm{DA}}(\alpha)\big)=(1-\alpha)+\mathbf{CE}_{\mathrm{lead}}+\mathbf{CE}_{\mathrm{remainder}},\\
&\mathbf{CE}_{\mathrm{lead}}=\frac{z_{1-\alpha/2}\phi(z_{1-\alpha/2})}{\lnDA}\Big[1-\frac{\mnDA\lnDA}{nh^d}\E\big(A_n/\sdDA\big)^2\Big],\\
&\mathbf{CE}_{\mathrm{remainder}}=O\Big(\frac{1}{(\lnDA)^2}+\frac{\mnDA}{nh^d\,\lnDA}+\frac{(\mnDA)^2}{(nh^d)^2}\Big),
\end{align*}
where the constant in $O(\cdot)$ depends only on $\alpha$ and the fourth-moment bound, and is therefore uniform over $\F$.
\end{theorem}

\begin{remark}
\label{remark inverse moment}
   The fourth-moment condition of Theorem~\ref{prop DA GRD} involves the inverse moments of the studentizer. Under stochastic sampling, there is an extreme case that occurs with a small but positive probability: the window contains about as many units as the local polynomial has coefficients. The local fit then nearly interpolates the data, the residuals have very few degrees of freedom, and the studentizer puts enough mass near zero, which makes its inverse moments not uniformly finite over $n\geq 1$. To rule out this extreme case, we use a localized version of the moment condition, which is imposed only on the event that the local fits are well determined. This event has probability tending to one, and the coverage statements remain unconditional. See Section~\ref{app inverse} for details. In Example~\ref{ex shock GRD}, $\sdind$ satisfies the localized condition whenever $\E|\zeta|^4<\infty$.
\end{remark}

\noindent Write
\begin{align}
\label{eq M2 GRD}
    M_2(\sdDA):=\lim_{n\to\infty}\E\big(A_n/\sdDA\big)^2
\end{align}
whenever the limit exists. Since $\mnDA\lnDA/(nh^d)\to1$, the leading term equals $z_{1-\alpha/2}\phi(z_{1-\alpha/2})\{1-M_2(\sdDA)\}/\lnDA$ up to a term of order $o(1/\lnDA)$. The recovered interval therefore undercovers at second order when $M_2(\sdDA)>1$ and overcovers when $M_2(\sdDA)<1$. The studentizer affects the coverage at this order only through $M_2(\sdDA)$, and the shape of the law of $A_n/\sdDA$ plays no role.

To see what $M_2$ measures, condition on the locations. Since $\E[S_{1n}\mid\Sn]=0$, the decomposition \eqref{eq new decomposition GRD} gives
\begin{align*}
    \E\big[A_n^2\mid\Sn\big]=\Omega_{nh}+nh^dB_h^2.
\end{align*}
Let $\Omega_{nh}^{\mathrm{ind}}:=nh^d\sum_iw_{ih}^2\E[e_i^2\mid\Sn]$ denote the conditional variance of the stochastic part of $A_n$ computed as if the errors were uncorrelated. This is the quantity that $\sdind^2$ estimates. When $\sdind^2$ is close to $\Omega_{nh}^{\mathrm{ind}}$,
\begin{align*}
    \E\big(A_n/\sdind\big)^2\approx\E\Big[\frac{\Omega_{nh}}{\Omega_{nh}^{\mathrm{ind}}}\Big]+\E\Big[\frac{nh^dB_h^2}{\Omega_{nh}^{\mathrm{ind}}}\Big].
\end{align*}
The first ratio is the variance inflation caused by the dependence that $\sdind$ ignores. It equals one when the errors are uncorrelated given the locations. The second ratio is the squared standardized bias. Since $h$ tends to zero no slower than the $S$-optimal rate $n^{-1/(2S+d)}$, Assumption \ref{as smoothness GRD} makes this ratio $o(1)$. Hence $M_2(\sdind)$ is the limit of the variance inflation ratio. The same reasoning applies to any studentizer: $M_2(\sdDA)$ is the limit of the ratio of $\Omega_{nh}$ to the variance that $\sdDA$ targets.

This is where modeling the dependence helps. A studentizer that accounts for part of the dependence targets a variance closer to $\Omega_{nh}$ and therefore lowers $M_2$. For instance, when many units in the window share county shocks as in Example \ref{ex county}, $\sdind$ understates the stochastic scale considerably, and a studentizer clustered by county removes much of this gap. Within validity recovery, the gain comes without any requirement of consistency.

\begin{corollary}[Enhancement of coverage by modeling dependence]
\label{corollary DA GRD}
Let $\lnDA=l_n$ and $\mnDA=m_n$, and suppose the conditions of Theorem \ref{prop DA GRD} hold for both $\sdDA$ and $\sdind$. Suppose that $M_2(\sdDA)$ and $M_2(\sdind)$, defined by \eqref{eq M2 GRD}, exist and satisfy $0\leq M_2(\sdDA)<M_2(\sdind)<\infty$. Then there exists an integer $n_0$ such that, for all $n\geq n_0$,
\begin{align*}
    &\P\big(\theta(\s_0)\in\mathbf{CI}_{\mathrm{recover}}^{\mathrm{DA}}(\alpha)\big)-\P\big(\theta(\s_0)\in\mathbf{CI}_{\mathrm{recover}}^{\mathrm{ind}}(\alpha)\big)\\
    &\qquad>\frac{z_{1-\alpha/2}\phi(z_{1-\alpha/2})\,m_n}{2nh^d}\big\{M_2(\sdind)-M_2(\sdDA)\big\}>0.
\end{align*}
Consistency of $\sdDA$ and $\sdind$ is not required. The extreme case of inverse moments in Remark~\ref{remark inverse moment} is handled in Proposition~\ref{prop inverse localization}(i).
\end{corollary}
Corollary \ref{corollary DA GRD} separates validity from the improvement of coverage. A dependence-aware studentizer is not needed for validity, but it raises coverage strictly whenever it lowers $M_2$ defined in \eqref{eq M2 GRD}. The spatial HAC estimator \eqref{eq sd DA GRD} need not be consistent. Its distance bandwidth $b_n$ can be misspecified, its metric can be geographic while the true dependence runs through economic links, and it can miss global shocks altogether. Any reduction of $M_2$ that it achieves translates into a gain in coverage, while validity recovery guards against the remaining inconsistency. Within validity recovery, the suggestion of \citeA[Section 8.5]{cattaneo2025location} to pair location-based estimators with spatially robust covariance estimators thus becomes an optional enhancement rather than a prerequisite. 

\subsection{Inevitability of the diverging factor}
\label{sec inevitability}

Theorems \ref{th 1 GRD} and \ref{prop DA GRD} let $l_n$ and $\lnDA$ diverge. The next result shows that this divergence is unavoidable against regional shocks.

\begin{theorem}[Inevitability of the diverging factor]
\label{th inevitability}
In Example~\ref{ex shock GRD}, fix $f\in\F$ and $\alpha\in(0,1)$, and write $\P_{f,c}$ also for the joint law of $\Dn$ and the injected noise. Let $\sdDA\geq0$ be a measurable function of $\Sn$ and the residuals $\hat e_i$ for $\s_i\in B(\s_0,h)$, using the same rule for all $c\geq0$, and suppose that $\sdDA$ is bounded in probability under $\P_{f,0}$. Let $\lnDA\geq1$ be deterministic, and consider the recovered interval $\mathbf{CI}_{\mathrm{recover}}^{\mathrm{DA}}(\alpha)$ in \eqref{eq CI recover DA GRD}. Then the following statements hold for every law of $\zeta$ in Example~\ref{ex shock GRD} with a continuous distribution function.
\begin{itemize}
    \item[(i)] If $\lnDA$ is bounded, then for every $\epsilon>0$ there exists a fixed $c_\epsilon>0$ such that, for every $c\geq c_\epsilon$,
    \begin{align*}
        \limsup_{n\to\infty}\P_{f,c}\big(\theta(\s_0)\in\mathbf{CI}_{\mathrm{recover}}^{\mathrm{DA}}(\alpha)\big)<\epsilon.
    \end{align*}
    \item[(ii)] If $\liminf_{n\to\infty}\P_{f,c}\big(\theta(\s_0)\in\mathbf{CI}_{\mathrm{recover}}^{\mathrm{DA}}(\alpha)\big)\geq1-\alpha$ for every $c\geq0$, then $\lnDA\to\infty$.
\end{itemize}
In particular, both statements hold for $\sdDA=\sdind$.
\end{theorem}
We can intuitively understand Theorem \ref{th inevitability} above as follows. In Example~\ref{ex shock GRD}, the regional shock shifts the estimator by $c(nh^d)^{-1/2}\zeta$, which is of the same order as its sampling error, and it leaves every residual in the window unchanged. An interval whose radius shrinks at the standard rate cannot see this shift, and for a large enough fixed $c$ the shift moves $\theta(\s_0)$ out of the interval. Only a radius of larger order than $(nh^d)^{-1/2}$ can absorb every such shift. Theorem~\ref{th inevitability} applies this argument to the recovered interval itself. With a bounded $\lnDA$, its radius is of the standard rate, so the interval falls under Theorem~\ref{th standard rate}. The insurance therefore needs a diverging factor if it is to cover regional shocks of every strength.

\subsection{A practical selection rule for a constant factor}
\label{sec ln selection}

Theorem \ref{th inevitability} rules out a bounded $\lnDA$ when the target is $1-\alpha$ under every regional shock. A bounded $\lnDA$ therefore calls for a different target and a condition on the second moment. We now fix $\lnDA=l$ and ask what coverage we can guarantee for a given value of the second moment $M_2(\sdDA)$ introduced in \eqref{eq M2 GRD}. When $\lnDA$ diverges, $M_2(\sdDA)$ governs the leading coverage error in Theorem \ref{prop DA GRD}. With $l$ fixed, it enters the asymptotic coverage bound itself. For a fixed tolerance $\gamma\in(0,1-\alpha)$, we choose the smallest $l\geq1$ for which this bound is at least $1-\alpha-\gamma$ whenever $M_2(\sdDA)\leq1$. A regional shock that the studentizer cannot see raises the second moment of $A_n/\sdDA$, and the stronger the shock, the larger the increase. The condition $M_2(\sdDA)\leq1$ therefore bounds the strength of the shock relative to the studentizer. This is consistent with Theorem \ref{th inevitability}.

Conditionally on $\Dn$, the injected noise is exactly Gaussian. Hence, for every $n$ and every $\lnDA$ that is measurable with respect to $\Dn$,
\begin{align*}
    \P\big(\theta(\s_0)\in\mathbf{CI}_{\mathrm{recover}}^{\mathrm{DA}}(\alpha)\big)=\P\Big(\Big|\Big(\frac{\mnDA}{nh^d}\Big)^{1/2}\frac{A_n}{\sdDA}+Z\Big|\leq\cv_{1-\alpha}\big(1/\sqrt{\lnDA}\big)\Big),
\end{align*}
where $Z\sim N(0,1)$ is independent of $\Dn$. For a constant $\lnDA=l$, the displacement inside the absolute value has second moment $(\lfloor nh^d/l\rfloor+1)(nh^d)^{-1}\E(A_n/\sdDA)^2$, which converges to $M_2(\sdDA)/l$. Its law is otherwise unrestricted. Moreover, $(nh^d)^{1/2}$ times the radius of $\mathbf{CI}_{\mathrm{recover}}^{\mathrm{DA}}(\alpha)$, divided by $\sdDA$, converges to $\cv_{1-\alpha}(1/\sqrt l)\sqrt l$. We choose $l=l^*$, the solution of the constrained optimization problem
\begin{align}
\label{eq ln problem}
    \min_{l\in[1,\infty)}\ \cv_{1-\alpha}(1/\sqrt l)\sqrt l\qquad\text{subject to}\qquad\inf_X\P\big(|X+Z|\leq\cv_{1-\alpha}(1/\sqrt l)\big)\geq1-\alpha-\gamma,
\end{align}
where the infimum is over all random variables $X$ that are independent of $Z\sim N(0,1)$ and satisfy $\E X^2=1/l$. The equality $\E X^2=1/l$ in \eqref{eq ln problem} entails no loss. Since $v\mapsto\P(|v+Z|\leq\cv_{1-\alpha}(1/\sqrt l))$ is non-increasing in $|v|$, rescaling $X$ to a larger second moment can only lower the coverage. Hence the infimum over $\E X^2=1/l$ equals the infimum over $\E X^2\leq1/l$, and the constraint protects every law of the displacement whose second moment does not exceed $1/l$. For the interval with $\lnDA=l^*$, the second moment of the actual displacement need not equal $1/l^*$. It enters only through its limit $M_2(\sdDA)/l^*$, see Theorem \ref{th ln selection}(ii). The objective is the asymptotic radius in units of $\sdDA(nh^d)^{-1/2}$. The constraint requires that the coverage target hold for every law of the displacement whose second moment corresponds to $M_2(\sdDA)=1$. The solution $l^*$ of \eqref{eq ln problem} depends only on $\alpha$ and $\gamma$, so the rule needs no estimation. Lemma \ref{lemma worst} in the Supplemental Appendix reduces the infimum to a minimization over one real variable, so \eqref{eq ln problem} is a one-dimensional numerical problem. Section \ref{sec 5} illustrates the solution of \eqref{eq ln problem} and the resulting radius and coverage by simulation.

\begin{theorem}
\label{th ln selection}
Fix $\alpha\in(0,1)$ and $\gamma\in(0,1-\alpha)$. Problem \eqref{eq ln problem} and the recovered interval have the following properties.
\begin{itemize}
    \item[(i)] Problem \eqref{eq ln problem} has a unique solution $l^*$. It is the smallest $l\geq1$ that satisfies the constraint, and every larger $l$ also satisfies the constraint.
    \item[(ii)] Fix $f\in\F$ and let $h=c_hn^{-1/(2S+d)}$. Suppose that $\sdDA>0$ holds $\P$-a.s.\ and that the limit $M_2(\sdDA)$ in \eqref{eq M2 GRD} exists. Let $\lnDA=l^*$. Then
    \begin{align*}
        \liminf_{n\to\infty}\P\big(\theta(\s_0)\in\mathbf{CI}_{\mathrm{recover}}^{\mathrm{DA}}(\alpha)\big)\geq\inf_X\P\big(|X+Z|\leq\cv_{1-\alpha}(1/\sqrt{l^*})\big),
    \end{align*}
    where the infimum is over all random variables $X$ that are independent of $Z\sim N(0,1)$ and satisfy $\E X^2=M_2(\sdDA)/l^*$.
    \item[(iii)] Under the conditions of (ii), the infimum in (ii), regarded as a function of the value $M_2(\sdDA)\in[0,\infty)$ in the constraint $\E X^2=M_2(\sdDA)/l^*$, is non-increasing. If, in addition, $M_2(\sdDA)\leq1$, then
    \begin{align*}
\liminf_{n\to\infty}\P\big(\theta(\s_0)\in\mathbf{CI}_{\mathrm{recover}}^{\mathrm{DA}}(\alpha)\big)\geq1-\alpha-\gamma.
    \end{align*}
\end{itemize}
For parts (ii) and (iii), the extreme case of inverse moments in Remark~\ref{remark inverse moment} is handled in Proposition~\ref{prop inverse localization}(ii).
\end{theorem}

Parts (ii) and (iii) hold whatever the law of $A_n/\sdDA$. The bound in (ii) cannot be improved with the second moment alone, since the least favorable law is attained (Lemma \ref{lemma worst}). The bound is an explicit non-increasing function of $M_2(\sdDA)$. For $M_2(\sdDA)>1$, the closer $\sdDA$ brings $M_2(\sdDA)$ to $1$, the higher the bound, and every $M_2(\sdDA)\leq1$ attains $1-\alpha-\gamma$. Suppose that the normalized conditional variance in \eqref{eq Omega GRD} satisfies $\Omega_{nh}\xrightarrow{\P}\bar\Omega\in(0,\infty)$. Under Assumption \ref{as smoothness GRD} and the bandwidth choice of Theorem \ref{th ln selection}, the squared standardized smoothing bias satisfies $nh^dB_h^2/\Omega_{nh}=o_{\P}(1)$ by \eqref{eq B bias bound}. Hence, if $\sdDA^2/\Omega_{nh}\xrightarrow{\P}1$ and both $(A_n/\sdDA)^2$ and $A_n^2/\Omega_{nh}$ are uniformly integrable, then $M_2(\sdDA)=1$. Any studentizer that does not underestimate the second moment of $A_n$ asymptotically also attains the full target.

\begin{remark}[Recovery of the optimal rate and the coverage--efficiency trade-off]
\label{rem rate recovery}
Suppose that the conditions of Theorem \ref{th ln selection}(iii) hold with $M_2(\sdDA)\leq1$, where $M_2$ is defined in \eqref{eq M2 GRD}, and that $\sdDA=O_{\P}(1)$. Then even an arbitrarily small fixed tolerance $\gamma\in(0,1-\alpha)$ suffices to recover the $S$-optimal rate. Setting $\lnDA=l^*(\alpha,\gamma)$ in \eqref{eq CI recover DA GRD} gives asymptotic coverage of at least $1-\alpha-\gamma$ and
\begin{align*}
    \mathrm{radius}\big(\mathbf{CI}^{\mathrm{DA}}_{\mathrm{recover}}(\alpha)\big)
    =\sdDA(nh^d)^{-1/2}\sqrt{l^*}\,\cv_{1-\alpha}\big(1/\sqrt{l^*}\big)\{1+o(1)\}
    =O_{\P}\big(n^{-S/(2S+d)}\big).
\end{align*}
This replaces the diverging factor $\sqrt{l_n}$ in \eqref{eq CI recover GRD} by a constant computable from $\alpha$ and $\gamma$ alone. A consistent spatial HAC estimator meets the second-moment restriction under the conditions above. No limiting law for $A_n/\sdDA$ is needed. For fixed $\alpha$, $l^*$ decreases with $\gamma$ until it reaches the lower bound of $1$ in \eqref{eq ln problem}. At $\alpha=0.05$, for example, increasing the coverage tolerance $\gamma$ from $0.01$ to $0.05$ reduces $l^*$ from $2.183$ to $1$. The corresponding coverage targets $1-\alpha-\gamma$ are $94\%$ and $90\%$, respectively. In fact, \eqref{eq Lambda formula} shows that $l^*$ first reaches $1$ at $\gamma\approx0.0287$.
\end{remark}

\section{Small Noise Injection: Enhancing Finite-Sample Coverage and Derandomization}
\label{sec 4}
We inherit the setting and notation of Section \ref{sec enhancement}, with a general studentizer $\sdDA>0$ that includes $\sdind$ as a special case. Throughout this section, $\lnDA$ is deterministic. It is either a deterministic sequence as in Theorems \ref{th 1 GRD} and \ref{prop DA GRD}, or the constant solution of \eqref{eq ln problem}. Since the device of this section operates only on the auxiliary Gaussian randomization, Theorem \ref{th small noise} holds for every $n$, every $f\in\F$ and every dependence structure of the errors.

\subsection{The small-noise interval}
\label{sec 4.1}
The center of $\mathbf{CI}_{\mathrm{recover}}^{\mathrm{DA}}(\alpha)$ is random because it carries the average of the injected noise. We shrink the variance of the injected noise by a factor $\kappa$ and keep the radius unchanged:
\begin{align}
\label{eq noise small GRD}
    G_{in}^{(\kappa)}\mid\Dn&\overset{\mathrm{iid}}{\sim}N\big(0,\kappa(\sdDA)^2\big),\qquad i=1,\ldots,\mnDA,\qquad \bar G_n^{(\kappa)}:=\frac{1}{\mnDA}\sum_{i=1}^{\mnDA}G_{in}^{(\kappa)},\\
\label{eq CI small GRD}
    \mathbf{CI}_{\mathrm{small}}^{\mathrm{DA}}(\alpha,\kappa)&=\Big[\hat\theta_h-\bar G_n^{(\kappa)}\pm\Big\{\sdDA\,\cv_{1-\alpha}\big(1/\sqrt{\lnDA}\big)\Big\}(\mnDA)^{-\frac12}\Big].
\end{align}
For $\kappa=1$, \eqref{eq CI small GRD} coincides with \eqref{eq CI recover DA GRD}.

Fix $\kappa\in(0,1]$ and condition on $\Dn$. We ask how far $\hat\theta_h$ can be from $\theta(\s_0)$ while the interval still covers $\theta(\s_0)$ with probability at least $1-\alpha$. Theorem \ref{th small noise} shows that reducing $\kappa$ expands this range at every sample size without changing the radius. This matters when strong dependence puts $\hat\theta_h$ far from $\theta(\s_0)$ in the observed sample.


We use the following notation,
\begin{align}
\label{eq:scales GRD}
    \snDA:=\frac{\sdDA}{\sqrt{\mnDA}},\qquad \rnDA:=\snDA\,\cv_{1-\alpha}\big(1/\sqrt{\lnDA}\big),\qquad d_n(f):=\frac{\hat\theta_h-\theta(\s_0)}{\snDA}.
\end{align}
Here $\snDA$ is the standard deviation of the average of the injected noise for $\kappa=1$, $\rnDA$ is the radius of \eqref{eq CI small GRD}, and the displacement $d_n(f)$ is the estimation error of $\hat\theta_h$ measured in units of $\snDA$. Conditionally on $\Dn$, the injected noise is the only source of randomness, and the data enter the coverage only through $d_n(f)$. Spatial dependence that $\sdDA$ ignores or misjudges affects the coverage only through the law of $d_n(f)$. Theorems \ref{th 1 GRD} and \ref{prop DA GRD} rest on $d_n(f)\to0$ in probability, and Theorem \ref{th ln selection} controls $d_n(f)$ through its second moment only. In finite samples, strong spatial dependence can inflate the stochastic scale of $\hat\theta_h$ relative to $\snDA$, so that $d_n(f)$ remains non-negligible. Theorem \ref{th small noise} addresses this case for every sample size.

\subsection{Non-asymptotic stability and finite-sample protection}
\label{sec 4.2}
We now state what is gained by reducing $\kappa$. At every sample size and under every dependence structure of the errors, a smaller $\kappa$ stabilizes the center and lets the interval tolerate larger displacements $d_n(f)$, while its radius stays the same.

\begin{theorem}[Non-asymptotic stability and finite-sample protection]
\label{th small noise}
Fix $\alpha\in(0,1/2)$, $n\geq1$, $f\in\F$ and $\kappa\in(0,1]$, and let $\lnDA$ be deterministic. Suppose $\sdDA>0$ $\P$-a.s. Then $\mathbf{CI}_{\mathrm{small}}^{\mathrm{DA}}(\alpha,\kappa)$ has the following properties.
\begin{itemize}
\rm{\item[(i)] (\textbf{Stability enhancement})}
\begin{equation}\label{eq:small-stability GRD}
\E\big[\hat\theta_h-\bar G_n^{(\kappa)}\mid\Dn\big]=\hat\theta_h,
\qquad
\mathrm{Var}\big(\hat\theta_h-\bar G_n^{(\kappa)}\mid\Dn\big)=\frac{\kappa(\sdDA)^2}{\mnDA}.
\end{equation}
\item[(ii)] (\textbf{Undercoverage protection})
\begin{equation}\label{eq:small-protection GRD}
\P\big(\theta(\s_0)\in\mathbf{CI}_{\mathrm{small}}^{\mathrm{DA}}(\alpha,\kappa)\big)\;\geq\;(1-\alpha)\,\P\Big(|d_n(f)|\leq\sqrt\kappa\,\cv^{-1}_{1-\alpha}\big(\cv_{1-\alpha}(1/\sqrt{\lnDA})/\sqrt\kappa\big)\Big),
\end{equation}
\textit{where $\cv^{-1}_{1-\alpha}$ is the inverse of the strictly increasing function $\cv_{1-\alpha}$ on $[0,\infty)$.}
\item[(iii)] (\textbf{Expanding tolerance}) \textit{The tolerance $\sqrt\kappa\,\cv^{-1}_{1-\alpha}(\cv_{1-\alpha}(1/\sqrt{\lnDA})/\sqrt\kappa)$ in \eqref{eq:small-protection GRD} equals $1/\sqrt{\lnDA}$ for $\kappa=1$, increases strictly as $\kappa$ decreases in $(0,1]$, and satisfies}
\[
\cv_{1-\alpha}\big(1/\sqrt{\lnDA}\big)-z_{1-\alpha/2}\sqrt\kappa\;\leq\;\sqrt\kappa\,\cv^{-1}_{1-\alpha}\big(\cv_{1-\alpha}(1/\sqrt{\lnDA})/\sqrt\kappa\big)\;<\;\cv_{1-\alpha}\big(1/\sqrt{\lnDA}\big).
\]
\textit{Consequently, the lower bound in \eqref{eq:small-protection GRD} is non-decreasing as $\kappa$ decreases in $(0,1]$.}
\item[(iv)] (\textbf{Invariant radius})
\begin{equation}\label{eq:small-radius GRD}
\frac{\mathrm{radius}\big(\mathbf{CI}^{\mathrm{DA}}_{\mathrm{recover}}(\alpha)\big)}{\mathrm{radius}\big(\mathbf{CI}^{\mathrm{DA}}_{\mathrm{small}}(\alpha,\kappa)\big)}=1,\quad a.s.\text{-}\P.
\end{equation}
\end{itemize}
\end{theorem}

\paragraph{Undercoverage occurs only beyond the tolerance} By Theorem \ref{th small noise}(ii), finite-sample undercoverage can only come from displacements larger than the tolerance
\[
    \sqrt\kappa\,\cv^{-1}_{1-\alpha}(\cv_{1-\alpha}(1/\sqrt{\lnDA})/\sqrt\kappa).
\]
As long as $|d_n(f)|$ stays within the tolerance, the conditional coverage given $\Dn$ is at least $1-\alpha$, whatever the spatial dependence. With $\kappa=1$, the interval tolerates displacements only up to $1/\sqrt{\lnDA}$, the standardized bias bound of the folded-normal calibration. A smaller $\kappa$ moves the tolerance towards the radius. In units of $\snDA$, the radius is $\cv_{1-\alpha}(1/\sqrt{\lnDA})$, and by Theorem \ref{th small noise}(iii) the gap between the radius and the tolerance is at most $z_{1-\alpha/2}\sqrt\kappa$. The radius itself does not change. The tolerance depends only on $\alpha$, $\lnDA$ and $\kappa$, and not on $d$ or $S$.

\paragraph{Division of labour between $\kappa$ and $\lnDA$} $\kappa$ sets the tolerance relative to the radius, whereas $\lnDA$ sets the scale of the displacement relative to the radius. Indeed, by \eqref{eq:scales GRD} and the definitions of $A_n$ and $\mnDA$,
\[
\E\big[d_n(f)^2\big]=\frac{\mnDA}{nh^d}\,\E\big(A_n/\sdDA\big)^2\leq\Big(\frac{1}{\lnDA}+\frac{1}{nh^d}\Big)\E\big(A_n/\sdDA\big)^2.
\]
Displacements beyond the whole radius cannot be absorbed by shrinking the noise. Such displacements reflect severe under-studentization and are controlled by $\lnDA$, or by a dependence-aware $\sdDA$ as in Section \ref{sec enhancement}, rather than by $\kappa$. The two devices therefore work in two steps. First, $\lnDA$ or a dependence-aware studentizer brings the displacement within the radius. Then $\kappa$ raises the tolerance from $1/\sqrt{\lnDA}$ towards the radius without making the interval longer.

\paragraph{Choice of $\kappa$} $\kappa$ is not a tuning parameter in the usual sense. By Theorem \ref{th small noise}, a smaller but positive $\kappa$ never weakens any of its guarantees: the conditional variance of the center decreases, the tolerance increases strictly, the lower bound in \eqref{eq:small-protection GRD} does not decrease, and the radius does not change. The only restriction is that $\kappa$ be a fixed positive number. A smaller $\kappa$ also requires no additional auxiliary draws. Section \ref{sec 4.3} shows how far $\kappa$ can be reduced while the bound $1-\alpha-\gamma$ of Theorem \ref{th ln selection}(iii) is kept.

\subsection{Small noise with the constant \texorpdfstring{$l^*$}{l*} of Section \ref{sec ln selection}}
\label{sec 4.3}
Theorem \ref{th small noise} shows that the tolerance expands as $\kappa$ decreases. Yet whenever $|\hat\theta_h-\theta(\s_0)|>\rnDA$, the conditional coverage given $\Dn$ tends to zero as $\kappa\downarrow0$. A second-moment bound allows such displacements. We therefore set $\lnDA=l^*$, the solution of \eqref{eq ln problem}, and ask how small $\kappa$ can be without losing the coverage guarantee in Theorem \ref{th ln selection}(iii). With the noise scaled by $\sqrt\kappa$, the constraint in \eqref{eq ln problem} becomes
\begin{align}
\label{eq ln constraint kappa}
    \inf_X\P\big(|X+\sqrt\kappa Z|\leq\cv_{1-\alpha}(1/\sqrt{l^*})\big)\geq1-\alpha-\gamma,
\end{align}
where the infimum is over all random variables $X$ that are independent of $Z\sim N(0,1)$ and satisfy $\E X^2=1/l^*$. We define
\begin{align}
\label{eq kappa0}
    \kappa_0:=\inf\Big\{\kappa\in(0,1]:\ \text{\eqref{eq ln constraint kappa} holds with $\kappa$ replaced by $\kappa'$, for every }\kappa'\in[\kappa,1]\Big\}.
\end{align}
Since $l^*$ satisfies the constraint of \eqref{eq ln problem}, \eqref{eq ln constraint kappa} holds at $\kappa=1$, so $\kappa_0\in[0,1]$ is well defined. Like the solution of \eqref{eq ln problem}, $\kappa_0$ depends only on $\alpha$ and $\gamma$, so it is computed once and needs no data.

\medskip
\noindent\rule{\linewidth}{1.2pt}
\vspace{-0.6em}

\noindent\textbf{Computation of $\kappa_0$.} The value $\kappa_0$ and the noise factor $\kappa$ are obtained in the following steps.
\begin{itemize}
    \item[] \textbf{Step 1.} Solve \eqref{eq ln problem} for $l^*$.
    \item[] \textbf{Step 2.} For a given $\kappa\in(0,1]$, evaluate the infimum in \eqref{eq ln constraint kappa} by a minimization over one real variable, as explained in Remark \ref{rem step2}.
    \item[] \textbf{Step 3.} Repeat Step 2 on a fine grid of values of $\kappa$, starting at one and moving down. If \eqref{eq ln constraint kappa} fails at some grid point, locate $\kappa_0$ by bisection between the first such grid point and the preceding one.
    \item[] \textbf{Step 4.} If $\kappa_0$ was located in Step 3, set $\kappa=\kappa_0$. Otherwise, set $\kappa$ equal to the smallest grid point, which is a fixed positive number not smaller than $\kappa_0$.
\end{itemize}
\vspace{-0.4em}
\noindent\rule{\linewidth}{1.2pt}
\medskip

\begin{remark}[Evaluation of the infimum in Step 2]
\label{rem step2}
Dividing the inequality in \eqref{eq ln constraint kappa} by $\sqrt\kappa$ turns it into the constraint of \eqref{eq ln problem} with the threshold $\cv_{1-\alpha}(1/\sqrt{l^*})/\sqrt\kappa$ and the second moment $1/(l^*\kappa)$. The worst case over all laws of $X$ with a given second moment is attained by a law under which $X^2$ is supported on $\{0,\beta\}$ for some $\beta>0$, so the infimum reduces to a minimization over one real variable. Lemma \ref{lemma worst}(a) gives the explicit formula, and its proof holds for every positive threshold.
\end{remark}

\noindent For instance, when $\alpha=0.05$ and $\gamma=0.01$, we have $l^*=2.183$ and $\kappa_0=0.0505$.

\begin{theorem}[Small noise with the constant $l^*$]
\label{th small ln}
Fix $\alpha\in(0,1/2)$ and $\gamma\in(0,1-\alpha)$. Set $\lnDA=l^*$, the solution of \eqref{eq ln problem}. Fix $f\in\F$ and let $h=c_hn^{-1/(2S+d)}$. Suppose that $\sdDA>0$ holds $\P$-a.s.\ and that the limit $M_2(\sdDA)$ in \eqref{eq M2 GRD} exists. Then $\mathbf{CI}_{\mathrm{small}}^{\mathrm{DA}}(\alpha,\kappa)$ has the following properties.
\begin{itemize}
    \item[(i)] For every fixed $\kappa\in(0,1]$,
    \begin{align*}
        \liminf_{n\to\infty}\P\big(\theta(\s_0)\in\mathbf{CI}_{\mathrm{small}}^{\mathrm{DA}}(\alpha,\kappa)\big)\geq\inf_X\P\big(|X+\sqrt\kappa Z|\leq\cv_{1-\alpha}(1/\sqrt{l^*})\big),
    \end{align*}
    where the infimum is over all random variables $X$ that are independent of $Z\sim N(0,1)$ and satisfy $\E X^2=M_2(\sdDA)/l^*$. The infimum does not increase when $M_2(\sdDA)$ in the constraint $\E X^2=M_2(\sdDA)/l^*$ is replaced by a larger number.
    \item[(ii)] Every fixed $\kappa\in(0,1]$ with $\kappa\geq\kappa_0$ satisfies \eqref{eq ln constraint kappa}. If, in addition, $M_2(\sdDA)\leq1$, then
    \begin{align*}
        \liminf_{n\to\infty}\P\big(\theta(\s_0)\in\mathbf{CI}_{\mathrm{small}}^{\mathrm{DA}}(\alpha,\kappa)\big)\geq1-\alpha-\gamma.
    \end{align*}
    \item[(iii)] If $\kappa_0>0$, then among all $\kappa\in[\kappa_0,1]$, the value $\kappa=\kappa_0$ gives the smallest conditional variance of the center in Theorem \ref{th small noise}(i), the largest tolerance in Theorem \ref{th small noise}(iii) and the largest lower bound in \eqref{eq:small-protection GRD}, and it keeps the guarantee in (ii).
\end{itemize}
For parts (i) and (ii), the extreme case of inverse moments in Remark~\ref{remark inverse moment} is handled in Proposition~\ref{prop inverse localization}(ii).
\end{theorem}

The condition $M_2(\sdDA)\leq1$ in Theorem \ref{th small ln}(ii) covers consistent studentization. Under the conditions stated after Theorem \ref{th ln selection}, a consistent studentizer gives $M_2(\sdDA)=1$, and any studentizer that asymptotically does not underestimate the second moment of $A_n$ gives ${M_2(\sdDA)\leq1}$. When $M_2(\sdDA)>1$, part (i) still gives an explicit lower bound that is non-increasing in $M_2(\sdDA)$. Theorem \ref{th small ln} joins the two guarantees. With $l^*$ chosen by \eqref{eq ln problem} and $\kappa=\kappa_0$, the recovered interval needs only second-moment information to meet the coverage target $1-\alpha-\gamma$ of Section \ref{sec ln selection}. Among all $\kappa\in[\kappa_0,1]$, $\kappa_0$ also gives the strongest finite-sample protection in Theorem \ref{th small noise}, and the radius is the same. Reducing $\kappa$ to $\kappa_0$ derandomizes the center at no cost to the guarantee of Section \ref{sec ln selection}. For a fixed $\kappa\in(0,\kappa_0)$, Theorem \ref{th small noise} still applies in full, and the center is even more stable. The target $1-\alpha-\gamma$ is secured on $[\kappa_0,1]$, and this is why $\kappa_0$ is the recommended choice.

\subsection{Why not set \texorpdfstring{$\kappa=0$}{kappa = 0}?}
\label{sec 4.4}
Setting $\kappa=0$ in \eqref{eq CI small GRD} would remove the injected noise altogether and leave the radius unchanged.

Consider first the setting of Theorem~\ref{th 1 GRD}, with $\sdDA=\sdind$ and $\lnDA=l_n\to\infty$. By \eqref{eq:scales GRD},
\[
    \frac{\hat\theta_h-\theta(\s_0)}{\rnDA}
    =\frac{d_n(f)}{\cv_{1-\alpha}(1/\sqrt{\lnDA})}
    \xrightarrow{\P}0,
\]
since $d_n(f)=o_{\P}(1)$ and the denominator on the right tends to $z_{1-\alpha/2}>0$. Moreover, D3 and $\mnDA=o(nh^d)$ give $(nh^d)^{1/2}\rnDA\xrightarrow{\P}\infty$. The interval centered at $\hat\theta_h$ is therefore trivial in the sense of Section~\ref{sec 2}. Its coverage tends to one at every nominal level, so $\alpha$ no longer controls the limiting coverage.

Now let $\lnDA=l^*$ as in Theorem~\ref{th small ln}. Here we may lose the coverage guarantee itself. Write $c^*:=\cv_{1-\alpha}(1/\sqrt{l^*})$. At $\kappa=0$, the left-hand side of \eqref{eq ln constraint kappa} equals
\[
    \inf_{X:\,\E X^2=1/l^*}\P\big(|X|\leq c^*\big)
    =1-\frac{1}{l^*(c^*)^2}.
\]
Indeed, Chebyshev's inequality gives the lower bound. To see that it is sharp, note that $c^*>1/\sqrt{l^*}$ by Lemma~\ref{lemma folded}(b). For any $\beta>(c^*)^2$, let $X^2$ take the value $\beta$ with probability $1/(l^*\beta)$ and zero otherwise. The coverage is $1-1/(l^*\beta)$, which tends to the lower bound as $\beta\downarrow(c^*)^2$. Hence,
\begin{align}
\text{\eqref{eq ln constraint kappa} holds at $\kappa=0$} \ \  \text{if and only if} \ \  \sqrt{l^*}\,c^*\geq\frac{1}{\sqrt{\alpha+\gamma}}.
\end{align}
At $\alpha=0.05$, this condition fails for every $\gamma$ between $0.01$ and $0.05$. These are the two tolerances used in Remark~\ref{rem rate recovery}. Indeed, increasing $\gamma$ relaxes the constraint in \eqref{eq ln problem}, so the minimized radius $\sqrt{l^*}\,c^*$ cannot increase. For $0.01\leq\gamma\leq0.03$, the left-hand side cannot exceed its value at $\gamma=0.01$, which is about $3.449$, while the right-hand side is at least $1/\sqrt{0.08}>3.53$. For $0.03\leq\gamma\leq0.05$, Remark~\ref{rem rate recovery} implies $l^*=1$ , thus the left-hand side is $\cv_{0.95}(1)\simeq2.646$ and the right-hand side is at least $1/\sqrt{0.10}>3.16$.

Take $\gamma=0.01$, for instance. Removing the noise at the same radius would lower the worst-case coverage in \eqref{eq ln constraint kappa} from $94\%$ to $91.59\%$. Consider a symmetric interval centered at $\hat\theta_h$ whose radius is a constant multiple of $\sdDA(nh^d)^{-1/2}$. If only the second moment is known, the smallest multiple that guarantees $94\%$ coverage is $1/\sqrt{\alpha+\gamma}\simeq4.082$. Under the same restriction $M_2(\sdDA)\leq1$, Theorem~\ref{th small ln}(ii) gives the same guarantee for \eqref{eq CI small GRD} with $\kappa=\kappa_0$. Its asymptotic radius is only $\sqrt{l^*}\,c^*\simeq3.449$. Keeping the estimator, bandwidth and studentizer fixed, we thus shorten the interval asymptotically by $1-\sqrt{l^*(\alpha+\gamma)}\,c^*\simeq15.5\%$.

\filbreak
\section{Simulation}
\label{sec 5}
The core points of the simulations exhibited in this section can be summarized as follows: 
\begin{itemize}
    \item (\textbf{Goal}) We aim to investigate how much insurance validity recovery (VR) provides against undercoverage in finite samples. We stress-test VR in a standard spatial RD design under two classical models of spatial dependence and three types of shocks.
    \item (\textbf{Comparison method}) Since VR is regarded as insurance for conventional approaches, our main comparison is between a conventional method and the same method with VR, holding the estimator, bandwidth, and studentizer fixed.
\end{itemize}
Section \ref{sec 5.1} considers spatial correlation of increasing strength, and Section \ref{sec 5.2} adds the regional shocks of Sections \ref{sec 2} and \ref{sec D2 sufficient} to it. Section \ref{sec 5.3} compares the anchor and the recovered intervals across studentizers.

\paragraph{Design} All simulations share the following design.
\begin{itemize}
    \item \textbf{Locations.} Let $d=2$, and write $\s=(s_1,s_2)^\top$ for a point of $[0,1]^2$. The locations $\s_1,\ldots,\s_n$ are independent and uniformly distributed on $[0,1]^2$, and their physical coordinates are $\lambda_n\s_i$ with $\lambda_n=n^{1/2}$, so that the locations have unit density in physical units. The treated region is $A=[0.5,0.95]\times[0.05,0.95]$, and $\s_0=(0.5,0.5)^\top$. Within every estimation window below, the border is the line $\{\s:s_1=0.5\}$.
    \item \textbf{Regression functions.} With $t:=s_1-0.5$,
    \begin{align*}
        m_1(\s)&=0.52+0.84t-3.00t^2+7.99t^3-9.01t^4+3.56t^5+0.1\sin(2\pi s_2),\\
        m_2(\s)&=0.48+1.27t+7.18t^2+20.21t^3+21.54t^4+7.33t^5+0.1\sin(2\pi s_2).
    \end{align*}
    The polynomials in $t$ are those of the design of \citeA{lee2008randomized} used by \citeA{calonico2014robust}. The last term varies along the border and is common to both sides, so that $\theta(\s_0)=0.04$.
    \item \textbf{Estimator.} We use $S=2$, the triangular kernel $K(\bu)=(1-\|\bu\|)_+$ and $h=n^{-1/6}$, that is, $c_h=1$. The window $B(\s_0,h)$ contains about $\pi n^{2/3}$ units on average, and its physical radius is $\lambda_nh=n^{1/3}$.
    \item \textbf{Studentizers.} We use $\sdind$ of \eqref{eq sd ind GRD} and the spatial HAC estimator $\sdDA$ of \eqref{eq sd DA GRD} with the product Bartlett weights of \citeA{conley1999gmm} in physical coordinates and the distance bandwidth $b_n=\lambda_nh/2$, half the physical radius of the window.
    \item \textbf{Replications.} Each design is replicated 2000 times. The locations are redrawn in every replication, and within a replication all intervals use the same errors.
\end{itemize}

\paragraph{Intervals} Throughout this section, $\alpha=0.05$ and $\gamma=0.01$. For each of the two studentizers, we compute the following four intervals.
\begin{itemize}
    \item[(a)] The anchor \eqref{eq CI feasible GRD}, with $\sdind$ replaced by $\sdDA$ in the second case. With $S=p+1$ and a common bandwidth for the point estimator and the bias correction, the version with $\sdind$ is the robust bias-corrected interval of \citeA{cattaneo2025location}, and the version with $\sdDA$ pairs it with a spatial HAC estimator, as their Section 8.5 suggests. The figures label both ``CTY (alone)''.
    \item[(b)] The undersmoothed anchor, which is the interval in (a) with $h$ replaced by $h/2$, that is, with $c_h=0.5$. The distance bandwidth $b_n$ of $\sdDA$ keeps its value for $h$, so that only the bandwidth of the estimator changes.
    \item[(c)] The small-noise interval $\mathbf{CI}_{\mathrm{small}}^{\mathrm{DA}}(\alpha,\kappa)$ of \eqref{eq CI small GRD} with the deterministic sequence $\lnDA=n^{0.1}$ and $\kappa=0.1$.
    \item[(d)] The small-noise interval $\mathbf{CI}_{\mathrm{small}}^{\mathrm{DA}}(\alpha,\kappa_0)$ with $\lnDA=l^*=2.183$ and $\kappa_0=0.0505$ from Section \ref{sec 4.3}, the recommended choice of Theorem \ref{th small ln}.
\end{itemize}
The figures label (b) ``CTY (alone), undersmoothed'' and (c) and (d) ``CTY + VR'', where VR stands for validity recovery. In (c) and (d), $\sdDA$ in \eqref{eq CI small GRD} stands for either studentizer, as in Section \ref{sec 4}. By Theorem \ref{th small noise}(i), the conditional standard deviation of the center is $\sqrt\kappa/\cv_{1-\alpha}(1/\sqrt{\lnDA})$ times the radius. This ratio is about $0.10$ in (d) and $0.13$ in (c), so the center moves little with the draw of the noise.

\paragraph{Oracle interval} As the benchmark of length, we use the oracle interval
\begin{align}
\label{eq CI oracle}
    \mathbf{CI}_{\mathrm{oracle}}(\alpha):=\Big[\hat\theta_h-B_h\pm z_{1-\alpha/2}\,\Omega_{nh}^{\frac12}(nh^d)^{-\frac12}\Big],
\end{align}
where $B_h$ is the exact conditional bias of Section \ref{sec 2} and $\Omega_{nh}$ is defined in \eqref{eq Omega GRD}. It uses the estimator and the bandwidth of the anchor, removes the smoothing bias exactly and is studentized by the true conditional standard deviation of $\hat\theta_h$. In the simulations, $\Omega_{nh}=nh^d\sum_{i=1}^n\sum_{j=1}^nw_{ih}w_{jh}(\Sigma_n)_{ij}$ is computed in every replication from the known conditional covariance matrix $\Sigma_n$ of the errors, defined in Section \ref{sec D2 sufficient}. The interval is infeasible in applications, and its length does not depend on $B_h$.

\subsection{Spatial correlation of increasing strength}
\label{sec 5.1}

We take $n\in\{300,500,1000,1500,2000\}$, so that the estimation window contains about 141 to 499 units on average and its physical radius grows from 6.7 to 12.6. We consider the following two error designs, each at three strengths.
\begin{itemize}
    \item \textbf{Geographic decay.} The errors follow the stationary Gaussian background field of Example \ref{ex county} with $\sigma_\varepsilon^2=1$ and without county shocks, so that their covariance is $\exp(-\|\y\|/\ell)$ at physical lag $\y$. Following \citeA{kelly2019standard}, we report the strength by the range $2\ell$, the distance at which the correlation falls to about $0.14$, and set $2\ell\in\{2,5,10\}$. Since the physical radius of the window lies between 6.7 and 12.6, the largest range is comparable with the window itself.
    \item \textbf{Weight matrix.} The errors follow the spatial autoregression of Example \ref{ex SAR}, $\mathbf e_n=(\mathbf I_n-\rho\mathbf W_n)^{-1}\mathbf u_n$, where $\mathbf u_n$ has independent standard normal entries and $\mathbf W_n$ is the row-normalized matrix of the four nearest neighbours in physical distance. We set $\rho\in\{0.5,0.8,0.95\}$. The matrix $\mathbf W_n$ is asymmetric, and its column sums reach two in our draws, so these values go beyond the sufficient condition $|\rho|c_W<1$ of Example \ref{ex SAR}.
\end{itemize}
\subsubsection{Coverage}
\label{sec 5.1.1}

\begin{figure}[H]
\centering
\includegraphics[width=0.9\textwidth]{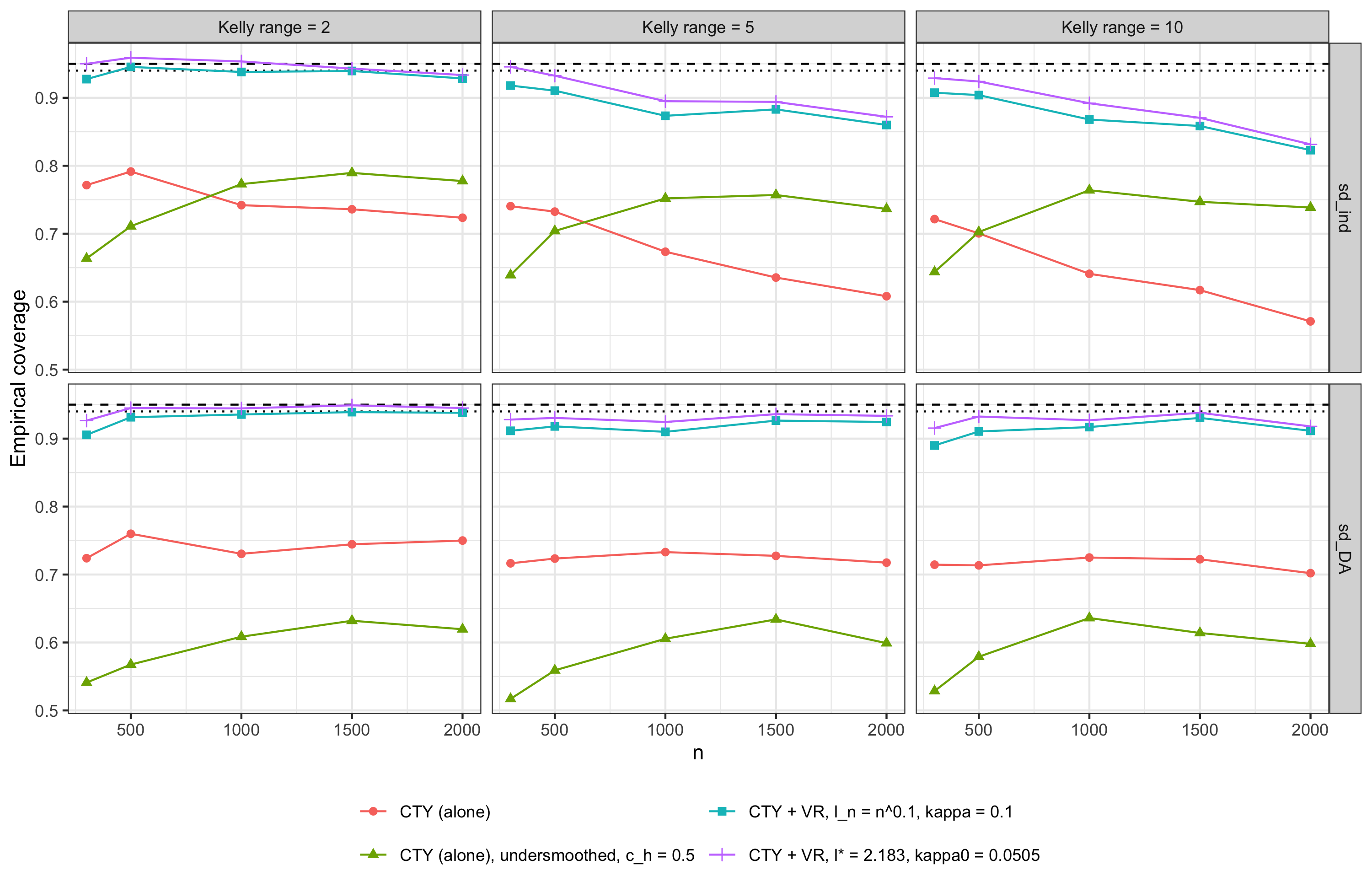}
\caption{Empirical coverage under the exponential field. Rows: studentizer. Columns: range $2\ell$. Dashed line: $1-\alpha=0.95$. Dotted line: $1-\alpha-\gamma=0.94$.}
\label{fig cov exp}
\end{figure}

\begin{figure}[H]
\centering
\includegraphics[width=0.9\textwidth]{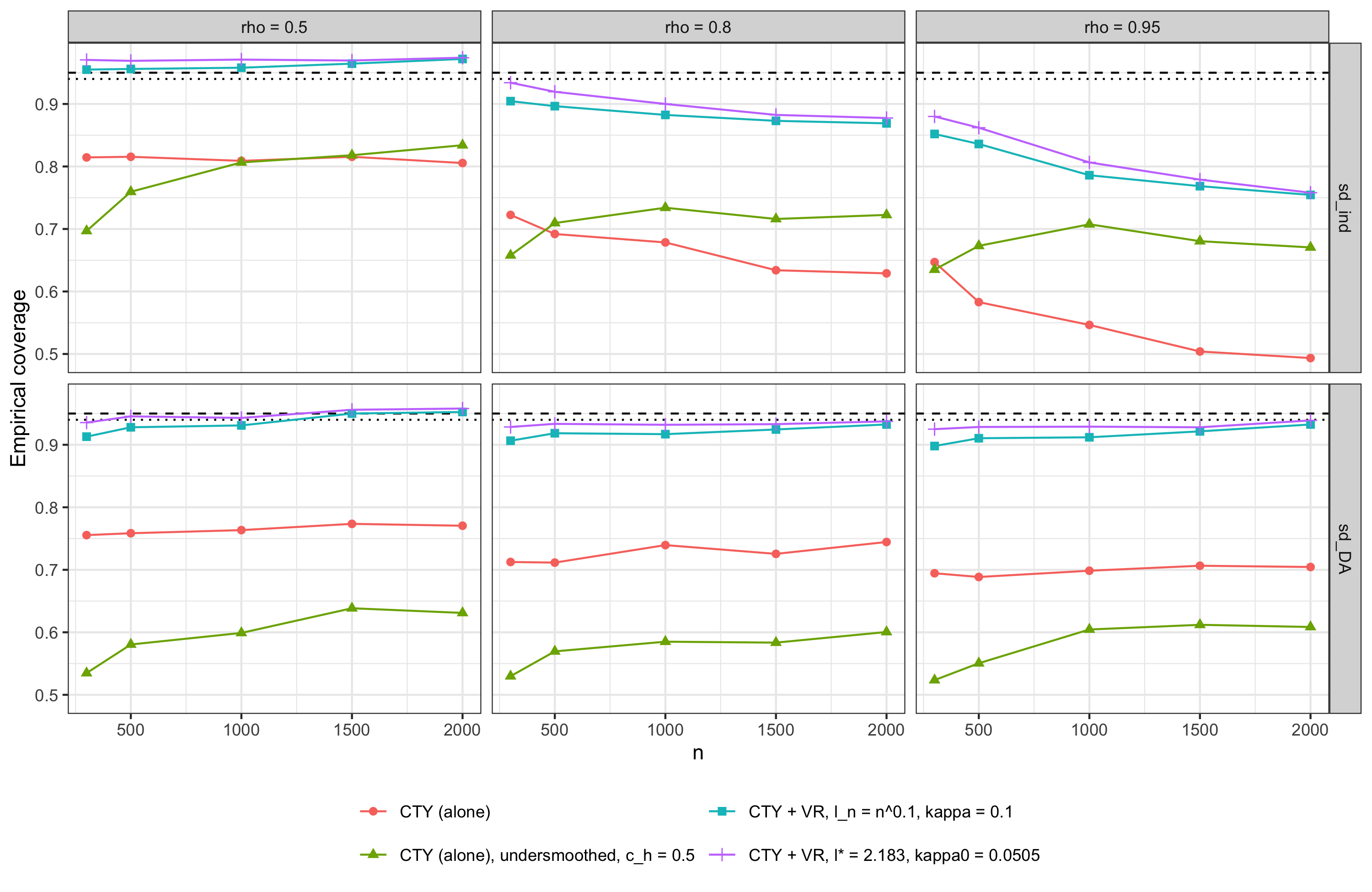}
\caption{Empirical coverage under the spatial autoregression. Rows: studentizer. Columns: $\rho$. Dashed line: $1-\alpha=0.95$. Dotted line: $1-\alpha-\gamma=0.94$.}
\label{fig cov sar}
\end{figure}

We first compare the intervals by the following criterion.
\begin{itemize}
    \item \textbf{Criterion of coverage.} An interval performs better the closer its empirical coverage is to the nominal level $1-\alpha$. Figures \ref{fig cov exp} and \ref{fig cov sar} mark $1-\alpha$ and the target $1-\alpha-\gamma$ of Theorems \ref{th ln selection} and \ref{th small ln}.
\end{itemize}

In summary, by the criterion of coverage, applying validity recovery to the anchor with $\sdDA$ brings the coverage close to the nominal level in all six settings and from $n=300$ on. As Section \ref{sec enhancement} shows, modeling the dependence is a powerful boost rather than a necessity. The recovered intervals reach this level with a studentizer that understates the standard deviation of $\hat\theta_h$ by $37\%$ to $48\%$ (Section \ref{sec 5.1.2}). Without validity recovery, the anchor and the undersmoothed anchor with the same studentizer remain between $52\%$ and $78\%$ at every sample size.

With $\sdDA$, both recovered intervals stay close to the nominal level in all six settings and at every sample size. The coverage of the interval (d) lies between $91.5\%$ and $96\%$, and that of the interval (c) between $89\%$ and $95.5\%$. This holds from $n=300$ on, where the estimation window contains about 141 units. The anchor with the same studentizer covers between $69\%$ and $78\%$, and its coverage does not improve as $n$ grows.

The two rows of each figure show the role of modeling the dependence. The same HAC estimator that leaves the anchor at $69\%$ to $78\%$ brings the recovered intervals to the nominal level. In the conventional route, modeling the dependence is a prerequisite, and it does not restore the coverage. For the interval in \eqref{eq CI recover DA GRD}, Corollary \ref{corollary DA GRD} shows that, under its conditions, a reduction in $M_2$ (see \eqref{eq M2 GRD}) raises coverage for all sufficiently large $n$. Figures \ref{fig cov exp} and \ref{fig cov sar} examine this effect empirically for the small-noise intervals (c) and (d). At $\rho=0.5$, $\sdind$ already gives $95\%$ to $97.5\%$, and $\sdDA$, which is smaller than $\sdind$ there (Section \ref{sec 5.1.2}), moves the coverage towards the nominal level. At longer ranges and larger $\rho$, $\sdind$ understates the standard deviation of $\hat\theta_h$ more strongly, and the enhancement grows accordingly. At $n=2000$, replacing $\sdind$ by $\sdDA$ raises the coverage of the interval (d) from $83\%$ to $92\%$ at range 10 and from $76\%$ to $94\%$ at $\rho=0.95$. At the same points, the anchor covers $57\%$ and $49\%$ with $\sdind$.

Undersmoothing does not restore the coverage of the anchor. With $h$ replaced by $h/2$, the anchor covers between $52\%$ and $64\%$ with $\sdDA$, which is below the anchor itself.

\subsubsection{Interval length}
\label{sec 5.1.2}

\begin{figure}[H]
\centering
\includegraphics[width=0.9\textwidth]{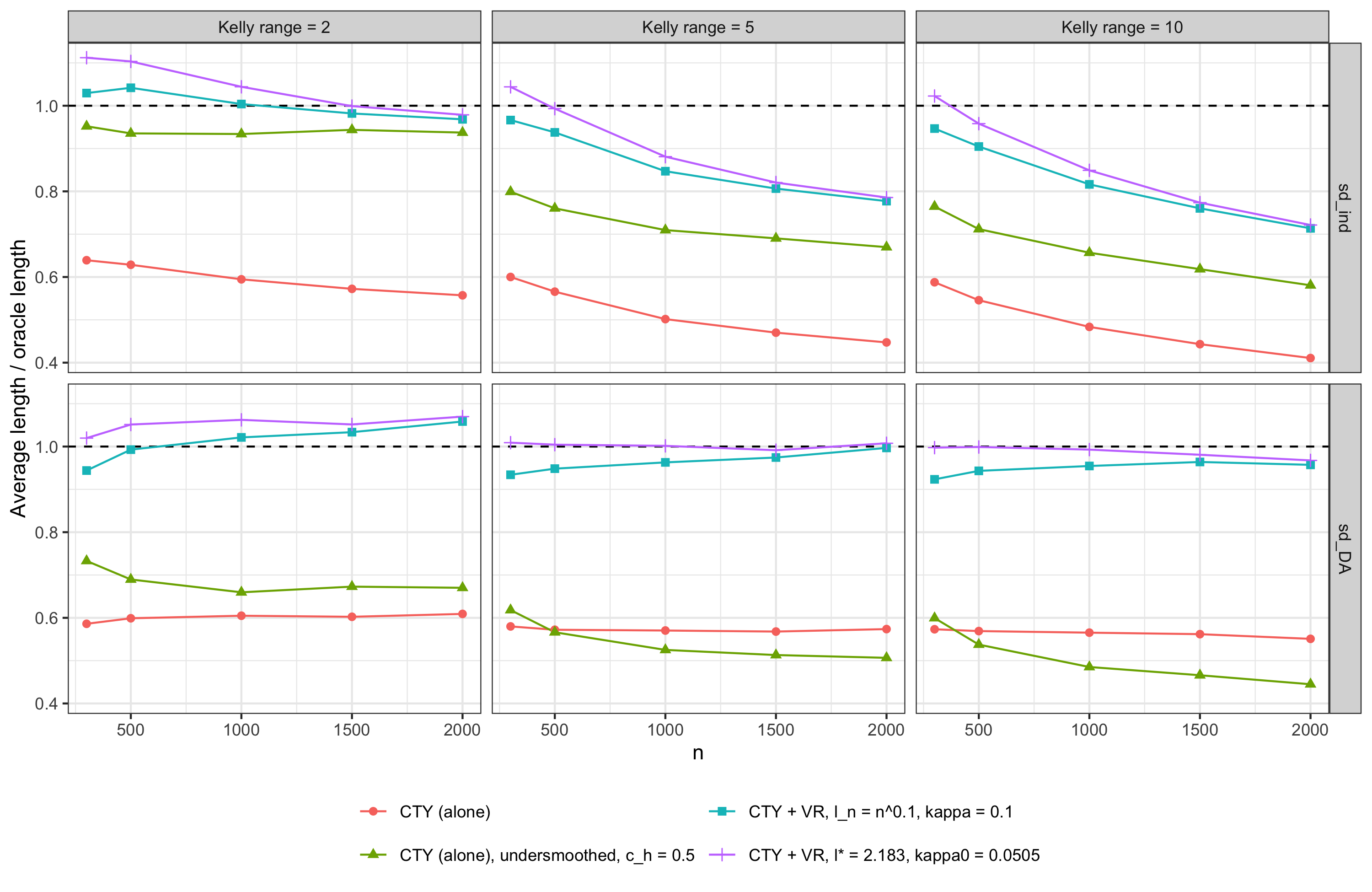}
\caption{Average length divided by the average length of the oracle interval \eqref{eq CI oracle}, exponential field. Rows: studentizer. Columns: range $2\ell$. Dashed line: one.}
\label{fig len exp}
\end{figure}

\begin{figure}[H]
\centering
\includegraphics[width=0.9\textwidth]{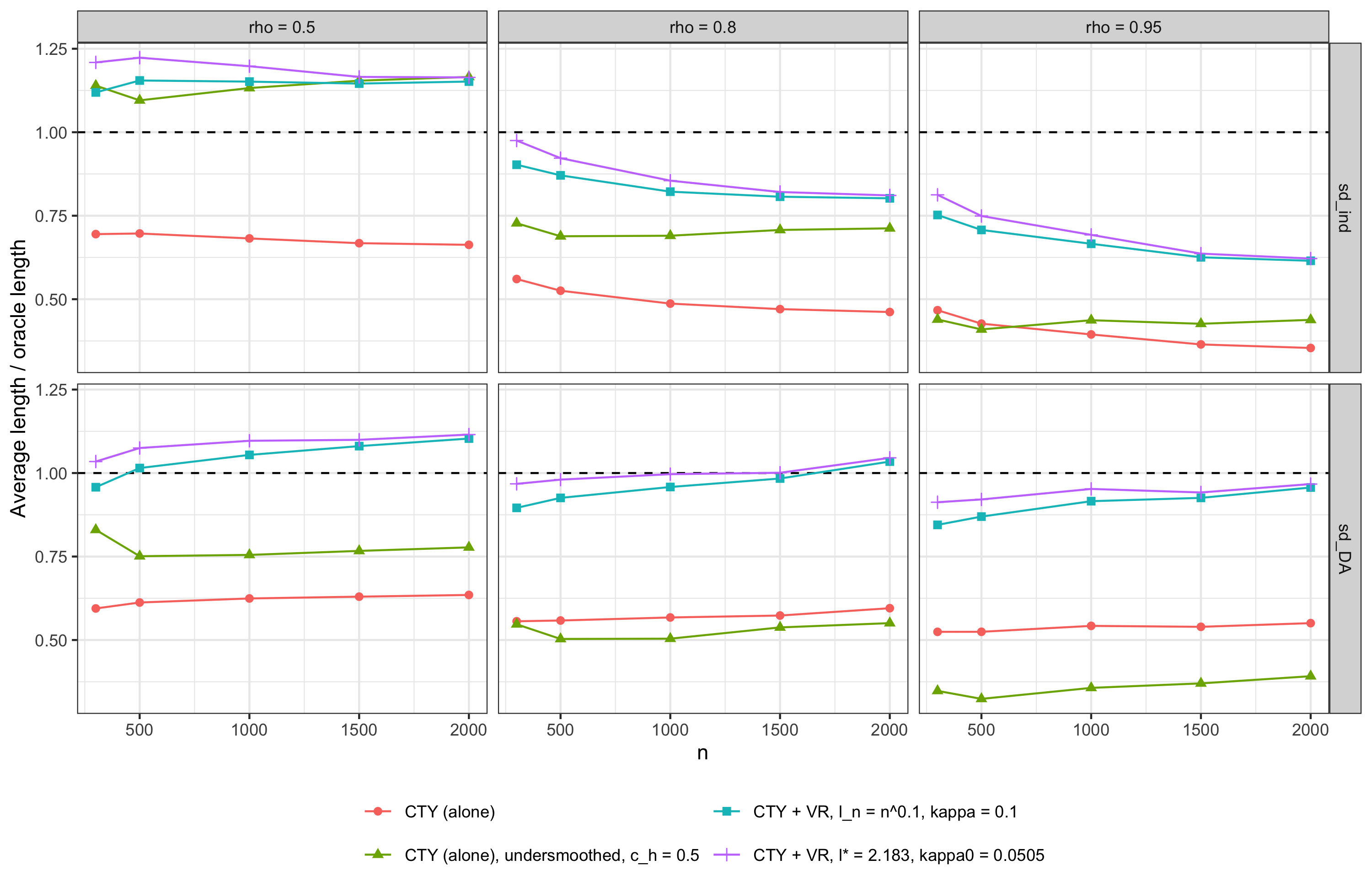}
\caption{Average length divided by the average length of the oracle interval \eqref{eq CI oracle}, spatial autoregression. Rows: studentizer. Columns: $\rho$. Dashed line: one.}
\label{fig len sar}
\end{figure}

Two comparisons of length are possible, and we treat them as follows.
\begin{itemize}
    \item \textbf{Uninformative comparison: with the anchor.} Section \ref{sec 5.1.1} shows that the anchor undercovers severely, so its length is not the length of a valid interval, and a comparison with it says nothing about the length that the nominal coverage requires.
    \item \textbf{Informative comparison: with the oracle interval.} In this section the errors are Gaussian, so conditionally on $\Sn$, $\hat\theta_h-B_h-\theta(\s_0)=\sum_{i=1}^nw_{ih}e_i$ is exactly normal with variance $\Omega_{nh}/(nh^d)$. The oracle interval \eqref{eq CI oracle} therefore covers with conditional probability exactly $1-\alpha$, and its length is the length that the nominal coverage requires. An interval shorter than the oracle interval is not more efficient. It is understudentized. The criterion of length is therefore that an interval performs better the closer its average length is to that of the oracle interval.
\end{itemize}
Figures \ref{fig len exp} and \ref{fig len sar} report the average length of each interval divided by that of the oracle interval.

In terms of the criterion of length, the oracle interval sets the standard. Its length is the length that the exact distribution of $\hat\theta_h-B_h$ prescribes for the nominal coverage, and it is therefore the necessary length. A longer interval is conservative, and a shorter one undercovers, as the anchor does. The recovered intervals with $\sdDA$ meet this standard closely in all six settings and at every sample size, without any knowledge of $\Sigma_n$.

With $\sdDA$, the interval (d) is between $0.91$ and $1.11$ times as long as the oracle interval, and close to one at ranges 5 and 10 and at $\rho=0.8$. The interval (c) lies between $0.84$ and $1.10$ times the oracle length. Without knowing the dependence, the recovered intervals are as long as the interval that knows it, which is the length that correct coverage requires.

The anchor is between $0.35$ and $0.70$ times as long as the oracle interval with $\sdind$, and between $0.52$ and $0.63$ times with $\sdDA$. Since the anchor and the oracle interval share the estimator and the bandwidth, these ratios measure how far the studentizer understates the standard deviation of $\hat\theta_h$, and this understatement is the source of the undercoverage in Section \ref{sec 5.1.1}. The HAC estimator does not remove this understatement, and the reason lies in the residuals. On each side of the border, the normal equations of the local polynomial fit give $\sum_{i=1}^nL_{ih,j}(\s_0)\hat e_i=0$ for $j=1,2$, and hence $\sum_{i=1}^nw_{ih}\hat e_i=0$. The HAC estimator \eqref{eq sd DA GRD} can therefore be written as
\begin{align*}
    \sdDA^2=nh^d\Big\{\Big(\sum_{i=1}^nw_{ih}\hat e_i\Big)^2-\sum_{i=1}^n\sum_{j=1}^nw_{ih}w_{jh}\hat e_i\hat e_j(1-k_{ij})\Big\}=-nh^d\sum_{i=1}^n\sum_{j=1}^nw_{ih}w_{jh}\hat e_i\hat e_j(1-k_{ij}).
\end{align*}
Only the pairs that the kernel down-weights contribute. A wider distance bandwidth $b_n$ brings more $k_{ij}$ close to one and pulls $\sdDA$ towards zero, and $\sdDA=0$ when $k_{ij}=1$ for all pairs in the window. The independence-based studentizer $\sdind^2=nh^d\sum_{i=1}^nw_{ih}^2\hat e_i^2$ keeps only the diagonal and is not subject to this constraint, which is why $\sdDA$ is even smaller than $\sdind$ at $\rho=0.5$. Both studentizers understate $\Omega_{nh}$ for a common reason. $\Omega_{nh}$ is the conditional variance of $(nh^d)^{1/2}\sum_{i=1}^nw_{ih}e_i$ and is built from the errors. The studentizers are built from the residuals, and the fit has removed from them the part of the errors that a polynomial of order $S$ captures within the window. The stronger the spatial correlation, the smoother the errors within the window, and the larger the part that the fit removes. Validity recovery does not require $\sdDA$ to be consistent (Corollary \ref{corollary DA GRD}), and the figures confirm this.

\subsection{Regional shocks on spatially correlated errors}
\label{sec 5.2}

We take $n\in\{500,1000,2000,3000,4000\}$. The errors are the sum of the exponential background field of Section \ref{sec 5.1} with range $2\ell=5$ and one of the following three shocks.
\begin{itemize}
    \item \textbf{Regional shock.} The shock of Example \ref{ex shock GRD}, $c(nh^d)^{-1/2}\zeta\,\1[\s_i\in A\cap B(\s_0,h)]$, with $c=3.3$ and $\zeta$ a standardized $t$ variable with three degrees of freedom. It is shared by every treated unit in the window and cannot be estimated from the window (Proposition \ref{prop window GRD}).
    \item \textbf{Block shocks.} The shocks of Example \ref{ex county} with squares $R_{\mathbf r}$ of side $D=5$ in physical units and independent $N(0,1)$ shocks $\eta_{\mathbf r}$, each shared by the units of its square.
    \item \textbf{Smooth global shock.} The shock of Example \ref{ex metro}, $10\,\zeta\,\psi(\s_i)$ with $\psi(\s)=\exp(-\|\s-\s_c\|^2/\omega^2)$, $\s_c=\s_0+(\omega/2,0)^\top$, $\omega=0.25$, and $\zeta$ a standardized $t$ variable with three degrees of freedom. Its covariances are not summable, and its profile is smooth across the border.
\end{itemize}
In all three designs, the shock, $\zeta$ or $\{\eta_{\mathbf r}\}$, is independent of the background field.
\paragraph{Exact oracle interval} Since $\zeta$ is not Gaussian, we use the exact version of the oracle interval \eqref{eq CI oracle}. Given $\Sn$, the estimation error decomposes as
\begin{align*}
    \hat\theta_h-B_h-\theta(\s_0)=\sum_{i=1}^nw_{ih}\varepsilon_{\lambda_n\s_i}+\xi_n,
\end{align*}
where $\varepsilon_{\lambda_n\s_i}$ is the background field at the location of unit $i$ and $\xi_n$ is the contribution of the shock. The first term is normal with mean zero and variance $ V_n:=\sum_{i=1}^n\sum_{j=1}^nw_{ih}w_{jh}\exp\big(-\lambda_n\|\s_i-\s_j\|/\ell\big).$ The second term is
\begin{align*}
    \xi_n=\begin{cases}
    c(nh^d)^{-1/2}\zeta & \text{for the regional shock},\\
    10\,\zeta\sum_{i=1}^nw_{ih}\psi(\s_i) & \text{for the smooth global shock},\\
    \sum_{\mathbf r}\eta_{\mathbf r}\sum_{i=1}^nw_{ih}\1[\lambda_n\s_i\in R_{\mathbf r}] & \text{for the block shocks},
    \end{cases}
\end{align*}
where the first line uses that the weights on the treated side sum to one (Section \ref{sec 2}). Let $q_n$ be the $(1-\alpha)$-quantile of $|\hat\theta_h-B_h-\theta(\s_0)|$ given $\Sn$. For the regional and the smooth global shock, $\xi_n=\beta_n\zeta$ with the coefficient $\beta_n$ given above, and
\begin{align*}
    \P\big(|\hat\theta_h-B_h-\theta(\s_0)|\leq q\,\big|\,\Sn\big)=\E_\zeta\Big[\Phi\Big(\frac{q-\beta_n\zeta}{V_n^{1/2}}\Big)-\Phi\Big(\frac{-q-\beta_n\zeta}{V_n^{1/2}}\Big)\Big],
\end{align*}
where $\E_\zeta$ is the expectation over $\zeta$ alone, so $q_n$ follows from a one-dimensional integral. For the block shocks, $\xi_n$ is normal with variance $\sum_{\mathbf r}\big(\sum_{i=1}^nw_{ih}\1[\lambda_n\s_i\in R_{\mathbf r}]\big)^2$, and
\begin{align*}
    q_n=z_{1-\alpha/2}\Big\{V_n+\sum_{\mathbf r}\Big(\sum_{i=1}^nw_{ih}\1[\lambda_n\s_i\in R_{\mathbf r}]\Big)^2\Big\}^{1/2}.
\end{align*}
The exact oracle interval is
\begin{align}
\label{eq CI oracle exact}
    \mathbf{CI}_{\mathrm{oracle}}^{\mathrm{exact}}(\alpha):=\big[\hat\theta_h-B_h\pm q_n\big],
\end{align}
and it covers $\theta(\s_0)$ with conditional probability exactly $1-\alpha$.

\subsubsection{Coverage}
\label{sec 5.2.1}

\begin{figure}[H]
\centering
\includegraphics[width=0.85\textwidth]{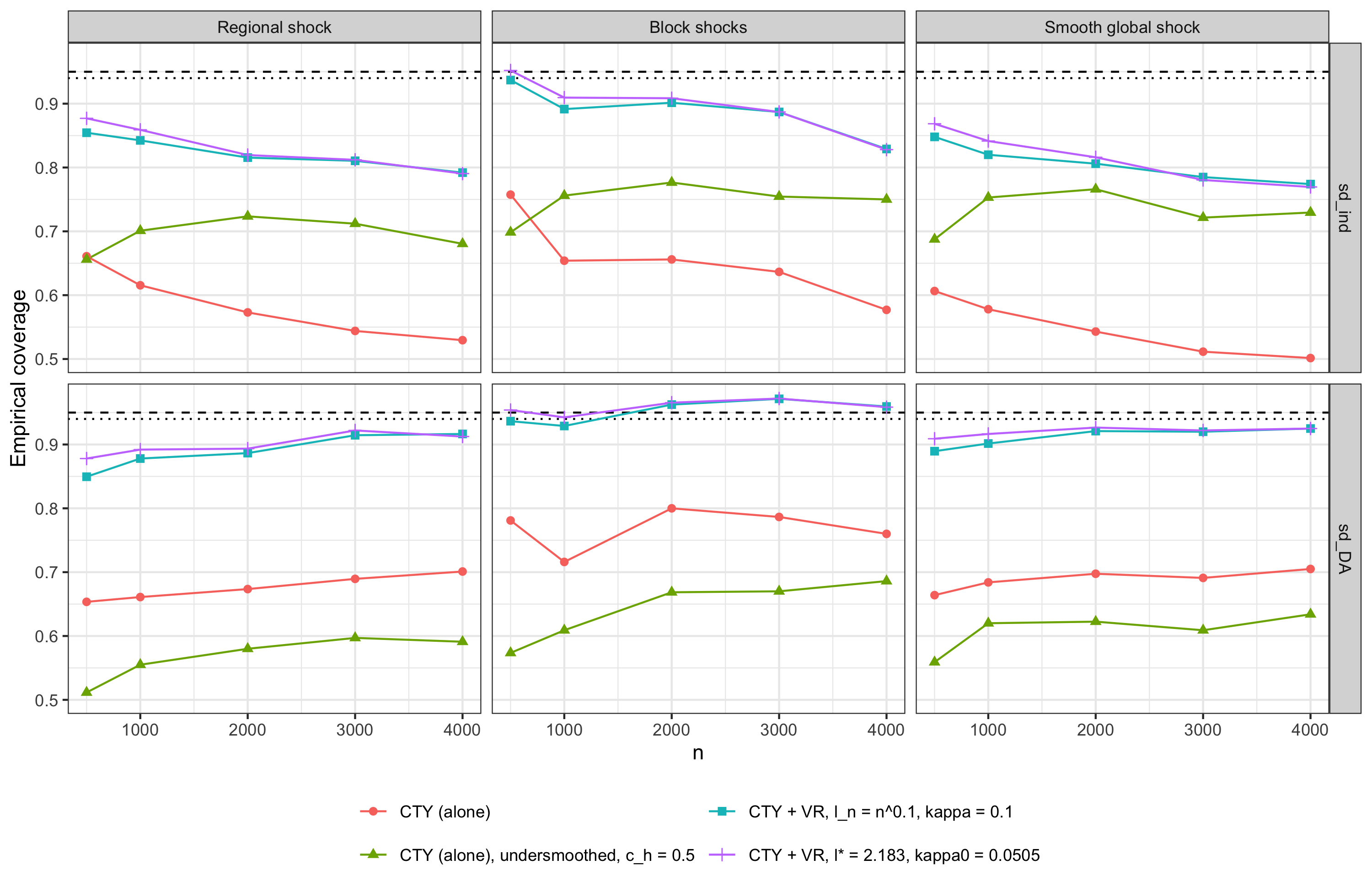}
\caption{Empirical coverage under the three shocks added to the exponential field with range $2\ell=5$. Rows: studentizer. Columns: shock. Dashed line: $1-\alpha=0.95$. Dotted line: $1-\alpha-\gamma=0.94$.}
\label{fig cov shock}
\end{figure}

We compare the intervals by the following criterion, as in Section \ref{sec 5.1.1}.
\begin{itemize}
    \item \textbf{Criterion of coverage.} An interval performs better the closer its empirical coverage is to the nominal level $1-\alpha$. Figure \ref{fig cov shock} marks $1-\alpha$ and the target $1-\alpha-\gamma$ of Theorems \ref{th ln selection} and \ref{th small ln}.
\end{itemize}

In summary, by the criterion of coverage, applying validity recovery to the anchor with $\sdDA$ again brings the coverage towards the nominal level under all three shocks. At $n=4000$, the interval (d) covers $91.5\%$ under the regional shock, $96\%$ under the block shocks and $92.5\%$ under the smooth global shock, whereas without validity recovery the anchor with the same studentizer covers $70\%$, $76\%$ and $70.5\%$.

With $\sdDA$, the coverage of the recovered intervals rises with $n$ under the regional and the smooth global shock. For the interval (d), it rises from $88\%$ and $91\%$ at $n=500$. Under the block shocks it stays between $94\%$ and $97\%$. The anchor remains between $65\%$ and $80\%$ at every sample size.

The HAC estimator does not see the regional shock (Proposition \ref{prop window GRD}), and the fit absorbs most of the smooth global shock (Section \ref{sec 5.1.2}), so its gain comes from the background field. With $\sdind$, the anchor falls as $n$ grows, to $53\%$, $58\%$ and $50\%$ at $n=4000$, and the recovered intervals stay 25 to 27 percentage points above it. Replacing $\sdind$ by $\sdDA$ brings the studentizer closer to the true standard deviation (Section \ref{sec 5.2.2}). At $n=4000$, switching to spatial HAC raises the empirical coverage of interval (d) by $12.5$ percentage points for the regional shock, $13$ for the block shocks and $15.5$ for the smooth global shock.

Undersmoothing does not restore the coverage. With $\sdDA$, the undersmoothed anchor covers between $51\%$ and $69\%$.

\subsubsection{Interval length}
\label{sec 5.2.2}

\begin{figure}[H]
\centering
\includegraphics[width=0.85\textwidth]{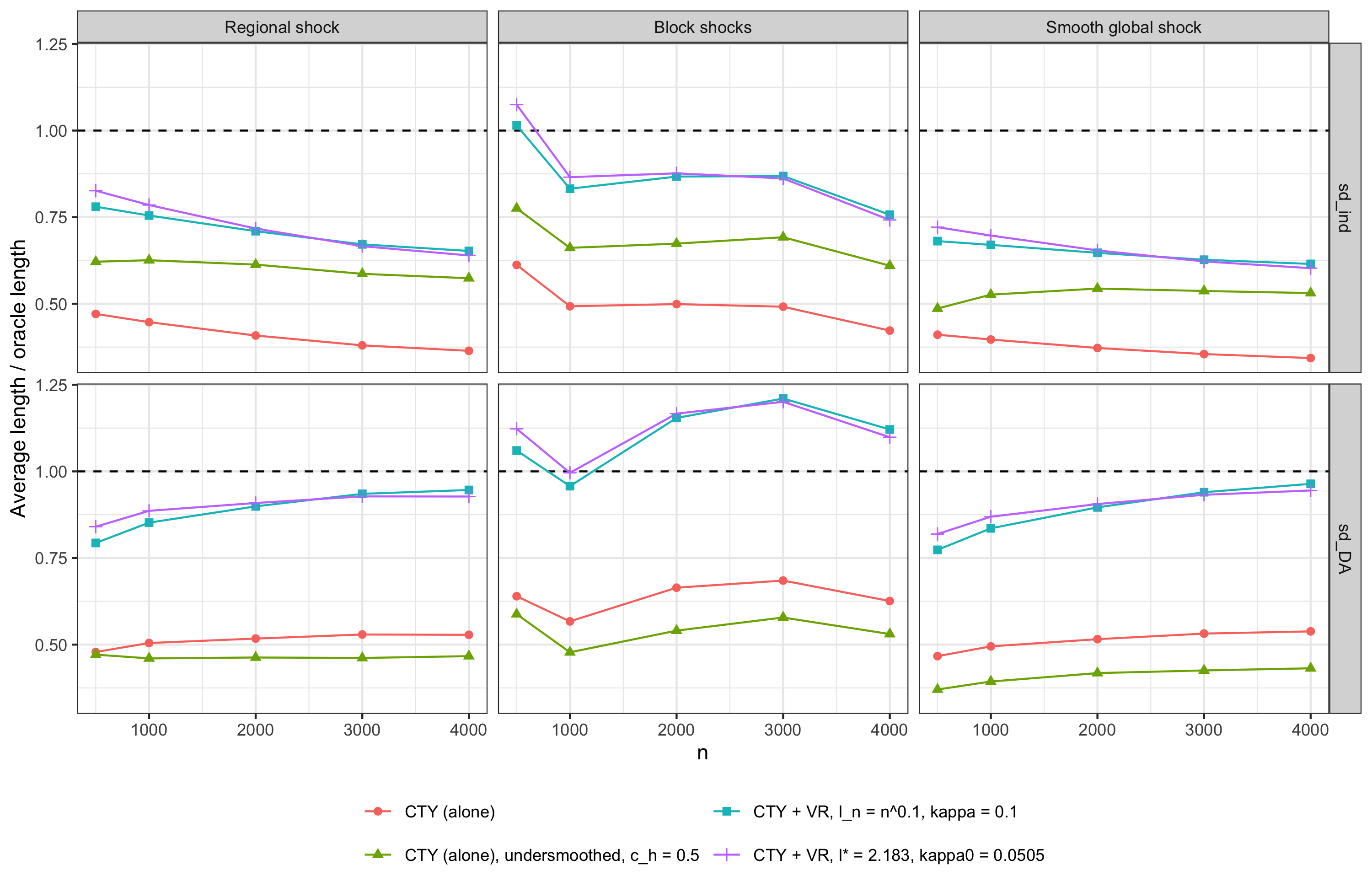}
\caption{Average length divided by the average length of the exact oracle interval \eqref{eq CI oracle exact}. Rows: studentizer. Columns: shock. Dashed line: one.}
\label{fig len shock}
\end{figure}

Two comparisons of length are possible, and we treat them as in Section \ref{sec 5.1.2}.
\begin{itemize}
    \item \textbf{Uninformative comparison: with the anchor.} Section \ref{sec 5.2.1} shows that the anchor undercovers severely under all three shocks, so its length is not the length of a valid interval, and a comparison with it says nothing about the length that the nominal coverage requires.
    \item \textbf{Informative comparison: with the exact oracle interval.} The exact oracle interval \eqref{eq CI oracle exact} covers with conditional probability exactly $1-\alpha$, so its length is the length that the nominal coverage requires. An interval shorter than it is not more efficient. It falls short of the length required for exact conditional coverage under the oracle calibration. The criterion of length is therefore that an interval performs better the closer its average length is to that of the exact oracle interval.
\end{itemize}
Figure \ref{fig len shock} reports the average length of each interval divided by that of the exact oracle interval.

In terms of the criterion of length, the recovered intervals with $\sdDA$ approach the exact oracle length as $n$ grows, and their coverage approaches the nominal level with it. Under the regional and the smooth global shock, the length of the interval (d) is 0.82 to 0.84 times the exact oracle length at $n=500$ and 0.93 to 0.95 times at $n=4000$. Under the block shocks it lies between 1.0 and 1.2. The anchor is between $0.47$ and $0.68$ times as long as the exact oracle interval with $\sdDA$ and between $0.34$ and $0.61$ times with $\sdind$, so it is too short and undercovers at every sample size.

\subsection{Cross comparison}
\label{sec 5.3}

Sections \ref{sec 5.1} and \ref{sec 5.2} compare the anchor and the recovered intervals under the same studentizer. We now do a cross comparison with different studentizers. The setup is unfavorable to us, since only the competing method models the dependence. Based on the same baseline estimator introduced in \eqref{eq local polynomial GRD} (see also \citeA{cattaneo2025location}), we compare the coverage of “dependence-aware studentizer without VR” and “independence-based studentizer plus VR”.

More specifically, the first route models the dependence but does not apply validity recovery. It is the anchor (a) with the spatial HAC estimator $\sdDA$. The second route applies validity recovery but does not model the dependence. It is the interval (d) with the independence-based studentizer $\sdind$. The following Table \ref{tab cross} reports the empirical coverage of both routes at the largest sample size of each design, together with the anchor with $\sdind$ and the interval (d) with $\sdDA$.

\begin{table}[H]
\centering
\caption{Empirical coverage in percent at the largest sample size of each design. The nominal level is $95\%$. The two routes are in bold.}
\label{tab cross}
\begin{tabular}{lccccc}
\toprule
 & & \multicolumn{2}{c}{Anchor (a)} & \multicolumn{2}{c}{Interval (d)}\\
\cmidrule(lr){3-4}\cmidrule(lr){5-6}
Design & $n$ & $\sdind$ & $\sdDA$ & $\sdind$ & $\sdDA$\\
\midrule
Exponential field, $2\ell=2$ & 2000 & 72.5 & \textbf{75.0} & \textbf{93.5} & 94.5\\
Exponential field, $2\ell=5$ & 2000 & 61.0 & \textbf{72.0} & \textbf{87.0} & 93.5\\
Exponential field, $2\ell=10$ & 2000 & 57.0 & \textbf{70.0} & \textbf{83.0} & 92.0\\
\addlinespace
Spatial autoregression, $\rho=0.5$ & 2000 & 80.5 & \textbf{77.0} & \textbf{97.5} & 96.0\\
Spatial autoregression, $\rho=0.8$ & 2000 & 63.0 & \textbf{74.5} & \textbf{87.5} & 94.0\\
Spatial autoregression, $\rho=0.95$ & 2000 & 49.0 & \textbf{70.5} & \textbf{76.0} & 94.0\\
\addlinespace
Regional shock & 4000 & 53.0 & \textbf{70.0} & \textbf{79.0} & 91.5\\
Block shocks & 4000 & 58.0 & \textbf{76.0} & \textbf{83.0} & 96.0\\
Smooth global shock & 4000 & 50.0 & \textbf{70.5} & \textbf{77.0} & 92.5\\
\bottomrule
\end{tabular}
\end{table}

In all nine designs and at every sample size, the second route covers more often than the first, and its coverage is closer to the nominal level. The difference is between 5 and 23 percentage points. Validity recovery without a model of the dependence thus protects the coverage better than a model of the dependence without validity recovery. This is the insurance that validity recovery provides. In every design of Table \ref{tab cross}, combining the two brings the coverage closest to the nominal level, between $91.5\%$ and $96\%$.

\section{Conclusions}
\label{sec 7}

A spatial HAC standard error can miss a regional shock altogether and still be worth using. In the regional shock design of Section~\ref{sec 5.2}, it captures part of the spatial correlation in the background field. All treated units in the window share the same regional shock. The shock enters the estimated jump in full but leaves every residual unchanged. \textit{Validity recovery} provides \textit{insurance} against precisely this risk. The confidence interval that applied work already computes serves as the anchor in \eqref{eq VR mapping}. A researcher who pairs the location-based estimator of \citeA{cattaneo2025location} with a spatial HAC standard error can keep the estimator, the bandwidth and that same standard error. What changes is the calibration of the interval. The injected Gaussian noise has a known distribution conditional on the data, and the estimation error enters the coverage calculation as a displacement. This change allows the recovered interval to be local, non-trivial and asymptotically valid, the three properties that endogenous calibration cannot deliver jointly under regional shocks. For $l_n\to\infty$, Theorem~\ref{th 1 GRD} establishes uniformly exact asymptotic coverage of $1-\alpha$ even with the independence-based standard error. If $M_2(\sdDA)\leq1$, Theorem~\ref{th ln selection} gives the optimal constant $l^*$ that guarantees asymptotic coverage of at least $1-\alpha-\gamma$ for an arbitrarily small fixed tolerance $\gamma>0$. The two costs of this insurance are the diverging factor $l_n$ and the randomized center. Theorem~\ref{th inevitability} shows that $l_n\to\infty$ is necessary for validity when regional shocks exist. Section~\ref{sec 4.4} gives two complementary reasons for retaining the randomization. Sections~\ref{sec 4.1}--\ref{sec 4.3} derive a practical rule for reducing the conditional variance of the center without changing the radius. 

What, then, do we gain from modeling the dependence? Corollary~\ref{corollary DA GRD} shows that a dependence-aware standard error raises the coverage of the recovered interval for all sufficiently large samples whenever it lowers the limiting second moment of the standardized estimation error. The standard error need not be consistent. Table~\ref{tab cross} illustrates both gains in the regional shock design at $n=4000$. Holding the spatial HAC standard error fixed, validity recovery raises empirical coverage from $70\%$ to $91.5\%$. Holding validity recovery fixed, replacing the independence-based standard error by the spatial HAC standard error raises empirical coverage from $79\%$ to $91.5\%$. In all nine designs reported in the table, combining the two brings coverage closest to the nominal level of $95\%$. With the spatial HAC standard error, the average length of the recovered interval is also close to that of the oracle interval.

Future work could extend the analysis to simultaneous inference at several key boundary points and to directional shocks along lines that cross the border. Stronger dependence conditions may also allow for sharper and asymmetric coverage control, as in Section~4 of \citeA{yuan2026can}.

The distinction matters for persistence studies. A researcher may have good historical reasons to cluster by county without believing that every regional shock stops at the county line. Validity recovery allows the researcher to use that knowledge in choosing the standard error and provides insurance against the dependence that this choice misses.

\newpage
\IfFileExists{apacite.sty}{\bibliographystyle{apacite}}{\bibliographystyle{apalike}}
\bibliography{ref.bib}

@article{jenish2012spatial,
  title={On spatial processes and asymptotic inference under near-epoch dependence},
  author={Jenish, Nazgul and Prucha, Ingmar R},
  journal={Journal of econometrics},
  volume={170},
  number={1},
  pages={178--190},
  year={2012},
  publisher={Elsevier}
}

@article{lahiri2003central,
  title={Central limit theorems for weighted sums of a spatial process under a class of stochastic and fixed designs},
  author={Lahiri, SN},
  journal={Sankhy{\=a}: The Indian Journal of Statistics},
  pages={356--388},
  year={2003},
  publisher={JSTOR}
}

@article{jenish2009central,
  title={Central limit theorems and uniform laws of large numbers for arrays of random fields},
  author={Jenish, Nazgul and Prucha, Ingmar R},
  journal={Journal of econometrics},
  volume={150},
  number={1},
  pages={86--98},
  year={2009},
  publisher={Elsevier}
}

@article{calonico2018effect,
  title={On the effect of bias estimation on coverage accuracy in nonparametric inference},
  author={Calonico, Sebastian and Cattaneo, Matias D and Farrell, Max H},
  journal={Journal of the American Statistical Association},
  volume={113},
  number={522},
  pages={767--779},
  year={2018},
  publisher={Taylor \& Francis}
}

@article{armstrong2018optimal,
  title={Optimal inference in a class of regression models},
  author={Armstrong, Timothy B and Koles{\'a}r, Michal},
  journal={Econometrica},
  volume={86},
  number={2},
  pages={655--683},
  year={2018},
  publisher={Wiley Online Library}
}

@article{armstrong2020simple,
  title={Simple and honest confidence intervals in nonparametric regression},
  author={Armstrong, Timothy B and Koles{\'a}r, Michal},
  journal={Quantitative Economics},
  volume={11},
  number={1},
  pages={1--39},
  year={2020},
  publisher={Wiley Online Library}
}

@article{calonico2022coverage,
  title={Coverage error optimal confidence intervals for local polynomial regression},
  author={Calonico, Sebastian and Cattaneo, Matias D and Farrell, Max H},
  journal={Bernoulli},
  volume={28},
  number={4},
  pages={2998--3022},
  year={2022},
  publisher={Bernoulli Society for Mathematical Statistics and Probability}
}

@article{calonico2014robust,
  title={Robust nonparametric confidence intervals for regression-discontinuity designs},
  author={Calonico, Sebastian and Cattaneo, Matias D and Titiunik, Rocio},
  journal={Econometrica},
  volume={82},
  number={6},
  pages={2295--2326},
  year={2014},
  publisher={Wiley Online Library}
}

@article{donoho1994statistical,
  title={Statistical estimation and optimal recovery},
  author={Donoho, David L},
  journal={The Annals of Statistics},
  volume={22},
  number={1},
  pages={238--270},
  year={1994},
  publisher={Institute of Mathematical Statistics}
}

@article{leung2022dependence,
  title={Dependence-robust inference using resampled statistics},
  author={Leung, Michael P},
  journal={Journal of Applied Econometrics},
  volume={37},
  number={2},
  pages={270--285},
  year={2022},
  publisher={Wiley Online Library}
}

@article{lee2008randomized,
  title={Randomized experiments from non-random selection in US House elections},
  author={Lee, David S},
  journal={Journal of Econometrics},
  volume={142},
  number={2},
  pages={675--697},
  year={2008},
  publisher={Elsevier}
}

@article{kiefer2005new,
  title={A new asymptotic theory for heteroskedasticity-autocorrelation robust tests},
  author={Kiefer, Nicholas M and Vogelsang, Timothy J},
  journal={Econometric Theory},
  volume={21},
  number={6},
  pages={1130--1164},
  year={2005},
  publisher={Cambridge University Press}
}

@article{leiner2025data,
  title={Data fission: splitting a single data point},
  author={Leiner, James and Duan, Boyan and Wasserman, Larry and Ramdas, Aaditya},
  journal={Journal of the American Statistical Association},
  volume={120},
  number={549},
  pages={135--146},
  year={2025},
  publisher={Taylor \& Francis}
}

@misc{cattaneo2025location,
  author = {Cattaneo, Matias D. and Titiunik, Roc{\'{\char16}}o and Yu, Ruiqi Rae},
  title = {Estimation and Inference in Boundary Discontinuity Designs: Location-Based Methods},
  year = {2025},
  howpublished = {arXiv:2505.05670}
}

@misc{yuan2026can,
  author = {Yuan, Zihao},
  title = {Can We Ignore Data Dependence in Inference Implementation? {A} Positive Answer for Regression Discontinuity Designs},
  year = {2026},
  howpublished = {arXiv:2611.15279}
}

@book{anselin1988spatial,
  author = {Anselin, Luc},
  title = {Spatial Econometrics: Methods and Models},
  publisher = {Kluwer Academic Publishers},
  address = {Dordrecht},
  year = {1988}
}

@article{conley1999gmm,
  author = {Conley, Timothy G.},
  title = {{GMM} estimation with cross sectional dependence},
  journal = {Journal of Econometrics},
  volume = {92},
  number = {1},
  pages = {1--45},
  year = {1999}
}

@article{conley2002socio,
  author = {Conley, Timothy G. and Topa, Giorgio},
  title = {Socio-economic distance and spatial patterns in unemployment},
  journal = {Journal of Applied Econometrics},
  volume = {17},
  number = {4},
  pages = {303--327},
  year = {2002}
}

@article{dell2010persistent,
  author = {Dell, Melissa},
  title = {The persistent effects of {P}eru's mining mita},
  journal = {Econometrica},
  volume = {78},
  number = {6},
  pages = {1863--1903},
  year = {2010}
}

@article{hallin2004local,
  author = {Hallin, Marc and Lu, Zudi and Tran, Lanh T.},
  title = {Local linear spatial regression},
  journal = {The Annals of Statistics},
  volume = {32},
  number = {6},
  pages = {2469--2500},
  year = {2004}
}

@article{keele2015geographic,
  author = {Keele, Luke J. and Titiunik, Roc{\'{\char16}}o},
  title = {Geographic boundaries as regression discontinuities},
  journal = {Political Analysis},
  volume = {23},
  number = {1},
  pages = {127--155},
  year = {2015}
}

@article{kelejian1998generalized,
  author = {Kelejian, Harry H. and Prucha, Ingmar R.},
  title = {A generalized spatial two-stage least squares procedure for estimating a spatial autoregressive model with autoregressive disturbances},
  journal = {The Journal of Real Estate Finance and Economics},
  volume = {17},
  number = {1},
  pages = {99--121},
  year = {1998}
}

@article{kelejian2007hac,
  author = {Kelejian, Harry H. and Prucha, Ingmar R.},
  title = {{HAC} estimation in a spatial framework},
  journal = {Journal of Econometrics},
  volume = {140},
  number = {1},
  pages = {131--154},
  year = {2007}
}

@techreport{kelly2019standard,
  author = {Kelly, Morgan},
  title = {The Standard Errors of Persistence},
  institution = {Centre for Economic Policy Research},
  type = {CEPR Discussion Paper},
  number = {13783},
  year = {2019}
}

@article{kojevnikov2021limit,
  author = {Kojevnikov, Denis and Marmer, Vadim and Song, Kyungchul},
  title = {Limit theorems for network dependent random variables},
  journal = {Journal of Econometrics},
  volume = {222},
  number = {2},
  pages = {882--908},
  year = {2021}
}

@article{kurisu2019nonparametric,
  author = {Kurisu, Daisuke},
  title = {On nonparametric inference for spatial regression models under domain expanding and infill asymptotics},
  journal = {Statistics \& Probability Letters},
  volume = {154},
  year = {2019}
}

@article{kurisu2022nonparametric,
  author = {Kurisu, Daisuke},
  title = {Nonparametric regression for locally stationary random fields under stochastic sampling design},
  journal = {Bernoulli},
  volume = {28},
  number = {2},
  pages = {1250--1275},
  year = {2022}
}

@article{kurisu2024local,
  author = {Kurisu, Daisuke and Matsuda, Yasumasa},
  title = {Local polynomial trend regression for spatial data on $\mathbb{R}^d$},
  journal = {Bernoulli},
  volume = {30},
  pages = {2770--2794},
  year = {2024}
}

@article{lahiri2006resampling,
  author = {Lahiri, Soumendra N. and Zhu, Jun},
  title = {Resampling methods for spatial regression models under a class of stochastic designs},
  journal = {The Annals of Statistics},
  volume = {34},
  number = {4},
  pages = {1774--1813},
  year = {2006}
}

@article{lee2004asymptotic,
  author = {Lee, Lung-fei},
  title = {Asymptotic distributions of quasi-maximum likelihood estimators for spatial autoregressive models},
  journal = {Econometrica},
  volume = {72},
  number = {6},
  pages = {1899--1925},
  year = {2004}
}

@article{lowes2021concessions,
  author = {Lowes, Sara and Montero, Eduardo},
  title = {Concessions, violence, and indirect rule: Evidence from the {C}ongo {F}ree {S}tate},
  journal = {The Quarterly Journal of Economics},
  volume = {136},
  number = {4},
  pages = {2047--2091},
  year = {2021}
}

@article{mackinnon2023cluster,
  author = {MacKinnon, James G. and Nielsen, Morten {\O}rregaard and Webb, Matthew D.},
  title = {Cluster-robust inference: A guide to empirical practice},
  journal = {Journal of Econometrics},
  volume = {232},
  number = {2},
  pages = {272--299},
  year = {2023}
}

@article{muller2022spatial,
  author = {M{\"u}ller, Ulrich K. and Watson, Mark W.},
  title = {Spatial correlation robust inference},
  journal = {Econometrica},
  volume = {90},
  number = {6},
  pages = {2901--2935},
  year = {2022}
}

@article{muller2023spatial,
  author = {M{\"u}ller, Ulrich K. and Watson, Mark W.},
  title = {Spatial correlation robust inference in linear regression and panel models},
  journal = {Journal of Business \& Economic Statistics},
  volume = {41},
  number = {4},
  pages = {1050--1064},
  year = {2023}
}

@article{muller2024spatial,
  author = {M{\"u}ller, Ulrich K. and Watson, Mark W.},
  title = {Spatial unit roots and spurious regression},
  journal = {Econometrica},
  volume = {92},
  number = {5},
  pages = {1661--1695},
  year = {2024}
}

@article{shimizu2025nonparametric,
  author = {Shimizu, Yuya},
  title = {Nonparametric regression under cluster sampling},
  journal = {Journal of Econometrics},
  volume = {252},
  pages = {106102},
  year = {2025}
}

@article{conley2025standard,
  author = {Conley, Timothy G. and Kelly, Morgan},
  title = {The standard errors of persistence},
  journal = {Journal of International Economics},
  pages = {104027},
  year = {2025}
}

@article{dell2018historical,
  author = {Dell, Melissa and Lane, Nathan and Querubin, Pablo},
  title = {The historical state, local collective action, and economic development in {V}ietnam},
  journal = {Econometrica},
  volume = {86},
  number = {6},
  pages = {2083--2121},
  year = {2018}
}

@article{michalopoulos2014national,
  author = {Michalopoulos, Stelios and Papaioannou, Elias},
  title = {National institutions and subnational development in {A}frica},
  journal = {The Quarterly Journal of Economics},
  volume = {129},
  number = {1},
  pages = {151--213},
  year = {2014}
}

@techreport{kelly2020understanding,
  author = {Kelly, Morgan},
  title = {Understanding Persistence},
  institution = {Centre for Economic Policy Research},
  type = {CEPR Discussion Paper},
  number = {15246},
  year = {2020}
}

@techreport{kelly2021persistence,
  author = {Kelly, Morgan},
  title = {Persistence, Randomization, and Spatial Noise},
  institution = {UCD Centre for Economic Research},
  type = {Working Paper},
  year = {2021}
}

@incollection{voth2021persistence,
  author = {Voth, Hans-Joachim},
  title = {Persistence -- myth and mystery},
  booktitle = {The Handbook of Historical Economics},
  editor = {Bisin, Alberto and Federico, Giovanni},
  publisher = {Academic Press},
  year = {2021}
}

@misc{lehner2026bandwidth,
  author = {Lehner, Alexander},
  title = {Bandwidth Selection for Spatial {HAC} Standard Errors},
  year = {2026},
  howpublished = {arXiv:2603.03997}
}

@article{bester2011inference,
  author = {Bester, C. Alan and Conley, Timothy G. and Hansen, Christian B.},
  title = {Inference with dependent data using cluster covariance estimators},
  journal = {Journal of Econometrics},
  volume = {165},
  number = {2},
  pages = {137--151},
  year = {2011}
}

@article{ibragimov2010t,
  author = {Ibragimov, Rustam and M{\"u}ller, Ulrich K.},
  title = {t-statistic based correlation and heterogeneity robust inference},
  journal = {Journal of Business \& Economic Statistics},
  volume = {28},
  number = {4},
  pages = {453--468},
  year = {2010}
}

@article{acemoglu2001colonial,
  author = {Acemoglu, Daron and Johnson, Simon and Robinson, James A.},
  title = {The colonial origins of comparative development: An empirical investigation},
  journal = {American Economic Review},
  volume = {91},
  number = {5},
  pages = {1369--1401},
  year = {2001}
}

@article{nunn2008long,
  author = {Nunn, Nathan},
  title = {The long-term effects of {A}frica's slave trades},
  journal = {The Quarterly Journal of Economics},
  volume = {123},
  number = {1},
  pages = {139--176},
  year = {2008}
}

@article{voigtlander2012persecution,
  author = {Voigtl{\"a}nder, Nico and Voth, Hans-Joachim},
  title = {Persecution perpetuated: The medieval origins of anti-{S}emitic violence in {N}azi {G}ermany},
  journal = {The Quarterly Journal of Economics},
  volume = {127},
  number = {3},
  pages = {1339--1392},
  year = {2012}
}

@article{staiger1997instrumental,
  title={Instrumental Variables Regression with Weak Instruments},
  author={Staiger, Douglas and Stock, James H.},
  journal={Econometrica},
  volume={65},
  number={3},
  pages={557--586},
  year={1997}
}

@article{cattaneo2026distance,
  author = {Cattaneo, Matias D. and Titiunik, Roc{\'\i}o and Yu, Ruiqi Rae},
  title = {Estimation and Inference in Boundary Discontinuity Designs: Distance-Based Methods},
  journal = {Journal of Econometrics},
  volume = {256},
  number = {A},
  pages = {106266},
  year = {2026}
}

@misc{cattaneo2025theory,
  author = {Cattaneo, Matias D. and Titiunik, Roc{\'\i}o and Yu, Ruiqi Rae},
  title = {Boundary Discontinuity Designs: Theory and Practice},
  year = {2025},
  howpublished = {arXiv:2511.06474}
}

@article{dufour1997some,
  author  = {Dufour, Jean-Marie},
  title   = {Some Impossibility Theorems in Econometrics with Applications to Structural and Dynamic Models},
  journal = {Econometrica},
  year    = {1997},
  volume  = {65},
  number  = {6},
  pages   = {1365--1387},
  doi     = {10.2307/2171740}
}

@article{armstrong2022robust,
  title={Robust empirical Bayes confidence intervals},
  author={Armstrong, Timothy B and Koles{\'a}r, Michal and Plagborg-M{\o}ller, Mikkel},
  journal={Econometrica},
  volume={90},
  number={6},
  pages={2567--2602},
  year={2022},
  publisher={Wiley Online Library}
}

@article{kojevnikov2023some,
  author  = {Kojevnikov, Denis and Song, Kyungchul},
  title   = {Some impossibility results for inference with
             cluster dependence with large clusters},
  journal = {Journal of Econometrics},
  year    = {2023},
  volume  = {237},
  number  = {2},
  pages   = {105524},
  doi     = {10.1016/j.jeconom.2023.105524}
}

\newpage
\appendix
\renewcommand\thesection{SA-\arabic{section}}
\begin{center}
{\Large\textbf{Supplemental Appendix to}}\\[0.4em]
{\Large\textbf{``Valid Spatial Regression Discontinuity Inference without Modeling Spatial Dependence and Regional Shock''}}\\[1.2em]
{\large Zihao Yuan}\\[0.3em]
University of Hamburg
\end{center}
\addtocontents{toc}{\protect\setcounter{tocdepth}{2}}
\tableofcontents
\newpage

\setlength{\abovedisplayskip}{8.5pt plus 2pt minus 3pt}
\setlength{\belowdisplayskip}{8.5pt plus 2pt minus 3pt}
\setlength{\abovedisplayshortskip}{4pt plus 2pt minus 1pt}
\setlength{\belowdisplayshortskip}{6pt plus 2pt minus 2pt}
\setlength{\jot}{4pt}
\setlength{\emergencystretch}{1.2em}
\clubpenalty=3000
\widowpenalty=3000

\section{Distinctions from Bias-Aware Inference}
\label{app bias aware}
\setcounter{equation}{0}
\renewcommand\theequation{SA-1.\arabic{equation}}
\renewcommand\theHequation{SA-1.\arabic{equation}}
\setcounter{proposition}{0}
\renewcommand\theproposition{SA-1.\arabic{proposition}}
\renewcommand\theHproposition{SA-1.\arabic{proposition}}

Bias-aware inference offers an elegant way to account for 
smoothing bias in regression discontinuity designs 
\cite{armstrong2018optimal,armstrong2020simple}. By incorporating 
a bound on the standardized bias into the critical value, it 
permits honest inference at bandwidths of the MSE-optimal order.

Validity recovery and fixed-length confidence intervals (FLCIs) for bias-aware inference \cite{armstrong2018optimal,armstrong2020simple} share one element, the folded-normal critical value~$\cv_{1-\alpha}(t)$ \cite{donoho1994statistical}. They use it in different ways. An FLCI is calibrated endogenously. That is, its quantile is delivered by the asymptotic normality of a proper studentized estimator. Its Gaussian part is the limiting law of the estimator itself, and $t$ is a known bound on the standardized worst-case bias over a smoothness class with a known constant $M$. Validity recovery is calibrated exogenously. Its Gaussian part is the injected noise, which is exactly Gaussian given $\Dn$, and $t=1/\sqrt{l_n}$ is set by the procedure. The whole data-dependent error $\hat\theta_h-\theta(\s_0)$, whatever its law, is a displacement that the diverging $l_n$ makes negligible. This section makes two consequences precise. Section \ref{sec SA smooth} shows that the rate loss $\sqrt{l_n}$, which Theorem \ref{th inevitability} shows to be unavoidable against regional shocks, also removes the need to know $M$, even on the smoothness classes used by bias-aware inference. Section \ref{sec SA flci} shows that bias tackling and stochastic calibration are two orthogonal jobs in constructing valid confidence intervals.  More specifically, we show that an FLCI built with the true $M$ undercovers strictly under the regional shock of Example \ref{ex shock GRD}.

\subsection{No Smoothness Constant}
\label{sec SA smooth}

Fix an integer $S\geq2$, a constant $M>0$ and $\varepsilon_0$ as in Assumption \ref{as smoothness GRD}. Let $\mathcal H_S(M)$ be the class of $f=(m_1,m_2)$ such that each $m_j$ has an extension $\bar m_j$ to $B(\s_0,\varepsilon_0)$ that is $(S-1)$-times continuously differentiable and satisfies
\begin{align*}
    \big|\partial^{\mathbf k}\bar m_j(\s)-\partial^{\mathbf k}\bar m_j(\s')\big|\leq M\|\s-\s'\|\qquad\text{for all }|\mathbf k|=S-1\text{ and all }\s,\s'\in B(\s_0,\varepsilon_0).
\end{align*}
This is the class on which bias-aware inference is usually built: $S-1$ derivatives, the highest ones Lipschitz with constant $M$. In this section, $\hat\theta_h$ is the estimator \eqref{eq local polynomial GRD} computed with polynomial order $S-1$ instead of $S$, and $w_{ih}$, $Q_n$, $\sdind$ and the recovered interval \eqref{eq CI recover GRD} are computed from it. Lemma \ref{lemma weights} holds with $S$ replaced by $S-1$. The bandwidth is $h=c_hn^{-1/(2S+d)}$, the MSE-optimal rate on $\mathcal H_S(M)$. At this bandwidth, the worst-case standardized bias over $\mathcal H_S(M)$ is of order $M$ and does not vanish.

\begin{proposition}
\label{prop SA smooth}
Fix $\alpha\in(0,1)$ and $M>0$. Suppose that Assumptions \ref{as design GRD} and \ref{as geometry GRD} hold, that Assumption \ref{as misspecification GRD} holds with $\F$ replaced by $\mathcal H_S(M)$, and that $l_n\to\infty$ with $l_n=o(nh^d)$. Then
\begin{align*}
    \sup_{f\in\mathcal H_S(M)}\big|\P\big(\theta(\s_0)\in\mathbf{CI}_{\mathrm{recover}}^{\mathrm{ind}}(\alpha)\big)-(1-\alpha)\big|\xrightarrow[n\to\infty]{}0.
\end{align*}
\end{proposition}

The interval $\mathbf{CI}_{\mathrm{recover}}^{\mathrm{ind}}(\alpha)$ does not involve $M$. The same interval is therefore valid on $\mathcal H_S(M)$ for every $M>0$. In Example \ref{ex shock GRD}, D2 holds by Section \ref{sec guarantee}, and D3 holds by Step 3 of the proof of Proposition \ref{prop ignore GRD}, with $T_j$ of order $S-1$ and $M_Sh^S\rho_S(h)$ replaced by $C_SMh^S$, together with $Q_n\geq c_W$, as in Section \ref{sec guarantee}. Proposition \ref{prop SA smooth} therefore applies for every $c\geq0$ and every law of $\zeta$.

\filbreak
\subsubsection*{Proof of Proposition \ref{prop SA smooth}}
Throughout this proof, we use the constants $c_\Gamma$, $c_W$ and $C_W$ of Lemma \ref{lemma weights} with $S$ replaced by $S-1$, and the event in part (c),
\begin{align*}
    \mathcal E_n:=\{\lambda_{\min}(S_{0,j})\geq c_\Gamma/2,\ j=1,2\}\cap\{N_h\leq2C_{\s}v_dnh^d\}.
\end{align*}

For the Taylor polynomial $T_j$ of order $S-1$ of $\bar m_j$ at $\s_0$, Taylor's theorem and the Lipschitz bound give
\begin{align*}
    |\bar m_j(\s)-T_j(\s)|\leq C_SM\|\s-\s_0\|^S,\qquad \s\in B(\s_0,\varepsilon_0),
\end{align*}
where $C_S$ depends only on $d$ and $S$. Step 1 of the proof of Theorem \ref{th 1 GRD} then gives
\begin{align*}
    \sup_{f\in\mathcal H_S(M)}|B_h|\leq2C_WC_SMh^S\qquad\text{on }\mathcal E_n.
\end{align*}
In Step 2, the indicator becomes $\1[2C_WC_SMh^S>\eta\sigma_0/(2\sqrt{m_n})]$, and it vanishes for all large $n$, since
\begin{align*}
    \sqrt{m_n}\,h^S\leq c_h^{(2S+d)/2}l_n^{-1/2}+h^S\to0.
\end{align*}
The rest of the proof is unchanged, which finishes the proof.
\par\smallskip

The bias does not vanish relative to the standard deviation of $\hat\theta_h$, but it is smaller than the injected noise by the factor $\sqrt{l_n}$. This one factor absorbs two unknown quantities at once: the bias, whose size depends on $M$, and the error from the dependence and the shocks, whose law cannot be learned from the window (Proposition \ref{prop window GRD}). Neither bound needs to be known. Bias-aware inference keeps the optimal rate and needs $M$ in return. The radius of $\mathbf{CI}_{\mathrm{recover}}^{\mathrm{ind}}(\alpha)$ shrinks at the rate $\sqrt{l_n}\,n^{-S/(2S+d)}$, and Theorem \ref{th inevitability} shows that a diverging factor of this kind is necessary against regional shocks.

\subsection{The Oracle FLCI under the Regional Shock}
\label{sec SA flci}

Consider Example \ref{ex shock GRD} with $f$ ranging over $\mathcal H_S(M)$ and the estimator of Section \ref{sec SA smooth}. On $\mathcal E_n'$, let
\begin{align*}
    \bar t_n:=\sup_{f\in\mathcal H_S(M)}\frac{|B_h|}{\sigma\{Q_n/(nh^d)\}^{1/2}},\qquad \mathrm{FLCI}(\alpha):=\Big[\hat\theta_h\pm\cv_{1-\alpha}(\bar t_n)\,\sigma\big\{Q_n/(nh^d)\big\}^{1/2}\Big].
\end{align*}
Off $\mathcal E_n'$, let $\mathrm{FLCI}(\alpha):=\R$. Here $\sigma\{Q_n/(nh^d)\}^{1/2}$ is the exact standard deviation of $\hat\theta_h$ without the shock. It is also the standard deviation that the window reveals. By the argument of Proposition \ref{prop window GRD}(ii), every window-based estimator of $\Omega_{nh}$ that is consistent without the shock, uniformly over $\mathcal H_S(M)$, converges to $\sigma^2Q_n$ under the shock. $\bar t_n$ is the worst-case standardized bias, computed with the true $M$. $\mathrm{FLCI}(\alpha)$ is therefore the FLCI of bias-aware inference with an oracle $M$ and an oracle standard error. Both $\bar t_n$ and $\sigma\{Q_n/(nh^d)\}^{1/2}$ are functions of $\Sn$, and $\bar t_n<\infty$ on $\mathcal E_n'$ when $h\leq\varepsilon_0$. Without the shock, $\mathrm{FLCI}(\alpha)$ has conditional coverage at least $1-\alpha$ for every $f\in\mathcal H_S(M)$, which is the defining property of an FLCI.

\filbreak
\begin{proposition}
\label{prop SA flci}
Fix $\alpha\in(0,1/2)$ and $M>0$. The following statements hold.
\begin{itemize}
    \item[(i)] On $\mathcal E_n'$, conditionally on $\Sn$, for every $n$ with $h\leq\varepsilon_0$, every $c>0$ and every law of $\zeta$ with $\E[\zeta]=0$ and $\E[\zeta^2]=1$,
    \begin{align*}
        \inf_{f\in\mathcal H_S(M)}\P_{f,c}\big(\theta(\s_0)\in\mathrm{FLCI}(\alpha)\mid\Sn\big)<1-\alpha.
    \end{align*}
    \item[(ii)] Let $\zeta\sim N(0,1)$. There is a constant $C_0<\infty$, depending only on $\alpha$, $\sigma$, $M$, $c_h$, $d$, $S$, $K$, $c_A$, $r_K$, $c_{\s}$ and $C_{\s}$, such that, on $\mathcal E_n$, for every $n$ with $h\leq\min\{\varepsilon_0,h_0\}$, where $\mathcal E_n$ and $h_0$ are as in Lemma \ref{lemma weights} with $S$ replaced by $S-1$, every $c>0$ and every $f\in\mathcal H_S(M)$,
    \begin{align*}
        \P_{f,c}\big(\theta(\s_0)\in\mathrm{FLCI}(\alpha)\mid\Sn\big)\leq\frac{2C_0}{c\sqrt{2\pi}}.
    \end{align*}
    In particular, for every $\epsilon\in(0,1)$ and every $c>2C_0/(\epsilon\sqrt{2\pi})$, this conditional coverage is below $\epsilon$, and $\limsup_{n\to\infty}\sup_{f\in\mathcal H_S(M)}\P_{f,c}(\theta(\s_0)\in\mathrm{FLCI}(\alpha))<\epsilon$.
\end{itemize}
\end{proposition}

Knowing $M$ does not help. The shock enters $\hat\theta_h$ in full and leaves the standard deviation that the window reveals unchanged. The studentized estimator is therefore the Gaussian variable on which $\mathrm{FLCI}(\alpha)$ is calibrated plus an independent term from the shock. Part (i) holds for every $c>0$, however small, and for every $n$ with $h\leq\varepsilon_0$. Part (ii) shows that, once $c$ exceeds the explicit threshold $2C_0/(\epsilon\sqrt{2\pi})$, the coverage of $\mathrm{FLCI}(\alpha)$ falls below $\epsilon$.

\subsubsection*{Proof of Proposition \ref{prop SA flci}}
Throughout this proof, we use the following events, with $S$ replaced by $S-1$ in \eqref{eq local polynomial GRD} and in Lemma \ref{lemma weights}:
\begin{align*}
    \mathcal E_n'&:=\big\{\lambda_{\min}(S_{0,j})>0,\ j=1,2\big\},\\
    \mathcal E_n&:=\big\{\lambda_{\min}(S_{0,j})\geq c_\Gamma/2,\ j=1,2\big\}\cap\big\{N_h\leq2C_{\s}v_dnh^d\big\},
\end{align*}
where $N_h:=\#\{i\leq n:\|\s_i-\s_0\|\leq h\}$. Here $\mathcal E_n'$ is the event \eqref{eq  en'}, $\mathcal E_n$ is the event of Lemma \ref{lemma weights}(c), and $\mathcal E_n\subset\mathcal E_n'$. On $\mathcal E_n$ and for $h\leq h_0$, Lemma \ref{lemma weights}(d) gives $\sum_i|L_{ih,j}(\s_0)|\leq C_W$ for $j=1,2$ and $c_W\leq Q_n\leq C_W$.

\smallskip
\noindent\textbf{Step 1.} \textit{Representation.} Step 0(a) in the proof of Proposition \ref{prop ignore GRD} uses only the reproduction of constants, so it holds for the estimator of order $S-1$. Let $b(f):=B_h/[\sigma\{Q_n/(nh^d)\}^{1/2}]$, and let $Z$ and $a_n$ be as in Step 2 of that proof. On $\mathcal E_n'$, conditionally on $\Sn$,
\begin{align*}
    \frac{\hat\theta_h-\theta(\s_0)}{\sigma\{Q_n/(nh^d)\}^{1/2}}=b(f)+Z+a_n\zeta,
\end{align*}
where $Z\sim N(0,1)$ is independent of $\zeta$. With $\bar c_n:=\cv_{1-\alpha}(\bar t_n)$ and $\psi$ as in Section \ref{app A}, the conditional coverage of $\mathrm{FLCI}(\alpha)$ is $\E[\psi_{\bar c_n}(b(f)+a_n\zeta)\mid\Sn]$.

\filbreak
\smallskip
\noindent\textbf{Step 2.} \textit{A symmetrization lemma.} Let $0\leq t<z$, and let
\begin{align*}
    u(s):=\{\psi_z(t+s)+\psi_z(-t+s)\}/2,\qquad s\in\R.
\end{align*}
We show that $u$ is even and strictly decreasing in $|s|$. Let $R$ be a Rademacher variable independent of $Z\sim N(0,1)$, and let $X:=Z+Rt$, so that $u(s)=\P(|X+s|\leq z)$. Since $X$ has the even density $p(x)=\{\phi(x-t)+\phi(x+t)\}/2$, the function $u$ is even and
\begin{align*}
    u'(s)=p(z+s)-p(z-s).
\end{align*}
For $s>0$, we have $|z+s-t|>|z-s-t|$ because $z>t$, and also $|z+s+t|>|z-s+t|$. Since $\phi$ is even and strictly decreasing on $[0,\infty)$, it follows that $p(z+s)<p(z-s)$ and hence $u'(s)<0$.

\smallskip
\noindent\textbf{Step 3.} \textit{Part (i).} By Lemma \ref{lemma folded}(b), $\bar c_n=\cv_{1-\alpha}(\bar t_n)>\bar t_n$. The map $f\mapsto B_h$ is linear, and $\mathcal H_S(M)$ is convex and symmetric, so $\{b(f):f\in\mathcal H_S(M)\}$ is an interval that is symmetric about zero and has supremum $\bar t_n$.

For $b\in[0,\bar t_n]$, let $u_b$ denote the function $u$ of Step 2 with $t=b$ and $z=\bar c_n$, and let $G(b):=\E[u_b(a_n\zeta)\mid\Sn]$. If $b(f)=b$, then $-f\in\mathcal H_S(M)$, $b(-f)=-b$, and $G(b)$ is the average of the conditional coverages at $f$ and at $-f$. Since $a_n>0$ on $\mathcal E_n'$ and $\P(\zeta\neq0)>0$, Step 2 gives
\begin{align*}
    G(\bar t_n)<u_{\bar t_n}(0)=\psi_{\bar c_n}(\bar t_n)=1-\alpha.
\end{align*}
By dominated convergence, $G$ is continuous, so $G(b)<1-\alpha$ for some $b=b(f)$ with $f\in\mathcal H_S(M)$, where $b=0$ if $\bar t_n=0$. The conditional coverage is therefore below $1-\alpha$ at $f$ or at $-f$.

\smallskip
\noindent\textbf{Step 4.} \textit{Part (ii).} Let $h\leq\min\{\varepsilon_0,h_0\}$. On $\mathcal E_n$, the proof of Proposition \ref{prop SA smooth} gives $|B_h|\leq2C_WC_SMh^S$ for every $f\in\mathcal H_S(M)$, and Lemma \ref{lemma weights}(d) gives $c_W\leq Q_n\leq C_W$. Since $nh^dh^{2S}=c_h^{2S+d}$, it follows that
\begin{align*}
    \bar t_n\leq T\quad\text{on }\mathcal E_n,\qquad T:=2C_WC_SMc_h^{(2S+d)/2}/(\sigma c_W^{1/2}).
\end{align*}
By Lemma \ref{lemma folded}(b), $\bar c_n\leq T+z_{1-\alpha/2}$.

For $\zeta\sim N(0,1)$, Step 1 shows that, conditionally on $\Sn$, the studentized estimator $b(f)+Z+a_n\zeta$ is normal with mean $b(f)$ and variance $1+a_n^2$, so its density is bounded by $\phi(0)/a_n$. Since the conditional coverage of $\mathrm{FLCI}(\alpha)$ is the probability that this variable falls in an interval of length $2\bar c_n$, it is at most $2\bar c_n\phi(0)/a_n$. Since $a_n=c/(\sigma Q_n^{1/2})\geq c/(\sigma C_W^{1/2})$ on $\mathcal E_n$, the conditional coverage is at most
\begin{align*}
    2(T+z_{1-\alpha/2})\sigma C_W^{1/2}\phi(0)/c=2C_0/(c\sqrt{2\pi}),\qquad C_0:=(T+z_{1-\alpha/2})\sigma C_W^{1/2}.
\end{align*}
This bound does not depend on $f$, so the unconditional coverage is at most
\begin{align*}
    \P(\mathcal E_n^c)+2C_0/(c\sqrt{2\pi}),
\end{align*}
uniformly over $\mathcal H_S(M)$. Since $\P(\mathcal E_n^c)\to0$ by Lemma \ref{lemma weights}(c), this gives the upper limit and finishes the proof.

\newpage

\section{Proof of Results in Section \ref{sec 2}}
\label{app A}
\setcounter{equation}{0}
\renewcommand\theequation{SA-2.\arabic{equation}}
\renewcommand\theHequation{SA-2.\arabic{equation}}

Throughout Sections \ref{app A}--\ref{app lemma GRD}, $\bu_i=(\s_i-\s_0)/h$, and $\mathcal E_n$, $c_\Gamma$, $C_W$, $c_W$ are as in Lemma \ref{lemma weights}. Recall that $\mathcal E_n\subset\mathcal E_n'$. $C$ denotes a generic finite constant that does not depend on $n$, $f$ or the realization of the data, and may change from line to line.

In Example \ref{ex shock GRD}, write the outcomes without and with the shock as
\begin{align*}
    Y_i^0&:=m_1(\s_i)\1[\s_i\in A]+m_2(\s_i)\1[\s_i\in A^c]+g_i,\\
    Y_i&=Y_i^0+c(nh^d)^{-1/2}\zeta\,\1[\s_i\in A\cap B(\s_0,h)].
\end{align*}
For $z\geq0$ and $v\in\R$, let
\begin{align*}
    \psi_z(v):=\Phi(z-v)-\Phi(-z-v)=\P(|Z+v|\leq z),\qquad Z\sim N(0,1).
\end{align*}
For $z>0$, the function $\psi_z$ is even, and for $v>0$, $\psi_z'(v)=\phi(z+v)-\phi(z-v)<0$ because $|z+v|>|z-v|$. Hence $\psi_z$ is strictly decreasing in $|v|$, and $\psi_{z_{1-\alpha/2}}(0)=1-\alpha$.

\subsubsection*{Proof of Proposition \ref{prop ignore GRD}}

\noindent\textbf{Step 0.} \textit{Two facts on $\mathcal E_n'$.} (a) $\sum_iw_{ih}\1[\s_i\in A\cap B(\s_0,h)]=1$. (b) For every $a\in\R$, the residuals $\hat e_i$ of all units with $\s_i\in B(\s_0,h)$ are unchanged when every $Y_i$ is replaced by $Y_i-a\1[\s_i\in A\cap B(\s_0,h)]$.

For (a), on $\mathcal E_n'$, $L_{ih,2}(\s_0)=0$ whenever $\s_i\in A$, and $L_{ih,1}(\s_0)=0$ whenever $\s_i\notin A\cap B(\s_0,h)$, because $K$ vanishes outside $B(\mathbf 0,1)$. Hence, by polynomial reproduction with $p\equiv1$,
\begin{align*}
    \sum_iw_{ih}\1[\s_i\in A\cap B(\s_0,h)]=\sum_iL_{ih,1}(\s_0)=1.
\end{align*}

For (b), the fitted polynomial on the treated side is $\hat m_1(\s;\s_0)=\r_S((\s-\s_0)/h)^\top\hat{\mathbf b}_1$ with
\begin{align*}
    \hat{\mathbf b}_1:=S_{0,1}^{-1}\frac{1}{nh^d}\sum_{i=1}^nK(\bu_i)\1[\s_i\in A]\,\r_S(\bu_i)Y_i.
\end{align*}
Every unit with $K(\bu_i)\1[\s_i\in A]\neq0$ lies in $A\cap B(\s_0,h)$, and $\r_S(\bu)^\top\e_0=1$ because the first entry of $\r_S(\bu)$ is one. Replacing $Y_i$ by $Y_i-a\1[\s_i\in A\cap B(\s_0,h)]$ therefore changes $\hat{\mathbf b}_1$ by
\begin{align*}
    -a\,S_{0,1}^{-1}\frac{1}{nh^d}\sum_{i=1}^nK(\bu_i)\1[\s_i\in A]\,\r_S(\bu_i)\r_S(\bu_i)^\top\e_0=-a\,\e_0.
\end{align*}
Hence $\hat m_1(\cdot\,;\s_0)$ changes by the constant $-a$, while the fit on the control side stays the same because $Y_i$ is unchanged for $\s_i\in A^c$. For $\s_i\in A\cap B(\s_0,h)$, both $Y_i$ and $\hat m_1(\s_i;\s_0)$ decrease by $a$, and for $\s_i\in A^c\cap B(\s_0,h)$ neither $Y_i$ nor the fitted value changes, so $\hat e_i$ is unchanged in both cases.

\smallskip
\noindent\textbf{Step 1.} \textit{Representation.} Since $\E[\zeta]=0$, we have $\E[e_i\mid\Sn]=0$, and on $\mathcal E_n'$ Step 0(a) gives
\begin{align}
\label{eq A rep}
    \hat\theta_h-B_h-\theta(\s_0)=\hat\theta_h-\E[\hat\theta_h\mid\Sn]=\sum_iw_{ih}g_i+\frac{c}{\sqrt{nh^d}}\,\zeta.
\end{align}
Conditionally on $\Sn$, $\sum_iw_{ih}g_i\sim N(0,\sigma^2Q_n/(nh^d))$ and is independent of $\zeta$, so
\begin{align*}
    \Omega_{nh}=\sigma^2Q_n+c^2.
\end{align*}
Moreover, $Q_n>0$ on $\mathcal E_n'$, since $\sum_iL_{ih,1}(\s_0)=1$.

Off $\mathcal E_n'$, the weights of each side $j$ with singular $S_{0,j}$ vanish, and $\P((\mathcal E_n')^c)\to0$ by Lemma \ref{lemma weights}(c). When $c=0$, we have $e_i=g_i$, so \eqref{eq Omega GRD} gives $\Omega_{nh}=\sigma^2nh^d\sum_iw_{ih}^2=\sigma^2Q_n$ everywhere.

\smallskip
\noindent\textbf{Step 2.} \textit{Parts (i)--(iii).} On $\mathcal E_n'$, let
\begin{align*}
    Z:=\frac{\sum_iw_{ih}g_i}{\sigma\{Q_n/(nh^d)\}^{1/2}},\qquad a_n:=\frac{c}{\sigma Q_n^{1/2}}.
\end{align*}
Conditionally on $\Sn$, the variable $Z$ is $N(0,1)$ and independent of $\zeta$, and $a_n=\{\varrho_n/(1-\varrho_n)\}^{1/2}$ because $\varrho_n/(1-\varrho_n)=c^2/(\sigma^2Q_n)$.

By \eqref{eq A rep}, $\theta(\s_0)$ lies in \eqref{eq ignore CI GRD} if and only if $|Z+a_n\zeta|\leq z_{1-\alpha/2}$, so the conditional coverage is $\E[\psi_{z_{1-\alpha/2}}(a_n\zeta)\mid\Sn]$, which is the expression in (i). Since $\E[\zeta^2]=1$, we have $\P(\zeta\neq0)>0$, and since $a_n>0$ and $\psi_{z_{1-\alpha/2}}$ is strictly decreasing in $|v|$, it follows that
\begin{align*}
    \E[\psi_{z_{1-\alpha/2}}(a_n\zeta)\mid\Sn]<\psi_{z_{1-\alpha/2}}(0)=1-\alpha.
\end{align*}
This proves (i).

For (ii), on $\mathcal E_n$, $Q_n\leq C_W$ by Lemma \ref{lemma weights}(d), so that
\begin{align*}
    a_n|\zeta|\geq c\,\sigma^{-1}C_W^{-1/2}|\zeta|\qquad\text{and}\qquad\psi_{z_{1-\alpha/2}}(a_n\zeta)\leq\psi_{z_{1-\alpha/2}}\big(c\,\sigma^{-1}C_W^{-1/2}\zeta\big).
\end{align*}
Hence
\begin{align*}
    \P_{f,c}\big(\theta(\s_0)\in\eqref{eq ignore CI GRD}\big)\leq\P(\mathcal E_n^c)+\E\big[\psi_{z_{1-\alpha/2}}(c\,\sigma^{-1}C_W^{-1/2}\zeta)\big].
\end{align*}
Here $\P(\mathcal E_n^c)\to0$ by Lemma \ref{lemma weights}(c), and by the argument for (i), the last expectation equals
\begin{align*}
    \P(|Z+c\,\sigma^{-1}C_W^{-1/2}\zeta|\leq z_{1-\alpha/2})<1-\alpha.
\end{align*}

For (iii), Lemma \ref{lemma Qn} gives $Q_n\xrightarrow{\P}Q\in(0,\infty)$, so $\varrho_n\xrightarrow{\P}\varrho$. By dominated convergence, the map
\begin{align*}
    x\mapsto\E[\psi_{z_{1-\alpha/2}}(c\,\sigma^{-1}x^{-1/2}\zeta)]
\end{align*}
is continuous on $(0,\infty)$, and by Step 1 and (i), the coverage equals
\begin{align*}
    \E\Big[\1_{\mathcal E_n'}\,\E\big[\psi_{z_{1-\alpha/2}}(c\,\sigma^{-1}x^{-1/2}\zeta)\big]\Big|_{x=Q_n}\Big]+\P_{f,c}\big(\{\theta(\s_0)\in\eqref{eq ignore CI GRD}\}\cap(\mathcal E_n')^c\big),
\end{align*}
which converges to $\E[\psi_{z_{1-\alpha/2}}(c\,\sigma^{-1}Q^{-1/2}\zeta)]$ by the continuous mapping theorem and bounded convergence, since the last term lies between $0$ and $\P((\mathcal E_n')^c)$, which tends to zero. Since $c\,\sigma^{-1}Q^{-1/2}=\{\varrho/(1-\varrho)\}^{1/2}$, this is the limit in (iii).

\smallskip
\noindent\textbf{Step 3.} \textit{Consistency of $\sdind$ for the remaining part.} We show that, for every $c\geq0$ and $\eta>0$,
\begin{align}
\label{eq A sdind}
    \sup_{f\in\F}\P_{f,c}\big(|\sdind^2-\sigma^2Q_n|>\eta\big)\to0.
\end{align}
The residuals entering $\sdind$ are those with $w_{ih}\neq0$, whose locations lie in $B(\s_0,h)$, so Step 0(b) with $a=c(nh^d)^{-1/2}\zeta$ shows that on $\mathcal E_n'$ they coincide with the residuals computed from $\{Y_i^0\}$. It therefore suffices to treat $c=0$.

Take $h$ so small that $B(\s_0,h)\subset B(\s_0,\varepsilon_0)$. For $j=1,2$, let $T_j$ be the Taylor polynomial of order $S$ of $\bar m_j$ at $\s_0$ and $R_j:=\bar m_j-T_j$, so that $|R_j(\s)|\leq M_Sh^S\rho_S(h)$ for $\|\s-\s_0\|\leq h$ by Assumption \ref{as smoothness GRD}. For $\s_i\in A_j\cap B(\s_0,h)$, write $\hat e_i=g_i-\Delta_i$. Since the fit reproduces $T_j$ exactly,
\begin{align*}
    \Delta_i=\r_S(\bu_i)^\top S_{0,j}^{-1}\frac{1}{nh^d}\sum_{k=1}^nK(\bu_k)\1[\s_k\in A_j]\,\r_S(\bu_k)\big\{R_j(\s_k)+g_k\big\}-R_j(\s_i).
\end{align*}
On $\mathcal E_n$, we have $\|S_{0,j}^{-1}\|\leq2/c_\Gamma$, $\|\r_S(\bu)\|\leq C$ for $\|\bu\|\leq1$, $K\leq\bar K$ and $\sum_k\1[\|\s_k-\s_0\|\leq h]\leq2C_{\s}v_dnh^d$, and hence
\begin{align*}
    D_n:=\max_{i:\,\s_i\in B(\s_0,h)}|\Delta_i|\leq Ch^S\rho_S(h)+C\sum_{j=1}^2\Big\|\frac{1}{nh^d}\sum_{k=1}^nK(\bu_k)\1[\s_k\in A_j]\,\r_S(\bu_k)g_k\Big\|,
\end{align*}
and the conditional second moment of the last norm given $\Sn$ is at most $C/(nh^d)$ on $\mathcal E_n$. The bound does not depend on $f$, so $\sup_{f\in\F}\P_{f,0}(D_n>\eta)\to0$ for every $\eta>0$. Next, we have
\begin{align*}
    \big|\sdind^2-\sigma^2Q_n\big|\leq\Big|nh^d\sum_iw_{ih}^2(g_i^2-\sigma^2)\Big|+2D_n\,nh^d\sum_iw_{ih}^2|g_i|+D_n^2Q_n.
\end{align*}
On $\mathcal E_n$, we have $|w_{ih}|\leq C_W(nh^d)^{-1}$ and $Q_n\leq C_W$, so the conditional second moment of the first term is
\begin{align*}
    2\sigma^4(nh^d)^2\sum_iw_{ih}^4\leq2\sigma^4C_W^3/(nh^d),\qquad\text{and}\qquad \E[nh^d\sum_iw_{ih}^2|g_i|\mid\Sn]\leq\sigma C_W.
\end{align*}
Since $\Sn$ and $\{g_i\}$ do not depend on $f$, \eqref{eq A sdind} follows. As $\Omega_{nh}=\sigma^2Q_n$ when $c=0$ (Step 1), \eqref{eq A sdind} with $c=0$ shows that $\sdind^2$ satisfies the premise of Proposition \ref{prop window GRD} (ii).

\smallskip
\noindent\textbf{Step 4.} \textit{Part (iv).} On $\mathcal E_n$, $Q_n\geq c_W$ by Lemma \ref{lemma weights}(d), so $R_n:=\sdind/(\sigma Q_n^{1/2})\xrightarrow{\P}1$ by \eqref{eq A sdind}. On $\mathcal E_n'$, $\theta(\s_0)$ lies in the interval of part (iv) if and only if
\begin{align*}
    |Z+a_n\zeta|\leq z_{1-\alpha/2}R_n.
\end{align*}
For (ii), fix $\epsilon\in(0,1)$. Since $\mathcal E_n\in\Sn$ and $\psi_{z_{1-\alpha/2}(1+\epsilon)}$ is strictly decreasing in $|v|$,
\begin{align*}
    \P_{f,c}(\theta(\s_0)\in\text{interval})\leq\P(\mathcal E_n^c)+\P(|R_n-1|>\epsilon)+\E\big[\psi_{z_{1-\alpha/2}(1+\epsilon)}(c\,\sigma^{-1}C_W^{-1/2}\zeta)\big].
\end{align*}
Letting $n\to\infty$ and then $\epsilon\to0$, by dominated convergence, gives the bound in (ii).

For (iii), conditionally on $\Sn$, $Z+a_n\zeta$ has characteristic function $t\mapsto e^{-t^2/2}\E[e^{\mathrm{i}ta_n\zeta}\mid\Sn]$, which converges in probability to that of $Z+a\zeta$, $a:=c\,\sigma^{-1}Q^{-1/2}$, because $a_n\xrightarrow{\P}a$. Hence $Z+a_n\zeta\Rightarrow Z+a\zeta$, and by Slutsky's lemma
\begin{align*}
    (Z+a_n\zeta)/R_n\Rightarrow Z+a\zeta.
\end{align*}
The law of $Z+a\zeta$ is continuous, so the coverage converges to $\P(|Z+a\zeta|\leq z_{1-\alpha/2})$, which is the limit in (iii). This finishes the proof.

\subsubsection*{Proof of Proposition \ref{prop window GRD}}
\textit{(i)} The outcomes without the shock are
\begin{align*}
    Y_i^0=Y_i-c(nh^d)^{-1/2}\zeta\,\1[\s_i\in A\cap B(\s_0,h)],
\end{align*}
with the same $\Sn$ and $\{g_i\}$. Step 0(b) in the proof of Proposition \ref{prop ignore GRD}, with $a=c(nh^d)^{-1/2}\zeta$, shows that on $\mathcal E_n'$ the residuals of all units with $\s_i\in B(\s_0,h)$ computed from $\{Y_i\}$ coincide with those computed from $\{Y_i^0\}$. Any studentizer that is a function of $\Sn$ and these residuals therefore coincides with its value in the model without the shock.

\smallskip
\noindent\textit{(ii)} For $\s_i\in A\cap B(\s_0,h)$, $Y_i=m_1(\s_i)+c(nh^d)^{-1/2}\zeta+g_i$, and for $\s_i\in A^c\cap B(\s_0,h)$, $Y_i=m_2(\s_i)+g_i$. Fix $x\in\R$ and let
\begin{align*}
    f'_x:=(m_1+c(nh^d)^{-1/2}x,m_2).
\end{align*}
Then $f'_x\in\F$, because $\bar m_1+c(nh^d)^{-1/2}x$ extends $m_1+c(nh^d)^{-1/2}x$ and adding a constant changes only the zeroth-order term of the Taylor expansion, so the remainder bound in \eqref{eq function class GRD} is unchanged.

Replacing $\zeta$ by $x$ turns $\Sn$ and the window data into those generated under $\P_{f'_x,0}$ from the same $\Sn$ and $\{g_i\}$. Since $\zeta$ is independent of $(\Sn,\{g_i\})$, Fubini's theorem gives, for every event $\mathcal B$ determined by $\Sn$ and the window data,
\begin{align*}
    \P_{f,c}(\mathcal B)=\E\big[\pi_{\mathcal B}(\zeta)\big],\qquad\pi_{\mathcal B}(x):=\P_{f'_x,0}(\mathcal B),
\end{align*}
which is the first claim.

Now let $\widehat\Omega_n$ be window-based with
\begin{align*}
    \sup_{f\in\F}\P_{f,0}(|\widehat\Omega_n-\Omega_{nh}|>\eta)\to0\qquad\text{for every }\eta>0,
\end{align*}
and take $\mathcal B:=\{|\widehat\Omega_n-\sigma^2Q_n|>\eta\}$. Under $\P_{f'_x,0}$, we have $e_i=g_i$, so \eqref{eq Omega GRD} gives $\Omega_{nh}=\sigma^2nh^d\sum_iw_{ih}^2=\sigma^2Q_n$, and since $f'_x\in\F$,
\begin{align*}
    \pi_{\mathcal B}(x)\leq\sup_{f\in\F}\P_{f,0}(|\widehat\Omega_n-\Omega_{nh}|>\eta)\qquad\text{for every }x.
\end{align*}
Hence $\P_{f,c}(\mathcal B)=\E[\pi_{\mathcal B}(\zeta)]\to0$.

Under $\P_{f,c}$, $\Omega_{nh}=\sigma^2Q_n+c^2$ on $\mathcal E_n'$, so $|\widehat\Omega_n-\Omega_{nh}|\leq c^2/2$ on $\mathcal E_n'$ implies $|\widehat\Omega_n-\sigma^2Q_n|\geq c^2/2>c^2/4$. Hence
\begin{align*}
    \P_{f,c}\big(|\widehat\Omega_n-\Omega_{nh}|\leq c^2/2\big)\leq\P((\mathcal E_n')^c)+\P_{f,c}\big(|\widehat\Omega_n-\sigma^2Q_n|>c^2/4\big)\to0,
\end{align*}
so $\widehat\Omega_n$ is not consistent for $\Omega_{nh}$ under $\P_{f,c}$. This finishes the proof.

\filbreak
\subsubsection*{Proof of Theorem \ref{th endogenous GRD}}
\noindent\textit{(i)} We use $\P_{f,c}$ also for the joint law of $\Dn$ and $\zeta$. Write $U_n:=(nh^d)^{1/2}\sum_iw_{ih}g_i$ and let $\widehat\Omega_n^0$ denote $\widehat\Omega_n$ computed from $\{Y_i^0\}$. Conditionally on $\Sn$, $U_n$ has the law $N(0,\sigma^2Q_n)$, so $U_n=O_{\P}(1)$ by Lemma~\ref{lemma weights}(c)--(d). By assumption, $U_n/(\widehat\Omega_n^0)^{1/2}$ converges weakly to $N(0,1)$, and since this limit has no atom at zero, the absolute value of the ratio is bounded away from zero in probability. Together with $U_n=O_{\P}(1)$, this shows that $(\widehat\Omega_n^0)^{1/2}=O_{\P}(1)$.

By \eqref{eq A rep} and Proposition~\ref{prop window GRD}(i), on $\mathcal E_n'$ the coverage event is
\begin{align*}
    |U_n+c\zeta|\leq \za(\widehat\Omega_n^0)^{1/2}.
\end{align*}
For every $M>0$ and $c>0$, the triangle inequality gives
\begin{align*}
    &\P_{f,c}\big(\theta(\s_0)\in I_n(\alpha),\,\zeta\neq0\big)\\
    &\quad\leq \P\big((\mathcal E_n')^c\big)+\P(0<|\zeta|\leq M/c)
    +\P\big(|U_n|+\za(\widehat\Omega_n^0)^{1/2}>M\big).
\end{align*}
Fix $\epsilon>0$. The last probability does not depend on $c$, and since $U_n$ and $(\widehat\Omega_n^0)^{1/2}$ are bounded in probability, there exists $M>0$ such that
\begin{align*}
    \limsup_{n\to\infty}\P\big(|U_n|+\za(\widehat\Omega_n^0)^{1/2}>M\big)<\epsilon/2.
\end{align*}
Since $\P(0<|\zeta|\leq t)\to0$ as $t\downarrow0$, there exists $c_\epsilon>0$ such that $\P(0<|\zeta|\leq M/c_\epsilon)<\epsilon/2$. For every $c\geq c_\epsilon$, $\P(0<|\zeta|\leq M/c)\leq\P(0<|\zeta|\leq M/c_\epsilon)$, so the display above and $\P((\mathcal E_n')^c)\to0$ give
\begin{align*}
    \limsup_{n\to\infty}\P_{f,c}\big(\theta(\s_0)\in I_n(\alpha),\,\zeta\neq0\big)<\epsilon.
\end{align*}
By independence and the assumed convergence under $\P_{f,0}$, for every $c>0$,
\begin{align*}
    \P_{f,c}\big(\theta(\s_0)\in I_n(\alpha),\,\zeta=0\big)
    &=\P(\zeta=0)\P_{f,0}\big(\theta(\s_0)\in I_n(\alpha)\big)\\
    &\longrightarrow (1-\alpha)\P(\zeta=0).
\end{align*}
For every $c\geq c_\epsilon$, the coverage is at least its part on $\{\zeta=0\}$ and at most the sum of its parts on $\{\zeta=0\}$ and $\{\zeta\neq0\}$, which proves (i).

\smallskip
\noindent\textit{(ii)} Proposition~\ref{prop window GRD}(i) and $\P(\mathcal E_n')\to1$ transfer $\widehat\Omega_n-\sigma^2Q_n\xrightarrow{\P}0$ from $\P_{f,0}$ to $\P_{f,c}$ for each fixed $c>0$. Since $Q_n\geq c_W>0$ with probability tending to one by Lemma~\ref{lemma weights}(c)--(d), it follows that $\widehat\Omega_n^{1/2}/(\sigma Q_n^{1/2})\xrightarrow{\P}1$ under $\P_{f,c}$. Step 4 of the proof of Proposition~\ref{prop ignore GRD} now applies with $\widehat\Omega_n^{1/2}$ in place of $\sdind$, which finishes the proof.

\filbreak
\subsubsection*{Proof of Theorem \ref{th standard rate}}
We use $\P_{f,c}$ also for the joint law of $\Dn$, $\zeta$ and $V$. Let $\hat\theta_h^0$, $L_n^0(\alpha)$, $U_n^0(\alpha)$ and $J_n^0(\alpha)$ denote $\hat\theta_h$, $L_n(\alpha)$, $U_n(\alpha)$ and $J_n(\alpha)$ computed from $\{Y_i^0\}$ with the same $V$.

\smallskip
\noindent\textbf{Step 1.} \textit{The shock shifts the interval.} By Step 0(a) in the proof of Proposition~\ref{prop ignore GRD}, on $\mathcal E_n'$,
\begin{align*}
    \hat\theta_h=\hat\theta_h^0+c(nh^d)^{-1/2}\zeta.
\end{align*}
By Proposition~\ref{prop window GRD}(i), on $\mathcal E_n'$ the residuals $\hat e_i$ with $\s_i\in B(\s_0,h)$ coincide with those computed from $\{Y_i^0\}$. Since $\E[\zeta]=0$ and $\zeta$ is independent of $\Sn$, $B_h$ does not depend on $c$. Hence $L_n(\alpha)=L_n^0(\alpha)$ and $U_n(\alpha)=U_n^0(\alpha)$ on $\mathcal E_n'$, and
\begin{align*}
    J_n(\alpha)=J_n^0(\alpha)+c(nh^d)^{-1/2}\zeta\qquad\text{on }\mathcal E_n'.
\end{align*}

\smallskip
\noindent\textbf{Step 2.} \textit{Coverage bound.} Fix $c>0$ and $C_0>0$. By Step 1, on $\mathcal E_n'$, $\theta(\s_0)\in J_n(\alpha)$ if and only if $\theta(\s_0)-c(nh^d)^{-1/2}\zeta\in J_n^0(\alpha)$, that is, if and only if
\begin{align*}
    c\zeta\in\Big[(nh^d)^{1/2}\big\{\theta(\s_0)-\hat\theta_h^0+B_h-U_n^0(\alpha)\big\},\,(nh^d)^{1/2}\big\{\theta(\s_0)-\hat\theta_h^0+B_h-L_n^0(\alpha)\big\}\Big].
\end{align*}
The end points of this interval are functions of $\Sn$, $\{g_i\}$ and $V$, and its length is $(nh^d)^{1/2}\{U_n^0(\alpha)-L_n^0(\alpha)\}$. Since $\Sn$, $\{g_i\}$ and $V$ are independent of $\zeta$, the event has conditional probability given $\Sn$, $\{g_i\}$ and $V$ at most
\begin{align*}
    \sup_{x\in\R}\P\big(x\leq\zeta\leq x+C_0/c\big)\qquad\text{on }\Big\{(nh^d)^{1/2}\{U_n^0(\alpha)-L_n^0(\alpha)\}\leq C_0\Big\},
\end{align*}
and at most one otherwise. The joint law of $\Sn$, $\{g_i\}$ and $V$ does not depend on $c$, so $U_n^0(\alpha)-L_n^0(\alpha)$ under $\P_{f,c}$ has the law of $U_n(\alpha)-L_n(\alpha)$ under $\P_{f,0}$. Hence, for every $n$,
\begin{align}
\label{eq A standard rate}
    \P_{f,c}\big(\theta(\s_0)\in J_n(\alpha)\big)&\leq\P\big((\mathcal E_n')^c\big)+\P_{f,0}\Big((nh^d)^{1/2}\{U_n(\alpha)-L_n(\alpha)\}>C_0\Big)\notag\\
    &\quad+\sup_{x\in\R}\P\big(x\leq\zeta\leq x+C_0/c\big).
\end{align}
Since $\mathcal E_n\subset\mathcal E_n'$, Lemma~\ref{lemma weights}(c) gives $\P((\mathcal E_n')^c)\to0$, and taking the upper limit as $n\to\infty$ gives the first display of the theorem.

\smallskip
\noindent\textbf{Step 3.} \textit{A fixed shock strength.} Suppose now that $(nh^d)^{1/2}\{U_n(\alpha)-L_n(\alpha)\}$ is bounded in probability under $\P_{f,0}$ and that the distribution function of $\zeta$ is continuous. Fix $\epsilon>0$. Since the length is bounded in probability, there exists $C_0>0$ such that
\begin{align*}
    \limsup_{n\to\infty}\P_{f,0}\Big((nh^d)^{1/2}\{U_n(\alpha)-L_n(\alpha)\}>C_0\Big)<\epsilon/2.
\end{align*}
A continuous distribution function is uniformly continuous on $\R$, so there exists $t_0>0$ such that $\sup_{x\in\R}\P(x\leq\zeta\leq x+t_0)<\epsilon/2$. Set $c_\epsilon:=C_0/t_0$. Every $c\geq c_\epsilon$ satisfies $C_0/c\leq t_0$, so $\sup_{x\in\R}\P(x\leq\zeta\leq x+C_0/c)<\epsilon/2$, and the first display of the theorem gives
\begin{align*}
    \limsup_{n\to\infty}\P_{f,c}\big(\theta(\s_0)\in J_n(\alpha)\big)<\epsilon.
\end{align*}
Since the law $N(0,1)$ has a continuous distribution function, this finishes the proof.

\filbreak
\subsubsection*{Proof of Corollary \ref{cor trivial}}
The interval $[\hat\theta_h-B_h\pm R_n]$ is the interval $J_n(\alpha)$ of Theorem~\ref{th standard rate} with $L_n(\alpha):=-R_n$ and $U_n(\alpha):=R_n$. Fix $c>0$ and $M>0$, and apply \eqref{eq A standard rate} with $C_0:=2M$. Since $\zeta\sim N(0,1)$ satisfies $\sup_{x\in\R}\P(x\leq\zeta\leq x+t)\leq\phi(0)t$ for every $t>0$, this gives, for every $n$,
\begin{align*}
    \P_{f,c}\big(\theta(\s_0)\in[\hat\theta_h-B_h\pm R_n]\big)\leq\P\big((\mathcal E_n')^c\big)+\P_{f,0}\big((nh^d)^{1/2}R_n>M\big)+\frac{2\phi(0)M}{c}.
\end{align*}
By assumption, the left-hand side has limit inferior at least $1-\alpha$, and $\P((\mathcal E_n')^c)\to0$ by Lemma~\ref{lemma weights}(c). Taking the limit inferior as $n\to\infty$ gives
\begin{align*}
    1-\alpha\leq\liminf_{n\to\infty}\P_{f,0}\big((nh^d)^{1/2}R_n>M\big)+\frac{2\phi(0)M}{c}.
\end{align*}
Letting $c\to\infty$ gives the claim and finishes the proof.

\filbreak
\subsubsection*{Proof of Corollary \ref{cor trilemma}}
Suppose that an endogenously calibrated interval satisfies T1 and T3. By Corollary~\ref{cor trivial}, for every $M>0$,
\begin{align*}
    \liminf_{n\to\infty}\P_{f,0}\big((nh^d)^{1/2}R_n>M\big)\geq1-\alpha>0.
\end{align*}
Hence $(nh^d)^{1/2}R_n$ is not bounded in probability under $\P_{f,0}$, so T2 fails. This finishes the proof.

\newpage
\section{Proof of Results in Section \ref{sec 3}}
\label{app B}
\setcounter{equation}{0}
\renewcommand\theequation{SA-3.\arabic{equation}}
\renewcommand\theHequation{SA-3.\arabic{equation}}

\subsubsection*{Proof of Proposition \ref{prop shocks}}
We assume, as is implicit in \eqref{eq shock decomposition}, that the field is jointly measurable in $(\x,\omega)$ and that the regions $R_r$ are Borel sets. Since the field is independent of $\{\s_i\}$, conditional moments given $\Sn$ are the moments of the field evaluated at the realized physical locations $\lambda_n\s_i$. In particular, $\E[e_i\mid\Sn]=\E[e_{\x}]|_{\x=\lambda_n\s_i}=0$, because $\varepsilon_{\x}$, $\eta_r$ and $\zeta_j$ have mean zero, so Assumption \ref{as design GRD} (iii) holds.

For D2, write $\sum_iw_{ih}e_i=X_1+X_2+X_3$ with
\begin{align*}
    X_1:=\sum_iw_{ih}\varepsilon_{\lambda_n\s_i},\qquad X_2:=\sum_r\eta_r\sum_iw_{ih}\1[\lambda_n\s_i\in R_r],\qquad X_3:=\sum_{j=1}^J\zeta_j\sum_iw_{ih}\psi_j(\s_i),
\end{align*}
where we used $\psi_j(\lambda_n\s_i/\lambda_n)=\psi_j(\s_i)$. Then
\begin{align*}
    \Omega_{nh}\leq3\sum_{k=1}^3\Omega_{nh}^{(k)},\qquad \Omega_{nh}^{(k)}:=nh^d\mathrm{Var}(X_k\mid\Sn).
\end{align*}
We work on the event $\mathcal E_n$ of Lemma \ref{lemma weights}, on which $|w_{ih}|\leq2C_W(nh^d)^{-1}\1[\|\bu_i\|\leq1]$ and $N_h\leq2C_{\s}v_dnh^d$. Since $\P(\mathcal E_n)\to1$, it suffices to bound each $\Omega_{nh}^{(k)}$ on $\mathcal E_n$ by a quantity that is $O_{\P}(1)$ or $o_{\P}(1)$.

\smallskip
\noindent\textbf{Step 1.} \textit{Background field.} Let
\begin{align*}
    c_\varepsilon(\x,\y):=\mathrm{Cov}(\varepsilon_{\x},\varepsilon_{\y}),\qquad V_\varepsilon:=\sup_{\x}\E[\varepsilon_{\x}^2],\qquad C_1:=\sup_{\x}\int|c_\varepsilon(\x,\x+\y)|\,d\y.
\end{align*}
On $\mathcal E_n$,
\begin{align*}
    \Omega_{nh}^{(1)}&=nh^d\sum_{i,j}w_{ih}w_{jh}c_\varepsilon(\lambda_n\s_i,\lambda_n\s_j)\leq\frac{4C_W^2}{nh^d}\big(V_\varepsilon N_h+T_n\big),\\
    T_n&:=\sum_{i\neq j}\1[\|\bu_i\|\leq1,\|\bu_j\|\leq1]\,|c_\varepsilon(\lambda_n\s_i,\lambda_n\s_j)|.
\end{align*}
By Tonelli's theorem and the change of variables $\mathbf t=\s+\y/\lambda_n$,
\begin{align*}
    \E T_n&\leq n^2C_{\s}^2\int_{B(\s_0,h)}\int_{\R^d}|c_\varepsilon(\lambda_n\s,\lambda_n\mathbf t)|\,d\mathbf t\,d\s\\
    &=n^2C_{\s}^2\lambda_n^{-d}\int_{B(\s_0,h)}\int_{\R^d}|c_\varepsilon(\lambda_n\s,\lambda_n\s+\y)|\,d\y\,d\s\\
    &\leq C_{\s}^2v_dC_1\frac{n}{\lambda_n^d}\,nh^d.
\end{align*}
Hence $T_n/(nh^d)=O_{\P}(1)$, and therefore $\Omega_{nh}^{(1)}=O_{\P}(1)$.

\smallskip
\noindent\textbf{Step 2.} \textit{Local shocks.} Let $V_\eta:=\sup_r\E[\eta_r^2]$ and $N_r:=\sum_i\1[\|\bu_i\|\leq1,\lambda_n\s_i\in R_r]$. Only finitely many $N_r$ are nonzero, and since the $\eta_r$ are pairwise uncorrelated and independent of $\Sn$, we have, on $\mathcal E_n$,
\begin{align*}
    \Omega_{nh}^{(2)}=nh^d\sum_r\E[\eta_r^2]\Big(\sum_iw_{ih}\1[\lambda_n\s_i\in R_r]\Big)^2\leq\frac{4C_W^2V_\eta}{nh^d}\sum_rN_r^2.
\end{align*}
If $\lambda_n\s_i,\lambda_n\s_j\in R_r$, then $\|\lambda_n\s_i-\lambda_n\s_j\|\leq D_R$, and the number of such $r$ is at most $M_R$. Therefore,
\begin{align*}
    \sum_rN_r^2&=\sum_{i,j}\1[\|\bu_i\|\leq1,\|\bu_j\|\leq1]\,\#\{r:\lambda_n\s_i,\lambda_n\s_j\in R_r\}\\
    &\leq M_R\Big(N_h+\sum_{i\neq j}\1[\|\bu_i\|\leq1]\1[\|\s_i-\s_j\|\leq D_R/\lambda_n]\Big),
\end{align*}
whose expectation, by Assumption \ref{as design GRD} (ii), is at most
\begin{align*}
    M_R\{C_{\s}v_dnh^d+n^2C_{\s}v_dh^dC_{\s}v_d(D_R/\lambda_n)^d\}=O(nh^d).
\end{align*}
Hence $\Omega_{nh}^{(2)}=O_{\P}(1)$.

\smallskip
\noindent\textbf{Step 3.} \textit{Global shocks.} Let $T_j$ denote the Taylor polynomial of order $S$ of $\psi_j$ at $\s_0$, and let $M_\psi$ and $\rho_\psi$ be the constant and the envelope in C3. On $\mathcal E_n$, polynomial reproduction (Lemma \ref{lemma weights}(d)) gives $\sum_iL_{ih,k}(\s_0)T_j(\s_i)=T_j(\s_0)=\psi_j(\s_0)$ for $k=1,2$, so
\begin{align*}
    \sum_iw_{ih}\psi_j(\s_i)=\sum_i\big(L_{ih,1}(\s_0)-L_{ih,2}(\s_0)\big)\big(\psi_j(\s_i)-T_j(\s_i)\big).
\end{align*}
Since $\psi_j$ satisfies the bound in \eqref{eq function class GRD} as a single function on $B(\s_0,\varepsilon_0)$ and $h<\varepsilon_0$, we have $|\psi_j(\s_i)-T_j(\s_i)|\leq M_\psi h^S\rho_\psi(h)$ whenever $L_{ih,k}(\s_0)\neq0$, and Lemma \ref{lemma weights}(d) then gives
\begin{align*}
    |\sum_iw_{ih}\psi_j(\s_i)|\leq2C_WM_\psi h^S\rho_\psi(h).
\end{align*}
By the Cauchy--Schwarz inequality and the independence of $(\zeta_1,\ldots,\zeta_J)$ and $\Sn$,
\begin{align*}
    \Omega_{nh}^{(3)}&\leq nh^d\E[X_3^2\mid\Sn]\\
    &\leq nh^d\,J\sum_{j=1}^J\E[\zeta_j^2]\big(2C_WM_\psi h^S\rho_\psi(h)\big)^2\\
    &=C\,c_h^{2S+d}\rho_\psi(h)^2\to0,
\end{align*}
since $nh^dh^{2S}=c_h^{2S+d}$. Hence $\Omega_{nh}^{(3)}=o_{\P}(1)$, and combining Steps 1--3 gives $\Omega_{nh}=O_{\P}(1)$, which is D2. This finishes the proof.

\subsubsection*{Proof of Proposition \ref{prop network}}
Since the weights are $\Sn$-measurable,
\begin{align*}
    \mathrm{Var}\Big(\sum_iw_{ih}e_i\,\Big|\,\Sn\Big)=\mathbf w^\top\Sigma_n\mathbf w\leq\lambda_{\max}(\Sigma_n)\|\mathbf w\|^2,
\end{align*}
where $\mathbf w=(w_{1h},\ldots,w_{nh})^\top$. On $\mathcal E_n$, Lemma \ref{lemma weights}(d) gives $nh^d\|\mathbf w\|^2\leq C_W$, so
\begin{align*}
    \Omega_{nh}\leq C_W\lambda_{\max}(\Sigma_n)=O_{\P}(1).
\end{align*}
Since $\P(\mathcal E_n)\to1$, this shows that D2 holds.

\subsubsection*{Proof of Theorem \ref{th 1 GRD}}
Let $s_n:=\sdind/\sqrt{m_n}$. Recall from \eqref{eq new decomposition GRD} that
\begin{align*}
    S_{1n}=\sum_iw_{ih}e_i,\qquad S_{2n}=B_h=\E[\hat\theta_h\mid\Sn]-\theta(\s_0).
\end{align*}
The proof is divided into four steps.

\smallskip
\noindent\textbf{Step 1.} \textit{Uniform bound on the conditional bias.} On $\mathcal E_n$, for every $f\in\F$, let $T_j$ denote the Taylor polynomial of order $S$ of $\bar m_j$ at $\s_0$. Since $L_{ih,1}(\s_0)\neq0$ only if $\s_i\in A\cap B(\s_0,h)$ and $L_{ih,2}(\s_0)\neq0$ only if $\s_i\in A^c\cap B(\s_0,h)$, and by polynomial reproduction,
\begin{align*}
    B_h=\sum_iL_{ih,1}(\s_0)\big(\bar m_1(\s_i)-T_1(\s_i)\big)-\sum_iL_{ih,2}(\s_0)\big(\bar m_2(\s_i)-T_2(\s_i)\big),
\end{align*}
where we used $\theta(\s_0)=\bar m_1(\s_0)-\bar m_2(\s_0)=T_1(\s_0)-T_2(\s_0)$. By Assumption \ref{as smoothness GRD}, the monotonicity of $\rho_S$ and Lemma \ref{lemma weights}(d),
\begin{align}
\label{eq B bias bound}
    \sup_{f\in\F}|B_h|\leq2C_WM_Sh^S\rho_S(h)\qquad\text{on }\mathcal E_n.
\end{align}

\smallskip
\noindent\textbf{Step 2.} \textit{Negligibility of the normalized displacement.} Fix $\eta>0$. On $\{\sdind>\sigma_0\}$, we have $s_n>\sigma_0/\sqrt{m_n}$, and hence, for every $f\in\F$,
\begin{align*}
    \P\Big(\frac{|S_{1n}+S_{2n}|}{s_n}>\eta,\ s_n>0\Big)&\leq\P(\mathcal E_n^c)+\P(\sdind\leq\sigma_0)\\
    &\quad+\P\Big(|S_{1n}|>\frac{\eta\sigma_0}{2\sqrt{m_n}},\ \mathcal E_n\Big)\\
    &\quad+\1\Big[2C_WM_Sh^S\rho_S(h)>\frac{\eta\sigma_0}{2\sqrt{m_n}}\Big].
\end{align*}
Since $m_n\leq nh^d/l_n+1$ and $nh^dh^{2S}=c_h^{2S+d}$,
\begin{align*}
    \sqrt{m_n}\,h^S\rho_S(h)\leq\big(c_h^{(2S+d)/2}l_n^{-1/2}+h^S\big)\rho_S(h)\to0,
\end{align*}
so the indicator vanishes for all large $n$. By the conditional Chebyshev inequality,
\begin{align*}
    \P\Big(|S_{1n}|>\frac{\eta\sigma_0}{2\sqrt{m_n}}\,\Big|\,\Sn\Big)&\leq\min\Big\{1,\frac{4m_n\mathrm{Var}(S_{1n}\mid\Sn)}{\eta^2\sigma_0^2}\Big\}\\
    &=\min\Big\{1,\frac{4m_n}{nh^d}\frac{\Omega_{nh}}{\eta^2\sigma_0^2}\Big\}.
\end{align*}
Since $m_n/(nh^d)\leq1/l_n+1/(nh^d)\to0$ and $\Omega_{nh}=O_{\P}(1)$ by D2, the right-hand side converges to zero in probability, and so does its expectation, by bounded convergence. Neither $S_{1n}$ nor $\Omega_{nh}$ depends on $f$, and $\P(s_n=0)\leq\P(\sdind\leq\sigma_0)$, so D3 and Lemma \ref{lemma weights}(c) give
\begin{align}
\label{eq displacement uniform}
    \sup_{f\in\F}\P\Big(\frac{|S_{1n}+S_{2n}|}{s_n}>\eta,\ s_n>0\Big)\xrightarrow[n\to\infty]{}0,\qquad \sup_{f\in\F}\P(s_n=0)\xrightarrow[n\to\infty]{}0.
\end{align}

\filbreak
\smallskip
\noindent\textbf{Step 3.} \textit{Uniform coverage.} By \eqref{eq noise GRD}, conditionally on $\Dn$, $\bar G_n\sim N(0,s_n^2)$. On $\{s_n>0\}$, with $d_n:=(S_{1n}+S_{2n})/s_n$, conditional Gaussian integration gives
\begin{align*}
    \P\big(\theta(\s_0)\in\mathbf{CI}_{\mathrm{recover}}^{\mathrm{ind}}(\alpha)\mid\Dn\big)&=\P\big(|s_nd_n-\bar G_n|\leq s_n\cv_{1-\alpha}(1/\sqrt{l_n})\mid\Dn\big)\\
    &=\Phi\big(\cv_{1-\alpha}(1/\sqrt{l_n})-d_n\big)+\Phi\big(\cv_{1-\alpha}(1/\sqrt{l_n})+d_n\big)-1.
\end{align*}
Using $|\Phi(x)-\Phi(y)|\leq\phi(0)|x-y|$ and $2\Phi(z_{1-\alpha/2})-1=1-\alpha$, we obtain
\begin{align*}
    &\big|\Phi\big(\cv_{1-\alpha}(1/\sqrt{l_n})-d_n\big)+\Phi\big(\cv_{1-\alpha}(1/\sqrt{l_n})+d_n\big)-1-(1-\alpha)\big|\\
    &\qquad\leq2\phi(0)\big(|\cv_{1-\alpha}(1/\sqrt{l_n})-z_{1-\alpha/2}|+\eta\big)+\1[|d_n|>\eta].
\end{align*}
Taking expectations and using \eqref{eq displacement uniform}, we obtain
\begin{align*}
    &\sup_{f\in\F}\big|\P\big(\theta(\s_0)\in\mathbf{CI}_{\mathrm{recover}}^{\mathrm{ind}}(\alpha)\big)-(1-\alpha)\big|\\
    &\qquad\leq2\phi(0)\big(|\cv_{1-\alpha}(1/\sqrt{l_n})-z_{1-\alpha/2}|+\eta\big)\\
    &\qquad\quad+\sup_{f\in\F}\P(|d_n|>\eta,s_n>0)+\sup_{f\in\F}\P(s_n=0).
\end{align*}
Since $\cv_{1-\alpha}(1/\sqrt{l_n})\to\cv_{1-\alpha}(0)=z_{1-\alpha/2}$ by Lemma \ref{lemma folded}(a), letting first $n\to\infty$ and then $\eta\downarrow0$ establishes uniformly exact coverage.

\smallskip
\noindent\textbf{Step 4.} \textit{Leading constant.} The two intervals \eqref{eq CI feasible GRD} and \eqref{eq CI recover GRD} use the same studentizer $\sdind$, so the ratio of their leading constants is $\cv_{1-\alpha}(1/\sqrt{l_n})/z_{1-\alpha/2}\to1$. This finishes the proof.

\subsubsection*{Proof of Theorem \ref{prop DA GRD}}
By \eqref{eq noise DA GRD}, conditionally on $\Dn$, $\overline G_n^{\mathrm{DA}}\sim N(0,(\sdDA)^2/\mnDA)$, and with
\begin{align*}
    \delta:=\frac{\sqrt{\mnDA}\,(\hat\theta_h-\theta(\s_0))}{\sdDA}=\Big(\frac{\mnDA}{nh^d}\Big)^{1/2}\frac{A_n}{\sdDA},
\end{align*}
the conditional coverage probability equals
\begin{align*}
    \Phi\big(\cv_{1-\alpha}(1/\sqrt{\lnDA})-\delta\big)+\Phi\big(\cv_{1-\alpha}(1/\sqrt{\lnDA})+\delta\big)-1.
\end{align*}
By Taylor's theorem and $C_\Phi:=\sup_x|\Phi^{(4)}(x)|/12<\infty$, uniformly in $x,y\in\R$,
\begin{align}
\label{eq Phi expansion}
    \Phi(x+y)+\Phi(x-y)-1=2\Phi(x)-1-x\phi(x)y^2+E(x,y),\qquad|E(x,y)|\leq C_\Phi y^4.
\end{align}
By Lemma \ref{lemma folded}(a) with $t=1/\sqrt{\lnDA}$,
\begin{align*}
    2\Phi\big(\cv_{1-\alpha}(1/\sqrt{\lnDA})\big)-1&=1-\alpha+\frac{z_{1-\alpha/2}\phi(z_{1-\alpha/2})}{\lnDA}+O\big((\lnDA)^{-2}\big),\\
    \cv_{1-\alpha}(1/\sqrt{\lnDA})\,\phi\big(\cv_{1-\alpha}(1/\sqrt{\lnDA})\big)&=z_{1-\alpha/2}\phi(z_{1-\alpha/2})+O\big((\lnDA)^{-1}\big).
\end{align*}
Hence
\begin{align*}
    \P\big(\theta(\s_0)\in\mathbf{CI}_{\mathrm{recover}}^{\mathrm{DA}}(\alpha)\mid\Dn\big)-(1-\alpha)=z_{1-\alpha/2}\phi(z_{1-\alpha/2})\Big[\frac{1}{\lnDA}-\frac{\mnDA}{nh^d}\frac{A_n^2}{(\sdDA)^2}\Big]+E_n',
\end{align*}
where
\begin{align*}
    |E_n'|\leq C\Big\{\frac{1}{(\lnDA)^2}+\frac{\mnDA}{nh^d\,\lnDA}\frac{A_n^2}{(\sdDA)^2}+\frac{(\mnDA)^2}{(nh^d)^2}\frac{A_n^4}{(\sdDA)^4}\Big\}
\end{align*}
for a constant $C$ depending only on $\alpha$. By the Cauchy--Schwarz inequality and the fourth-moment condition,
\begin{align*}
    \sup_n\sup_f\E(A_n/\sdDA)^2\leq\{\sup_n\sup_f\E(A_n/\sdDA)^4\}^{1/2}<\infty.
\end{align*}
Taking expectations of the conditional expansion and bounding $\E|E_n'|$ gives
\begin{align*}
    \P\big(\theta(\s_0)\in\mathbf{CI}_{\mathrm{recover}}^{\mathrm{DA}}(\alpha)\big)&=(1-\alpha)+\frac{z_{1-\alpha/2}\phi(z_{1-\alpha/2})}{\lnDA}\Big[1-\frac{\mnDA\lnDA}{nh^d}\E\big(A_n/\sdDA\big)^2\Big]\\
    &\quad+O\Big(\frac{1}{(\lnDA)^2}+\frac{\mnDA}{nh^d\,\lnDA}+\frac{(\mnDA)^2}{(nh^d)^2}\Big).
\end{align*}
This is the claimed decomposition, where the constant in $O(\cdot)$ depends only on $\alpha$ and the fourth-moment bound.

\subsubsection*{Proof of Corollary \ref{corollary DA GRD}}
Apply Theorem \ref{prop DA GRD} to both studentizers with $\lnDA=l_n$ and $\mnDA=m_n$. Subtracting the two expansions gives
\begin{align*}
    &\P\big(\theta(\s_0)\in\mathbf{CI}_{\mathrm{recover}}^{\mathrm{DA}}(\alpha)\big)-\P\big(\theta(\s_0)\in\mathbf{CI}_{\mathrm{recover}}^{\mathrm{ind}}(\alpha)\big)\\
    &\qquad=z_{1-\alpha/2}\phi(z_{1-\alpha/2})\frac{m_n}{nh^d}\Big[\E\big(A_n/\sdind\big)^2-\E\big(A_n/\sdDA\big)^2\Big]\\
    &\qquad\quad+O\Big(\frac{1}{l_n^2}+\frac{m_n}{nh^d\,l_n}+\frac{m_n^2}{(nh^d)^2}\Big).
\end{align*}
Since $m_n/(nh^d)\geq1/l_n$, the remainder is $o(m_n/(nh^d))$, because
\begin{align*}
    \frac{l_n^{-2}}{m_n/(nh^d)}\leq\frac{1}{l_n},\qquad\frac{m_n/(nh^d\,l_n)}{m_n/(nh^d)}=\frac{1}{l_n},\qquad\frac{\{m_n/(nh^d)\}^2}{m_n/(nh^d)}=\frac{m_n}{nh^d}\to0.
\end{align*}
By \eqref{eq M2 GRD}, the bracket converges to $M_2(\sdind)-M_2(\sdDA)>0$, so there is $n_0$ such that, for all $n\geq n_0$, the difference exceeds
\begin{align*}
    \frac{z_{1-\alpha/2}\phi(z_{1-\alpha/2})\,m_n}{2nh^d}\big\{M_2(\sdind)-M_2(\sdDA)\big\}.
\end{align*}
This finishes the proof, and no consistency of either studentizer is used.

\subsubsection*{Proof of Theorem \ref{th inevitability}}
Generate the injected noise as $G_{in}^{\mathrm{DA}}=\sdDA Z_i$, where $Z_1,Z_2,\ldots$ are independent $N(0,1)$ variables, independent of $(\Sn,\{g_i\},\zeta)$, and let $V:=(Z_i)_{i\geq1}$. Write $\bar Z_n:=(\mnDA)^{-1}\sum_{i=1}^{\mnDA}Z_i$ and $r_n:=\sdDA\cv_{1-\alpha}(1/\sqrt{\lnDA})(\mnDA)^{-1/2}$, so that $\overline G_n^{\mathrm{DA}}=\sdDA\bar Z_n$ and $r_n$ is the radius of $\mathbf{CI}_{\mathrm{recover}}^{\mathrm{DA}}(\alpha)$.

\smallskip
\noindent\textbf{Step 1.} \textit{The recovered interval belongs to the class of Theorem~\ref{th standard rate}.} Let
\begin{align*}
    L_n(\alpha):=B_h-\sdDA\bar Z_n-r_n,\qquad U_n(\alpha):=B_h-\sdDA\bar Z_n+r_n.
\end{align*}
Then $\mathbf{CI}_{\mathrm{recover}}^{\mathrm{DA}}(\alpha)=[\hat\theta_h-B_h+L_n(\alpha),\,\hat\theta_h-B_h+U_n(\alpha)]=J_n(\alpha)$. For fixed $f$, $B_h$ is a function of $\Sn$, and it does not depend on $c$ by Step 1 of the proof of Theorem~\ref{th standard rate}. Hence $L_n(\alpha)$ and $U_n(\alpha)$ are measurable functions of $\Sn$, the residuals $\hat e_i$ for $\s_i\in B(\s_0,h)$ and $V$, using the same rule for all $c\geq0$, and $V$ is independent of $(\Sn,\{g_i\},\zeta)$.

\smallskip
\noindent\textbf{Step 2.} \textit{Length.} By Lemma~\ref{lemma folded}(a), $\cv_{1-\alpha}$ is continuous on $[0,\infty)$, so $C_\alpha:=\max_{t\in[0,1]}\cv_{1-\alpha}(t)<\infty$. Since $\mnDA\geq nh^d/\lnDA$ and $1/\sqrt{\lnDA}\in(0,1]$,
\begin{align*}
    (nh^d)^{1/2}\{U_n(\alpha)-L_n(\alpha)\}=2\sdDA\cv_{1-\alpha}\big(1/\sqrt{\lnDA}\big)\Big(\frac{nh^d}{\mnDA}\Big)^{1/2}\leq2C_\alpha(\lnDA)^{1/2}\sdDA.
\end{align*}

\smallskip
\noindent\textbf{Step 3.} \textit{Part (i).} If $\lnDA$ is bounded, Step 2 and the boundedness of $\sdDA$ in probability under $\P_{f,0}$ show that $(nh^d)^{1/2}\{U_n(\alpha)-L_n(\alpha)\}$ is bounded in probability under $\P_{f,0}$, and the second part of Theorem~\ref{th standard rate} gives (i).

\smallskip
\noindent\textbf{Step 4.} \textit{Part (ii).} Suppose that $\lnDA$ does not tend to infinity. Then there exist $\bar L<\infty$ and a subsequence $(n_k)$ such that $l_{n_k}^{\mathrm{DA}}\leq\bar L$ for all $k$. Since $\sdDA$ is bounded in probability under $\P_{f,0}$, there exists $C_0>0$ such that
\begin{align*}
    \limsup_{n\to\infty}\P_{f,0}\big(2C_\alpha\bar L^{1/2}\sdDA>C_0\big)<(1-\alpha)/2.
\end{align*}
Since $\zeta$ has a continuous distribution function, there exists $c>0$ such that $\sup_{x\in\R}\P(x\leq\zeta\leq x+C_0/c)<(1-\alpha)/2$. By Step 2, \eqref{eq A standard rate} at $n=n_k$ and Lemma~\ref{lemma weights}(c),
\begin{align*}
    \liminf_{n\to\infty}\P_{f,c}\big(\theta(\s_0)\in\mathbf{CI}_{\mathrm{recover}}^{\mathrm{DA}}(\alpha)\big)&\leq\limsup_{k\to\infty}\P_{f,c}\big(\theta(\s_0)\in\mathbf{CI}_{\mathrm{recover}}^{\mathrm{DA}}(\alpha)\big)\Big|_{n=n_k}\\
    &\leq\limsup_{n\to\infty}\P_{f,0}\big(2C_\alpha\bar L^{1/2}\sdDA>C_0\big)+\sup_{x\in\R}\P(x\leq\zeta\leq x+C_0/c)\\
    &<1-\alpha.
\end{align*}
This contradicts the assumption in (ii) at this $c$, and hence $\lnDA\to\infty$.

\smallskip
\noindent\textbf{Step 5.} \textit{The studentizer $\sdind$.} The weights $w_{ih}$ vanish outside $B(\s_0,h)$, so $\sdind$ is a function of $\Sn$ and the residuals in the window, using the same rule for all $c\geq0$. By \eqref{eq A sdind} with $c=0$ and Lemma~\ref{lemma weights}(c)--(d), $\sdind^2\leq\sigma^2C_W+o_{\P}(1)$ under $\P_{f,0}$, so $\sdind$ is bounded in probability under $\P_{f,0}$. This finishes the proof.

\subsubsection*{Proof of Theorem \ref{th ln selection}}
Let $\Lambda$ be the function of Lemma \ref{lemma worst} and $\psi$ the function defined at the beginning of Section \ref{app A}. The constraint in \eqref{eq ln problem} states that $\Lambda(l,1)\geq1-\alpha-\gamma$, and the right-hand side in (ii) equals $\Lambda(l^*,M_2(\sdDA))$ when $M_2(\sdDA)>0$. When $M_2(\sdDA)=0$, the only admissible $X$ is zero, and the right-hand side equals $\psi_{\cv_{1-\alpha}(1/\sqrt{l^*})}(0)$.

\smallskip
\noindent\textit{(i)} By Lemma \ref{lemma worst}(b) and (c) with $M=1$, $l\mapsto\Lambda(l,1)$ is continuous and non-decreasing on $[1,\infty)$ and tends to $1-\alpha>1-\alpha-\gamma$. Hence the set of $l\in[1,\infty)$ that satisfy the constraint is a closed half-line. By \eqref{eq dcv}, for $l\geq1$,
\begin{align*}
    \frac{d}{dl}\Big\{\cv_{1-\alpha}(1/\sqrt l)\sqrt l\Big\}&=\frac{\cv_{1-\alpha}(1/\sqrt l)}{2\sqrt l}-\frac{1}{2l}\tanh\Big(\frac{\cv_{1-\alpha}(1/\sqrt l)}{\sqrt l}\Big)\\
    &>\frac{\cv_{1-\alpha}(1/\sqrt l)}{2\sqrt l}\Big(1-\frac1l\Big)\geq0,
\end{align*}
because $\tanh a<a$ for $a>0$. The objective is therefore strictly increasing, and the unique solution $l^*$ is the left end point of the half-line.

\smallskip
\noindent\textit{(ii)} Write $m=\lfloor nh^d/l^*\rfloor+1$. As in Step 3 of the proof of Theorem \ref{th 1 GRD}, conditionally on $\Dn$, the coverage probability equals $\psi_{\cv_{1-\alpha}(1/\sqrt{l^*})}(\{m/(nh^d)\}^{1/2}A_n/\sdDA)$, and its expectation is
\begin{align*}
    \P(|X+Z|\leq\cv_{1-\alpha}(1/\sqrt{l^*})),\qquad X=\{m/(nh^d)\}^{1/2}A_n/\sdDA,
\end{align*}
where $Z\sim N(0,1)$ is independent of $X$. Let
\begin{align*}
    M_n:=\frac{l^*m}{nh^d}\,\E\big(A_n/\sdDA\big)^2,
\end{align*}
so that $\E X^2=M_n/l^*$. Since $nh^d\to\infty$, we have $l^*m/(nh^d)\to1$, and \eqref{eq M2 GRD} gives $M_n\to M_2(\sdDA)$. If $M_2(\sdDA)>0$, then $M_n>0$ for large $n$, the coverage probability is at least $\Lambda(l^*,M_n)$ by the definition of $\Lambda$, and Lemma \ref{lemma worst}(b) gives
\begin{align*}
    \Lambda(l^*,M_n)\to\Lambda(l^*,M_2(\sdDA)).
\end{align*}
If $M_2(\sdDA)=0$, the bound $|\partial_v\psi_c(v)|\leq\phi(0)$ shows that the coverage probability is at least
\begin{align*}
    \psi_{\cv_{1-\alpha}(1/\sqrt{l^*})}(0)-\phi(0)(M_n/l^*)^{1/2}\longrightarrow \psi_{\cv_{1-\alpha}(1/\sqrt{l^*})}(0).
\end{align*}
This proves (ii).

\smallskip
\noindent\textit{(iii)} On $(0,\infty)$, the infimum in (ii) equals $\Lambda(l^*,\cdot)$ evaluated at $M_2(\sdDA)$, which is non-increasing by Lemma \ref{lemma worst}(b). At $M_2(\sdDA)=0$, it equals $\psi_{\cv_{1-\alpha}(1/\sqrt{l^*})}(0)$, which is at least $\Lambda(l^*,M)$ for every $M>0$ because $v\mapsto\psi_{\cv_{1-\alpha}(1/\sqrt{l^*})}(v)$ is maximal at $v=0$. Hence the infimum is non-increasing on $[0,\infty)$.

If $M_2(\sdDA)\leq1$, it is therefore at least
\begin{align*}
    \Lambda(l^*,1)\geq 1-\alpha-\gamma
\end{align*}
because $l^*$ satisfies the constraint, and (ii) gives the claim. This finishes the proof.

\newpage
\section{Proof of Results in Section \ref{sec 4}}
\label{app C}
\setcounter{equation}{0}
\renewcommand\theequation{SA-4.\arabic{equation}}
\renewcommand\theHequation{SA-4.\arabic{equation}}

\subsubsection*{Proof of Theorem \ref{th small noise}}
Fix $\alpha\in(0,1/2)$, $n\geq1$, $f\in\F$ and $\kappa\in(0,1]$. Throughout, $\hat\theta_h$ and $\sdDA$ are functions of $\Dn$, whereas $\theta(\s_0)$, $\lnDA$ and $\mnDA$ are deterministic. We work on the event $\{\sdDA>0\}$ of probability one, on which $\snDA>0$ and $d_n(f)$ is well defined.

\smallskip
\noindent\textbf{Step 1.} \textit{Properties of $\cv_{1-\alpha}$.} By Lemma \ref{lemma folded}(b), $\cv_{1-\alpha}$ is continuous and strictly increasing on $[0,\infty)$, maps it onto $[z_{1-\alpha/2},\infty)$, and satisfies
\begin{align*}
    t<\cv_{1-\alpha}(t)\leq t+z_{1-\alpha/2}.
\end{align*}
Hence $\cv^{-1}_{1-\alpha}$ is well defined and strictly increasing on $[z_{1-\alpha/2},\infty)$, with $\cv^{-1}_{1-\alpha}(z_{1-\alpha/2})=0$, and, since $1/\sqrt{\lnDA}>0$,
\begin{align}
\label{eq C cv}
    \cv_{1-\alpha}\big(1/\sqrt{\lnDA}\big)>\cv_{1-\alpha}(0)=z_{1-\alpha/2}>0.
\end{align}

\smallskip
\noindent\textbf{Step 2.} \textit{An auxiliary function.} For $x\in\R$ and $\kappa\in(0,1]$, let
\begin{align}
\label{eq C g}
    g_\kappa(x):=\Phi\Big(\frac{\cv_{1-\alpha}(1/\sqrt{\lnDA})-x}{\sqrt\kappa}\Big)+\Phi\Big(\frac{\cv_{1-\alpha}(1/\sqrt{\lnDA})+x}{\sqrt\kappa}\Big)-1.
\end{align}
\smallskip
\noindent\textit{(a) Shape in $x$.} The function $g_\kappa$ is even, and for $x>0$ its derivative is
\begin{align*}
    \frac{1}{\sqrt\kappa}\Big\{\phi\Big(\frac{\cv_{1-\alpha}(1/\sqrt{\lnDA})+x}{\sqrt\kappa}\Big)-\phi\Big(\frac{\cv_{1-\alpha}(1/\sqrt{\lnDA})-x}{\sqrt\kappa}\Big)\Big\}<0,
\end{align*}
because $|\cv_{1-\alpha}(1/\sqrt{\lnDA})-x|<\cv_{1-\alpha}(1/\sqrt{\lnDA})+x$ and $\phi$ is even and strictly decreasing on $[0,\infty)$. Hence $g_\kappa$ depends on $x$ only through $|x|$, is strictly decreasing in $|x|$ and satisfies $|g_\kappa'|\leq\phi(0)/\sqrt\kappa$.

\smallskip
\noindent\textit{(b) Monotonicity in $\kappa$.} For fixed $x$, the derivative of $g_\kappa(x)$ with respect to $\kappa\in(0,1]$ is
\begin{align}
\label{eq C dkappa}
    &-\frac{1}{2\kappa^{3/2}}\Big\{\big[\cv_{1-\alpha}(1/\sqrt{\lnDA})-x\big]\,\phi\Big(\frac{\cv_{1-\alpha}(1/\sqrt{\lnDA})-x}{\sqrt\kappa}\Big)\notag\\
    &\qquad+\big[\cv_{1-\alpha}(1/\sqrt{\lnDA})+x\big]\,\phi\Big(\frac{\cv_{1-\alpha}(1/\sqrt{\lnDA})+x}{\sqrt\kappa}\Big)\Big\}.
\end{align}
If $|x|<\cv_{1-\alpha}(1/\sqrt{\lnDA})$, both terms in the braces are positive, so $g_\kappa(x)$ increases strictly as $\kappa$ decreases in $(0,1]$.

\smallskip
\noindent\textit{(c) The level-$(1-\alpha)$ point.} Let
\begin{align*}
    \tau_\kappa:=\sqrt\kappa\,\cv^{-1}_{1-\alpha}\Big(\cv_{1-\alpha}(1/\sqrt{\lnDA})/\sqrt\kappa\Big),
\end{align*}
which is well defined and positive by Step 1, since $\cv_{1-\alpha}(1/\sqrt{\lnDA})/\sqrt\kappa\geq\cv_{1-\alpha}(1/\sqrt{\lnDA})>z_{1-\alpha/2}$.

Evaluating the identity $\Phi(\cv_{1-\alpha}(t)-t)+\Phi(\cv_{1-\alpha}(t)+t)=2-\alpha$ at $t=\tau_\kappa/\sqrt\kappa$, for which $\cv_{1-\alpha}(t)=\cv_{1-\alpha}(1/\sqrt{\lnDA})/\sqrt\kappa$, gives $g_\kappa(\tau_\kappa)=1-\alpha$, and by (a),
\begin{align*}
    g_\kappa(x)\geq1-\alpha\qquad\Longleftrightarrow\qquad |x|\leq\tau_\kappa.
\end{align*}

\smallskip
\noindent\textbf{Step 3.} \textit{Conditional law of the center.} By \eqref{eq noise small GRD}, $\bar G^{(\kappa)}_n\mid\Dn\sim N(0,\kappa(\sdDA)^2/\mnDA)=N(0,\kappa(\snDA)^2)$, and hence
\begin{align}
\label{eq C cond}
    \begin{aligned}
        \hat\theta_h-\bar G^{(\kappa)}_n\mid\Dn&\sim N\big(\hat\theta_h,\kappa(\snDA)^2\big),\\
        \hat\theta_h-\bar G^{(\kappa)}_n-\theta(\s_0)\mid\Dn&\sim N\big(\snDA d_n(f),\kappa(\snDA)^2\big).
    \end{aligned}
\end{align}
Since
\begin{align*}
    \theta(\s_0)\in\mathbf{CI}_{\mathrm{small}}^{\mathrm{DA}}(\alpha,\kappa)\qquad\Longleftrightarrow\qquad |\hat\theta_h-\bar G^{(\kappa)}_n-\theta(\s_0)|\leq\rnDA=\snDA\cv_{1-\alpha}(1/\sqrt{\lnDA}),
\end{align*}
standardizing by $\sqrt\kappa\,\snDA$ yields
\begin{align}
\label{eq C coverage}
    \P\big(\theta(\s_0)\in\mathbf{CI}_{\mathrm{small}}^{\mathrm{DA}}(\alpha,\kappa)\mid\Dn\big)=g_\kappa\big(d_n(f)\big).
\end{align}

\smallskip
\noindent\textbf{Proof of (i).} The conditional mean and variance in \eqref{eq C cond} are those in \eqref{eq:small-stability GRD}, since $\kappa(\snDA)^2=\kappa(\sdDA)^2/\mnDA$.

\smallskip
\noindent\textbf{Proof of (ii).} By the tower property and \eqref{eq C coverage}, the coverage probability equals $\E[g_\kappa(d_n(f))]$. By Step 2(c), the integrand is at least $1-\alpha$ on $\{|d_n(f)|\leq\tau_\kappa\}$ and non-negative elsewhere, which gives \eqref{eq:small-protection GRD}.

\smallskip
\noindent\textbf{Proof of (iii).} For $\kappa=1$, we have $\tau_1=\cv^{-1}_{1-\alpha}(\cv_{1-\alpha}(1/\sqrt{\lnDA}))=1/\sqrt{\lnDA}$. Applying $t<\cv_{1-\alpha}(t)\leq t+z_{1-\alpha/2}$ at $t=\tau_\kappa/\sqrt\kappa$ gives
\begin{align*}
    \frac{\tau_\kappa}{\sqrt\kappa}&<\frac{\cv_{1-\alpha}(1/\sqrt{\lnDA})}{\sqrt\kappa}\leq\frac{\tau_\kappa}{\sqrt\kappa}+z_{1-\alpha/2},\\
    \cv_{1-\alpha}(1/\sqrt{\lnDA})-z_{1-\alpha/2}\sqrt\kappa&\leq\tau_\kappa<\cv_{1-\alpha}(1/\sqrt{\lnDA}).
\end{align*}
For strict increase, let $0<\kappa'<\kappa\leq1$ and $x:=\tau_\kappa\in(0,\cv_{1-\alpha}(1/\sqrt{\lnDA}))$. By Step 2(c), $g_\kappa(x)=1-\alpha$, and since $|x|<\cv_{1-\alpha}(1/\sqrt{\lnDA})$, Step 2(b) gives
\begin{align*}
    g_{\kappa'}(x)>g_\kappa(x)=1-\alpha,
\end{align*}
and Step 2(c) applied with $\kappa'$ shows that this holds if and only if $x<\tau_{\kappa'}$, so $\tau_\kappa<\tau_{\kappa'}$. Consequently, the event $\{|d_n(f)|\leq\tau_\kappa\}$ is contained in $\{|d_n(f)|\leq\tau_{\kappa'}\}$, so the lower bound in \eqref{eq:small-protection GRD} is non-decreasing as $\kappa$ decreases.

\smallskip
\noindent\textbf{Proof of (iv).} Both intervals have radius $\rnDA=\snDA\cv_{1-\alpha}(1/\sqrt{\lnDA})>0$ on $\{\sdDA>0\}$, which does not involve $\kappa$. This finishes the proof.

\filbreak
\subsubsection*{Proof of Theorem \ref{th small ln}}
Let $g_\kappa$ be as in \eqref{eq C g} with $\lnDA=l^*$. For $\kappa\in(0,1]$ and $M\geq0$, let
\begin{align*}
    \Lambda_\kappa(M):=\inf_X\P\big(|X+\sqrt\kappa Z|\leq\cv_{1-\alpha}(1/\sqrt{l^*})\big)=\inf_X\E\,g_\kappa(X),
\end{align*}
where the infimum is over all random variables $X$ that are independent of $Z\sim N(0,1)$ and satisfy $\E X^2=M/l^*$. For $\kappa=1$, $\Lambda_1(M)=\Lambda(l^*,M)$ for $M>0$, with $\Lambda$ as in Lemma \ref{lemma worst}. We first establish three properties of $\Lambda_\kappa$.

\smallskip
\noindent\textit{(F1) Monotonicity in $M$.} Let $0<M<M'$, and let $X$ satisfy $\E X^2=M/l^*$. Then $X':=(M'/M)^{1/2}X$ satisfies $\E(X')^2=M'/l^*$ and $|X'|\geq|X|$, so Step 2(a) of the proof of Theorem \ref{th small noise} gives
\begin{align*}
    \E g_\kappa(X')\leq\E g_\kappa(X).
\end{align*}
Hence $\Lambda_\kappa(M')\leq\Lambda_\kappa(M)$. For $M=0$, the only admissible $X$ is zero, and $\Lambda_\kappa(0)=g_\kappa(0)\geq\Lambda_\kappa(M')$, so $\Lambda_\kappa$ is non-increasing on $[0,\infty)$.

\smallskip
\noindent\textit{(F2) Continuity in $M$.} Let $0\leq M<M'$, and let $X$ satisfy $\E X^2=M'/l^*$. Then $X':=(M/M')^{1/2}X$ satisfies $\E(X')^2=M/l^*$ and $\E|X-X'|\leq(M'/l^*)^{1/2}-(M/l^*)^{1/2}$. Since $|g_\kappa'|\leq\phi(0)/\sqrt\kappa$,
\begin{align*}
    \Lambda_\kappa(M)\leq\E g_\kappa(X')\leq\E g_\kappa(X)+\phi(0)\kappa^{-1/2}\big\{(M'/l^*)^{1/2}-(M/l^*)^{1/2}\big\}.
\end{align*}
Taking the infimum over $X$ and using (F1) gives, for all $M,M'\geq0$,
\begin{align*}
    \big|\Lambda_\kappa(M)-\Lambda_\kappa(M')\big|\leq\phi(0)\kappa^{-1/2}\big|(M/l^*)^{1/2}-(M'/l^*)^{1/2}\big|.
\end{align*}

\smallskip
\noindent\textit{(F3) Continuity in $\kappa$.} For fixed $x$, the derivative of $g_\kappa(x)$ with respect to $\sqrt\kappa$ is bounded in absolute value by $2\sup_{u\in\R}|u\phi(u)|/\sqrt\kappa=2(2\pi e)^{-1/2}/\sqrt\kappa$, uniformly in $x$. Hence, for $\kappa,\kappa'\in(0,1]$ and every $M\geq0$,
\begin{align*}
    \big|\Lambda_\kappa(M)-\Lambda_{\kappa'}(M)\big|\leq2(2\pi e)^{-1/2}\frac{|\sqrt\kappa-\sqrt{\kappa'}|}{\min\{\sqrt\kappa,\sqrt{\kappa'}\}}.
\end{align*}

\smallskip
\noindent\textit{(i)} Fix $\kappa\in(0,1]$ and write $m=\lfloor nh^d/l^*\rfloor+1$. By \eqref{eq C coverage} and \eqref{eq:scales GRD}, conditionally on $\Dn$, the coverage probability equals $g_\kappa(X_n)$ with $X_n:=\{m/(nh^d)\}^{1/2}A_n/\sdDA$. Since the standardized injected noise is $N(0,1)$ and independent of $\Dn$, the coverage probability equals
\begin{align*}
    \P(|X_n+\sqrt\kappa Z|\leq\cv_{1-\alpha}(1/\sqrt{l^*})),\qquad Z\sim N(0,1),
\end{align*}
with $Z$ independent of $X_n$. Let
\begin{align*}
    M_n:=\{l^*m/(nh^d)\}\E(A_n/\sdDA)^2,\qquad \E X_n^2=M_n/l^*.
\end{align*}
Since $nh^d\to\infty$, we have $l^*m/(nh^d)\to1$, and \eqref{eq M2 GRD} gives $M_n\to M_2(\sdDA)$. By the definition of $\Lambda_\kappa$ and (F2), the coverage probability is bounded below by
\begin{align*}
    \Lambda_\kappa(M_n)\longrightarrow \Lambda_\kappa(M_2(\sdDA)).
\end{align*}
This proves the lower bound, and (F1) gives the monotonicity in $M_2(\sdDA)$.

\smallskip
\noindent\textit{(ii)} Let $\mathcal K$ be the set of $\kappa\in(0,1]$ such that
\begin{align*}
    \Lambda_{\kappa'}(1)\geq1-\alpha-\gamma\qquad\text{for every }\kappa'\in[\kappa,1],
\end{align*}
so that $\kappa_0=\inf\mathcal K$. Since $l^*$ satisfies the constraint of \eqref{eq ln problem}, we have $\Lambda_1(1)=\Lambda(l^*,1)\geq1-\alpha-\gamma$, so $1\in\mathcal K$. Moreover, if $\kappa\in\mathcal K$ and $\kappa<\tilde\kappa\leq1$, then $\tilde\kappa\in\mathcal K$, and hence every $\kappa\in(\kappa_0,1]$ belongs to $\mathcal K$.

If $\kappa_0=1$, then $\kappa_0\in\mathcal K$ as shown above. If $\kappa_0\in(0,1)$, then $\Lambda_{\kappa'}(1)\geq1-\alpha-\gamma$ for every $\kappa'\in(\kappa_0,1]$, and (F3) gives the same inequality at $\kappa'=\kappa_0$, so $\kappa_0\in\mathcal K$. Thus every $\kappa\in(0,1]$ with $\kappa\geq\kappa_0$ satisfies $\Lambda_\kappa(1)\geq1-\alpha-\gamma$, which is \eqref{eq ln constraint kappa}.

If, in addition, $M_2(\sdDA)\leq1$, then (i) and (F1) give a limit inferior of the coverage probability of at least
\begin{align*}
    \Lambda_\kappa(M_2(\sdDA))\geq\Lambda_\kappa(1)\geq1-\alpha-\gamma.
\end{align*}

\smallskip
\noindent\textit{(iii)} Let $\kappa_0>0$. Since $l^*$ is deterministic and $\alpha\in(0,1/2)$, Theorem \ref{th small noise} applies to every $\kappa\in[\kappa_0,1]$. By Theorem \ref{th small noise}(i), the conditional variance $\kappa(\sdDA)^2/\mnDA$ is smallest at $\kappa=\kappa_0$, and by Theorem \ref{th small noise}(iii), the tolerance increases strictly and the lower bound in \eqref{eq:small-protection GRD} does not decrease as $\kappa$ decreases, so both are largest at $\kappa=\kappa_0$. Since $\kappa_0$ also keeps the guarantee by (ii), this finishes the proof.

\section{Technical Lemmas}
\label{app lemma GRD}
\setcounter{equation}{0}
\renewcommand\theequation{SA-5.\arabic{equation}}
\renewcommand\theHequation{SA-5.\arabic{equation}}
\renewcommand\thelemma{SA-5.\arabic{lemma}}
\setcounter{lemma}{0}

\begin{lemma}
\label{lemma poly}
Let $r_0>0$ and $c_0\in(0,\Leb(B(\mathbf 0,r_0))]$. Then
\begin{align*}
    c_{\mathrm{poly}}:=\inf\Big\{\lambda_{\min}\Big(\int_E\r_S(\bu)\r_S(\bu)^\top d\bu\Big):\ E\subset B(\mathbf 0,r_0)\ \text{measurable},\ \Leb(E)\geq c_0\Big\}>0.
\end{align*}
\end{lemma}

\subsubsection*{Proof of Lemma \ref{lemma poly}}
Let $\mathbb S:=\{\mathbf a\in\R^{N_S}:\|\mathbf a\|=1\}$ and $p_{\mathbf a}(\bu):=\mathbf a^\top\r_S(\bu)$. Since the monomials are linearly independent, $p_{\mathbf a}$ is a nonzero polynomial for every $\mathbf a\in\mathbb S$, so its zero set has Lebesgue measure zero. Let
\begin{align*}
    g_\delta(\mathbf a):=\Leb\{\bu\in B(\mathbf 0,r_0):|p_{\mathbf a}(\bu)|\leq\delta\}.
\end{align*}
By continuity of the measure from above, $g_\delta(\mathbf a)\downarrow0$ as $\delta\downarrow0$ for every $\mathbf a$.

Let $R_0:=\sup_{\|\bu\|\leq r_0}\|\r_S(\bu)\|<\infty$. For each $\mathbf b\in\mathbb S$, choose $\delta_{\mathbf b}>0$ with $g_{2\delta_{\mathbf b}}(\mathbf b)<c_0/2$, and let $U_{\mathbf b}:=\{\mathbf a\in\mathbb S:\|\mathbf a-\mathbf b\|<\delta_{\mathbf b}/R_0\}$.

By compactness, $\mathbb S\subset U_{\mathbf b_1}\cup\cdots\cup U_{\mathbf b_M}$ for finitely many $\mathbf b_k$, and we set $\delta:=\min_k\delta_{\mathbf b_k}>0$. If $\mathbf a\in U_{\mathbf b_k}$, then $|p_{\mathbf a}-p_{\mathbf b_k}|<\delta_{\mathbf b_k}$ on $B(\mathbf 0,r_0)$, so
\begin{align*}
    \{|p_{\mathbf a}|\leq\delta\}\subset\{|p_{\mathbf b_k}|\leq2\delta_{\mathbf b_k}\},\qquad g_\delta(\mathbf a)<c_0/2.
\end{align*}
Hence $\sup_{\mathbf a\in\mathbb S}g_\delta(\mathbf a)\leq c_0/2$, and for every admissible $E$ and $\mathbf a\in\mathbb S$,
\begin{align*}
    \mathbf a^\top\Big(\int_E\r_S\r_S^\top d\bu\Big)\mathbf a&=\int_Ep_{\mathbf a}^2\,d\bu\\
    &\geq\delta^2\Leb\big(E\cap\{|p_{\mathbf a}|>\delta\}\big)\\
    &\geq\delta^2\big(c_0-c_0/2\big)=\frac{\delta^2c_0}{2}.
\end{align*}
It follows that $c_{\mathrm{poly}}\geq\delta^2c_0/2>0$, which proves the lemma.

\begin{lemma}[Weights]
\label{lemma weights}
Suppose Assumptions \ref{as design GRD} (i) and \ref{as geometry GRD} hold, $h\to0$ and $nh^d\to\infty$. For $j=1,2$, let
\begin{align*}
    \Gamma_{j,h}:=\int K(\bu)\1[\s_0+h\bu\in A_j]\,\r_S(\bu)\r_S(\bu)^\top f_{\s}(\s_0+h\bu)\,d\bu,
\end{align*}
and let $N_h:=\#\{i\leq n:\|\s_i-\s_0\|\leq h\}$ denote the number of units in the estimation window.
Let $h_0:=\min\{h_A,\mathrm{dist}(\partial A,\partial\cube)/2\}$. There exist fixed constants $0<c_\Gamma\leq C_\Gamma<\infty$ and $0<c_W\leq C_W<\infty$, depending only on $d$, $S$, $K$, $c_A$, $r_K$, $c_{\s}$ and $C_{\s}$, such that the following properties hold for all $h\leq h_0$.
\begin{itemize}
    \item[(a)] $c_\Gamma\leq\lambda_{\min}(\Gamma_{j,h})\leq\lambda_{\max}(\Gamma_{j,h})\leq C_\Gamma$.
    \item[(b)] $\E\|S_{0,j}-\Gamma_{j,h}\|^2\leq C_W/(nh^d)$.
    \item[(c)] The event
\begin{align*}
    \mathcal E_n:=\{\lambda_{\min}(S_{0,j})\geq c_\Gamma/2,\ j=1,2\}\cap\{N_h\leq2C_{\s}v_dnh^d\}
\end{align*}
satisfies $\P(\mathcal E_n)\to1$.
    \item[(d)] On $\mathcal E_n$, for $j=1,2$, $S_{0,j}$ is invertible and
\begin{align*}
        \|S_{0,j}^{-1}-\Gamma_{j,h}^{-1}\|&\leq2c_\Gamma^{-2}\|S_{0,j}-\Gamma_{j,h}\|,\\
        |L_{ih,j}(\s_0)|&\leq C_W(nh^d)^{-1}\1[\|\s_i-\s_0\|\leq h],\qquad\text{for all }i,\\
        \sum_i|L_{ih,j}(\s_0)|&\leq C_W.
\end{align*}
Moreover, $\sum_iL_{ih,j}(\s_0)p(\s_i)=p(\s_0)$ for every polynomial $p$ of degree at most $S$, and
\begin{align*}
    c_W\leq nh^d\sum_iw_{ih}^2\leq C_W.
\end{align*}
\end{itemize}
\end{lemma}

\subsubsection*{Proof of Lemma \ref{lemma weights}}
By the definition of $h_0$, $B(\s_0,h)\subset\cube$ for $h\leq h_0$. Recall that every monomial of degree at most $S$ is bounded by one on $B(\mathbf 0,1)$, so $\|\r_S(\bu)\|\leq\sqrt{N_S}$ there.

\smallskip
\noindent\textit{(a)} For $\mathbf a\in\R^{N_S}$ with $\|\mathbf a\|=1$, let $E_h:=\{\bu:\|\bu\|\leq r_K,\ \s_0+h\bu\in A\}$, with $\Leb(E_h)\geq c_A$ by Assumption \ref{as geometry GRD} (iii). Then
\begin{align*}
    \mathbf a^\top\Gamma_{1,h}\mathbf a\geq c_Kc_{\s}\int_{E_h}(\mathbf a^\top\r_S)^2d\bu\geq c_Kc_{\s}c_{\mathrm{poly}}=:c_\Gamma
\end{align*}
by Lemma \ref{lemma poly} with $r_0=r_K$ and $c_0=c_A$. The same lower bound holds for $j=2$, and for $j=1,2$ we also have
\begin{align*}
    \mathbf a^\top\Gamma_{j,h}\mathbf a\leq\bar KC_{\s}\int_{B(\mathbf 0,1)}\|\r_S\|^2d\bu\leq\bar KC_{\s}v_dN_S=:C_\Gamma.
\end{align*}

\smallskip
\noindent\textit{(b)} By the change of variables $\s=\s_0+h\bu$, $\E S_{0,j}=\Gamma_{j,h}$. Each entry of $S_{0,j}$ is $(nh^d)^{-1}\sum_i\xi_i$ with independent $\xi_i$ satisfying $|\xi_i|\leq\bar K\1[\|\bu_i\|\leq1]$, so its variance is at most
\begin{align*}
    \frac{n\bar K^2\P(\|\bu_1\|\leq1)}{(nh^d)^2}\leq\frac{\bar K^2C_{\s}v_d}{nh^d}.
\end{align*}
Summing over the $N_S^2$ entries bounds $\E\|S_{0,j}-\Gamma_{j,h}\|_F^2$, and hence $\E\|S_{0,j}-\Gamma_{j,h}\|^2$.

\smallskip
\noindent\textit{(c)} By (b) and Markov's inequality, $\P(\|S_{0,j}-\Gamma_{j,h}\|>c_\Gamma/2)\to0$, and on the complement Weyl's inequality and (a) give $\lambda_{\min}(S_{0,j})\geq c_\Gamma/2$. With $p_h:=\P(\|\s_1-\s_0\|\leq h)$, $N_h$ is binomial with mean $np_h\leq C_{\s}v_dnh^d$, so Chebyshev's inequality gives
\begin{align*}
    \P(N_h>2C_{\s}v_dnh^d)\leq\frac{np_h}{(C_{\s}v_dnh^d)^2}\leq\frac{1}{C_{\s}v_dnh^d}\to0.
\end{align*}

\smallskip
\noindent\textit{(d)} On $\mathcal E_n$,
\begin{align*}
    \|S_{0,j}^{-1}\|\leq2/c_\Gamma,\qquad S_{0,j}^{-1}-\Gamma_{j,h}^{-1}=S_{0,j}^{-1}(\Gamma_{j,h}-S_{0,j})\Gamma_{j,h}^{-1},
\end{align*}
which gives the first claim. Next, we have
\begin{align*}
    |L_{ih,j}(\s_0)|&\leq(nh^d)^{-1}\bar K\|S_{0,j}^{-1}\|\|\r_S(\bu_i)\|\1[\|\bu_i\|\leq1]\\
    &\leq(nh^d)^{-1}2\bar K\sqrt{N_S}c_\Gamma^{-1}\1[\|\bu_i\|\leq1],
\end{align*}
and summing over $i$ gives
\begin{align*}
    \sum_i|L_{ih,j}(\s_0)|\leq2\bar K\sqrt{N_S}c_\Gamma^{-1}N_h/(nh^d)\leq4\bar K\sqrt{N_S}c_\Gamma^{-1}C_{\s}v_d.
\end{align*}
For polynomial reproduction, observe that
\begin{align*}
    \sum_iL_{ih,j}(\s_0)\r_S(\bu_i)^\top=\e_0^\top S_{0,j}^{-1}S_{0,j}=\e_0^\top.
\end{align*}
By expanding in powers of $\bu$, every polynomial $p$ of degree at most $S$ can be written as $p(\s_0+h\bu)=\mathbf b^\top\r_S(\bu)$ with $\e_0^\top\mathbf b=p(\s_0)$, and hence
\begin{align*}
    \sum_iL_{ih,j}(\s_0)p(\s_i)=\e_0^\top\mathbf b=p(\s_0).
\end{align*}
Finally, since the two weight vectors have disjoint supports, $\sum_iw_{ih}^2=\sum_iL_{ih,1}(\s_0)^2+\sum_iL_{ih,2}(\s_0)^2$. By the Cauchy--Schwarz inequality over the at most $N_h$ nonzero terms and $\sum_iL_{ih,1}(\s_0)=1$,
\begin{align*}
    \sum_iL_{ih,1}(\s_0)^2\geq1/N_h\geq(2C_{\s}v_dnh^d)^{-1}.
\end{align*}
The upper bound follows from the bound on $|L_{ih,j}(\s_0)|$ and $N_h\leq2C_{\s}v_dnh^d$. Taking $c_W$ small and $C_W$ large enough completes the proof.

\begin{lemma}[Folded-normal quantile]
\label{lemma folded}
Let $\alpha\in(0,1)$.
\begin{itemize}
    \item[(a)] For every $t\geq0$, $\cv_{1-\alpha}(t)$ is the unique solution $c\in[0,\infty)$ of $\Phi(c-t)+\Phi(c+t)=2-\alpha$. The function $\cv_{1-\alpha}$ is continuous on $[0,\infty)$, $\cv_{1-\alpha}(0)=z_{1-\alpha/2}$, and $\cv_{1-\alpha}(t)\geq z_{1-\alpha/2}$ for all $t\geq0$. As $t\to0$,
\begin{align*}
        2\Phi(\cv_{1-\alpha}(t))-1&=1-\alpha+z_{1-\alpha/2}\phi(z_{1-\alpha/2})t^2+O(t^4),\\
        \cv_{1-\alpha}(t)\phi(\cv_{1-\alpha}(t))&=z_{1-\alpha/2}\phi(z_{1-\alpha/2})+O(t^2).
\end{align*}
    \item[(b)] If $\alpha\in(0,1/2)$, then $t<\cv_{1-\alpha}(t)\leq t+z_{1-\alpha/2}$ for all $t\geq0$, $\cv_{1-\alpha}$ is continuously differentiable with $0\leq\cv'_{1-\alpha}<1$, strictly increasing, and maps $[0,\infty)$ onto $[z_{1-\alpha/2},\infty)$.
\end{itemize}
\end{lemma}

\subsubsection*{Proof of Lemma \ref{lemma folded}}
\textit{(a)} For fixed $t\geq0$, the map $c\mapsto\psi_c(t)=\Phi(c-t)+\Phi(c+t)-1$ is the distribution function of $|N(t,1)|$ on $[0,\infty)$. Since it is continuous, has the positive derivative $\phi(c-t)+\phi(c+t)$, equals $0$ at $c=0$ and tends to $1$, the solution is unique, and the implicit function theorem shows that $\cv_{1-\alpha}$ is continuous, indeed continuously differentiable.

At $t=0$, the equation $2\Phi(c)-1=1-\alpha$ gives $c=z_{1-\alpha/2}$, and for $t\geq0$,
\begin{align*}
    \frac{d}{dt}\psi_{z_{1-\alpha/2}}(t)=\phi(z_{1-\alpha/2}+t)-\phi(z_{1-\alpha/2}-t)\leq0
\end{align*}
because $|z_{1-\alpha/2}-t|\leq z_{1-\alpha/2}+t$, so $\psi_{z_{1-\alpha/2}}(t)\leq\psi_{z_{1-\alpha/2}}(0)=1-\alpha$ and $z_{1-\alpha/2}\leq\cv_{1-\alpha}(t)$.

For the expansion, applying \eqref{eq Phi expansion} with $x=\cv_{1-\alpha}(t)$ and $y=t$ to the defining identity gives
\begin{align*}
    2\Phi\big(\cv_{1-\alpha}(t)\big)-1&=1-\alpha+\cv_{1-\alpha}(t)\,\phi\big(\cv_{1-\alpha}(t)\big)t^2-E\big(\cv_{1-\alpha}(t),t\big),\\
    \big|E\big(\cv_{1-\alpha}(t),t\big)\big|&\leq C_\Phi t^4.
\end{align*}
Since $\cv_{1-\alpha}(t)\geq z_{1-\alpha/2}\geq0$ and $\phi$ is decreasing on $[0,\infty)$,
\begin{align*}
    2\phi\big(\cv_{1-\alpha}(t)\big)\big(\cv_{1-\alpha}(t)-z_{1-\alpha/2}\big)&\leq2\big\{\Phi\big(\cv_{1-\alpha}(t)\big)-\Phi(z_{1-\alpha/2})\big\}\\
    &=\cv_{1-\alpha}(t)\,\phi\big(\cv_{1-\alpha}(t)\big)t^2-E\big(\cv_{1-\alpha}(t),t\big),
\end{align*}
so
\begin{align*}
    0\leq\cv_{1-\alpha}(t)-z_{1-\alpha/2}\leq\frac{\cv_{1-\alpha}(t)\,t^2}{2}+\frac{C_\Phi t^4}{2\phi(\cv_{1-\alpha}(t))}.
\end{align*}
For $t\in[0,1]$, $\cv_{1-\alpha}(t)\leq\max_{[0,1]}\cv_{1-\alpha}<\infty$, so $\phi(\cv_{1-\alpha}(t))$ is bounded away from zero and $\cv_{1-\alpha}(t)-z_{1-\alpha/2}=O(t^2)$. Since $x\mapsto x\phi(x)$ is Lipschitz,
\begin{align*}
    \cv_{1-\alpha}(t)\phi(\cv_{1-\alpha}(t))=z_{1-\alpha/2}\phi(z_{1-\alpha/2})+O(t^2),
\end{align*}
and substituting this into the Taylor expansion above gives the first expansion.

\smallskip
\noindent\textit{(b)} At $c=t$, we have $\psi_t(t)=\Phi(2t)-1/2<1/2<1-\alpha$, so $t<\cv_{1-\alpha}(t)$, and at $c=t+z_{1-\alpha/2}$,
\begin{align*}
    \psi_{t+z_{1-\alpha/2}}(t)=\Phi(z_{1-\alpha/2})+\Phi(2t+z_{1-\alpha/2})-1\geq2\Phi(z_{1-\alpha/2})-1=1-\alpha,
\end{align*}
so $\cv_{1-\alpha}(t)\leq t+z_{1-\alpha/2}$. Differentiating the defining identity in $t$ gives
\begin{align*}
    \cv'_{1-\alpha}(t)=\frac{\phi(\cv_{1-\alpha}(t)-t)-\phi(\cv_{1-\alpha}(t)+t)}{\phi(\cv_{1-\alpha}(t)-t)+\phi(\cv_{1-\alpha}(t)+t)}.
\end{align*}
Since $0<\cv_{1-\alpha}(t)-t\leq\cv_{1-\alpha}(t)+t$, with strict inequality for $t>0$, and $\phi$ is strictly decreasing on $[0,\infty)$, we have $0\leq\cv'_{1-\alpha}(t)<1$, with $\cv'_{1-\alpha}(t)>0$ for $t>0$. Hence $\cv_{1-\alpha}$ is strictly increasing, and since $\cv_{1-\alpha}(t)>t$ it is unbounded, so it maps $[0,\infty)$ onto $[z_{1-\alpha/2},\infty)$ by the intermediate value theorem.

\begin{lemma}[Worst-case coverage]
\label{lemma worst}
Let $\alpha\in(0,1)$. For $l\geq1$ and $M>0$, let
\begin{align*}
    \Lambda(l,M):=\inf_X\P\big(|X+Z|\leq\cv_{1-\alpha}(1/\sqrt l)\big),
\end{align*}
where the infimum is over all random variables $X$ that are independent of $Z\sim N(0,1)$ and satisfy $\E X^2=M/l$.
The function $\Lambda$ has the following properties.
\begin{itemize}
    \item[(a)] For all $l\geq1$ and $M>0$,
    \begin{align}
    \label{eq Lambda formula}
        \Lambda(l,M)=\min_{\beta\geq M/l}\Big\{\Big(1-\frac{M}{l\beta}\Big)\psi_{\cv_{1-\alpha}(1/\sqrt l)}(0)+\frac{M}{l\beta}\,\psi_{\cv_{1-\alpha}(1/\sqrt l)}\big(\sqrt\beta\big)\Big\},
    \end{align}
    and if $\beta$ attains the minimum, the law under which $X^2\in\{0,\beta\}$ and $\P(X^2=\beta)=M/(l\beta)$ attains the infimum that defines $\Lambda(l,M)$.
    \item[(b)] $\Lambda$ is continuous on $[1,\infty)\times(0,\infty)$, and $M\mapsto\Lambda(l,M)$ is non-increasing for every $l\geq1$.
    \item[(c)] For every $M\geq1$, $l\mapsto\Lambda(l,M)$ is non-decreasing on $[1,\infty)$, strictly increasing on every interval on which $\Lambda(\cdot,M)<1-\alpha$, and $\Lambda(l,M)\to1-\alpha$ as $l\to\infty$.
\end{itemize}
\end{lemma}

\subsubsection*{Proof of Lemma \ref{lemma worst}}
Part (a) is motivated by Proposition B.1 of \citeA{armstrong2022robust}. For a fixed threshold $c$, that proposition gives the supremum of $\P(|X+Z|\geq c)$ over all laws of $X$ with a given second moment. The change of shape at $c=\sqrt3$ in Step 3 corresponds to their Lemma D.4, and the reduction to laws with $X^2\in\{0,\beta\}$ in Step 4 corresponds to their Lemma D.5.

Throughout, $\psi$ is the function defined at the beginning of Section \ref{app A}. For $c>0$ and $\beta\geq0$, let
\begin{align*}
    \Psi_c(\beta):=\psi_c(\sqrt\beta),\qquad \chi_c(\beta):=e^{-\beta/2}\frac{\sinh(c\sqrt\beta)}{\sqrt\beta}\quad(\beta>0),\qquad \chi_c(0):=c.
\end{align*}
Since $\psi_c$ is even,
\begin{align*}
    \P(|X+Z|\leq c)=\E\psi_c(X)=\E\Psi_c(X^2)
\end{align*}
for every $X$ independent of $Z\sim N(0,1)$.

\filbreak
\smallskip
\noindent\textbf{Step 1.} \textit{Derivative of the critical value.} The formula for $\cv'_{1-\alpha}$ in the proof of Lemma \ref{lemma folded}(b) follows from differentiating the defining identity alone, so it holds for every $\alpha\in(0,1)$ and every positive argument. Since $\phi(a-b)/\phi(a+b)=e^{2ab}$, the formula reads $\cv'_{1-\alpha}(t)=\tanh\big(t\,\cv_{1-\alpha}(t)\big)$ for $t>0$, and by the chain rule, for $l>0$,
\begin{align}
\label{eq dcv}
    \frac{d}{dl}\cv_{1-\alpha}(1/\sqrt l)=-\frac{1}{2l^{3/2}}\tanh\Big(\frac{\cv_{1-\alpha}(1/\sqrt l)}{\sqrt l}\Big).
\end{align}

\smallskip
\noindent\textbf{Step 2.} \textit{A fixed displacement.} Fix $y\geq0$. We use the identities
\begin{align*}
    &\partial_c\psi_c(v)=\phi(c-v)+\phi(c+v),\qquad \partial_v\psi_c(v)=\phi(c+v)-\phi(c-v),\\
    &\phi(c-v)-\phi(c+v)=\{\phi(c-v)+\phi(c+v)\}\tanh(cv).
\end{align*}
Combining them with \eqref{eq dcv} gives, for $l>0$,
\begin{align}
\label{eq dfixed}
    \frac{d}{dl}\psi_{\cv_{1-\alpha}(1/\sqrt l)}\Big(\frac{y}{\sqrt l}\Big)
    &=\frac{1}{2l^{3/2}}\Big\{\phi\Big(\cv_{1-\alpha}(1/\sqrt l)-\frac{y}{\sqrt l}\Big)+\phi\Big(\cv_{1-\alpha}(1/\sqrt l)+\frac{y}{\sqrt l}\Big)\Big\}\notag\\
    &\qquad\times\Big\{y\tanh\Big(\frac{y\,\cv_{1-\alpha}(1/\sqrt l)}{\sqrt l}\Big)-\tanh\Big(\frac{\cv_{1-\alpha}(1/\sqrt l)}{\sqrt l}\Big)\Big\}.
\end{align}
Since $\tanh$ is strictly increasing and positive on $(0,\infty)$, the right-hand side of \eqref{eq dfixed} is negative for $y=0$, zero for $y=1$ and positive for $y>1$.

\smallskip
\noindent\textbf{Step 3.} \textit{Shape of $\Psi_c$.} Fix $c>0$. Since $\psi_c'(v)=\phi(c+v)-\phi(c-v)=-2\phi(c)e^{-v^2/2}\sinh(cv)$, we have
\begin{align*}
    \Psi_c'(\beta)=-\phi(c)\chi_c(\beta),\qquad \beta>0.
\end{align*}
Moreover, for $\beta>0$,
\begin{align*}
    \frac{d}{d\beta}\log\chi_c(\beta)=\frac{c^2}{2}\,\frac{c\sqrt\beta\coth(c\sqrt\beta)-1}{c^2\beta}-\frac12.
\end{align*}
By the partial fraction expansion of the hyperbolic cotangent,
\begin{align*}
    \frac{v\coth v-1}{v^2}=\sum_{k\geq1}\frac{2}{v^2+k^2\pi^2},\qquad v>0,
\end{align*}
and the sum decreases strictly from $1/3$ to $0$. Hence $\frac{d}{d\beta}\log\chi_c$ decreases strictly from $(c^2/3-1)/2$ to $-1/2$.

If $c\leq\sqrt3$, then $\chi_c$ is strictly decreasing, so $\Psi_c'$ is increasing and $\Psi_c$ is convex on $[0,\infty)$. If $c>\sqrt3$, then $\chi_c$ is strictly increasing up to a unique point and strictly decreasing after it.

\filbreak
\smallskip
\noindent\textbf{Step 4.} \textit{Proof of (a).} Fix $c>0$, $l\geq1$ and $M>0$. For $\beta\geq M/l$, the law under which $X^2\in\{0,\beta\}$ and $\P(X^2=\beta)=M/(l\beta)$ has $\E X^2=M/l$ and gives
\begin{align*}
    \E\Psi_c(X^2)=\Big(1-\frac{M}{l\beta}\Big)\Psi_c(0)+\frac{M}{l\beta}\Psi_c(\beta).
\end{align*}
It therefore suffices to show that every $X$ with $\E X^2=M/l$ satisfies
\begin{align*}
    \E\Psi_c(X^2)\geq\min_{\beta\geq M/l}\Big\{\Big(1-\frac{M}{l\beta}\Big)\Psi_c(0)+\frac{M}{l\beta}\Psi_c(\beta)\Big\}
\end{align*}
and that the minimum is attained. Applying this with $c=\cv_{1-\alpha}(1/\sqrt l)$ then gives (a).

For $\beta>0$,
\begin{align*}
    \Big(1-\frac{M}{l\beta}\Big)\Psi_c(0)+\frac{M}{l\beta}\Psi_c(\beta)=\Psi_c(0)-\frac{M}{l}\,\phi(c)\,\frac{1}{\beta}\int_0^\beta\chi_c,
\end{align*}
so minimizing over $\beta\geq M/l$ is equivalent to maximizing the average of $\chi_c$ over $[0,\beta]$.

If $c\leq\sqrt3$, then $\Psi_c$ is convex by Step 3, and Jensen's inequality gives $\E\Psi_c(X^2)\geq\Psi_c(M/l)$, the value at $\beta=M/l$. Convexity also shows that every value with $\beta\geq M/l$ is at least $\Psi_c(M/l)$, so the minimum is attained at $\beta=M/l$.

Now let $c>\sqrt3$. The average of $\chi_c$ over $[0,\beta]$ tends to $c$ as $\beta\downarrow0$, exceeds $c$ for small $\beta>0$ because $\chi_c$ increases near $0$, and tends to $0$ as $\beta\to\infty$ because $\int_0^\infty\chi_c=\Psi_c(0)/\phi(c)<\infty$. Hence it attains its maximum over $(0,\infty)$ at some $\beta^*>0$, and since its derivative vanishes at that point,
\begin{align*}
    \frac{\chi_c(\beta^*)-(\beta^*)^{-1}\int_0^{\beta^*}\chi_c}{\beta^*}=0.
\end{align*}
The maximal average therefore equals $\chi_c(\beta^*)$, and
\begin{align}
\label{eq tangent line}
    \Psi_c(\beta)\geq\Psi_c(0)-\phi(c)\chi_c(\beta^*)\beta\quad\text{for all }\beta\geq0,\qquad\text{with equality at }\beta\in\{0,\beta^*\}.
\end{align}
Since $\chi_c(\beta^*)$ equals the average of $\chi_c$ over $[0,\beta^*]$ and $\chi_c$ is not constant, $\chi_c$ cannot be increasing on all of $[0,\beta^*]$, so by Step 3 it is strictly decreasing on $[\beta^*,\infty)$, and hence $\Psi_c$ is convex on $[\beta^*,\infty)$. Moreover, $\chi_c(\beta^*)>\chi_c(0)=c$, since otherwise the minimum of the unimodal function $\chi_c$ over $[0,\beta^*]$ would be $\chi_c(\beta^*)$, and the average would exceed it.

Finally, for $\beta>\beta^*$, the average of $\chi_c$ over $[0,\beta]$ is strictly larger than $\chi_c(\beta)$, because $\chi_c(\beta^*)$ equals the average over $[0,\beta^*]$ and $\chi_c$ is strictly decreasing on $[\beta^*,\beta]$. Hence the average is strictly decreasing on $[\beta^*,\infty)$.

If $M/l\leq\beta^*$, \eqref{eq tangent line} gives
\begin{align*}
    \E\Psi_c(X^2)\geq\Psi_c(0)-\phi(c)\chi_c(\beta^*)\frac{M}{l},
\end{align*}
which is the value at $\beta=\beta^*$. Since no average exceeds $\chi_c(\beta^*)$, the minimum is attained at $\beta=\beta^*$.

\filbreak
If $M/l>\beta^*$, consider the tangent line of $\Psi_c$ at $M/l$, which lies below $\Psi_c$ on $[\beta^*,\infty)$ by convexity. At $\beta^*$ it is at most $\Psi_c(\beta^*)$, which is the value of the line in \eqref{eq tangent line} at $\beta^*$, and its slope $\Psi_c'(M/l)$ is at least $\Psi_c'(\beta^*)=-\phi(c)\chi_c(\beta^*)$, the slope of that line. Hence it lies below that line on $[0,\beta^*]$ and therefore below $\Psi_c$ on $[0,\infty)$, and taking expectations gives
\begin{align*}
    \E\Psi_c(X^2)\geq\Psi_c(M/l),
\end{align*}
which is the minimum, attained at $\beta=M/l$ since the average decreases on $[\beta^*,\infty)$.

\smallskip
\noindent\textbf{Step 5.} \textit{Proof of (b).} Let $0<M<M'$ and let $X$ attain $\Lambda(l,M)$. Then $X':=(M'/M)^{1/2}X$ satisfies $\E(X')^2=M'/l$ and $|X'|\geq|X|$. Since $\psi_c$ is strictly decreasing in $|v|$ (Section \ref{app A}), we obtain $\Lambda(l,M')\leq\E\psi_{\cv_{1-\alpha}(1/\sqrt l)}(X')\leq\E\psi_{\cv_{1-\alpha}(1/\sqrt l)}(X)=\Lambda(l,M)$, so $M\mapsto\Lambda(l,M)$ is non-increasing.

For $l,l'\geq1$ and $M,M'>0$, let $X$ attain $\Lambda(l,M)$. Then $X':=(M'l/(Ml'))^{1/2}X$ satisfies
\begin{align*}
    \E(X')^2=M'/l',\qquad \E|X-X'|\leq|(M/l)^{1/2}-(M'/l')^{1/2}|.
\end{align*}
Since $|\partial_c\psi_c(v)|\leq2\phi(0)$ and $|\partial_v\psi_c(v)|\leq\phi(0)$, we obtain
\begin{align*}
    \Lambda(l',M')&\leq\E\psi_{\cv_{1-\alpha}(1/\sqrt{l'})}(X')\\
    &\leq\Lambda(l,M)+2\phi(0)\big|\cv_{1-\alpha}(1/\sqrt l)-\cv_{1-\alpha}(1/\sqrt{l'})\big|\\
    &\quad+\phi(0)\big|(M/l)^{1/2}-(M'/l')^{1/2}\big|.
\end{align*}
Interchanging $(l,M)$ and $(l',M')$ and applying Lemma~\ref{lemma folded}(a) to $\cv_{1-\alpha}$ proves continuity.

\smallskip
\noindent\textbf{Step 6.} \textit{Derivative along the least favourable law.} Fix $M\geq1$ and $l>1$, and let $X$ attain $\Lambda(l,M)$ as in (a). For $l'\geq1$, the variable $(l/l')^{1/2}X$ has second moment $M/l'$, so
\begin{align*}
    \Lambda(l',M)\leq\E\psi_{\cv_{1-\alpha}(1/\sqrt{l'})}\Big(\frac{\sqrt l\,|X|}{\sqrt{l'}}\Big),\qquad\text{with equality at }l'=l.
\end{align*}
Since $|X|$ takes at most two values, the right-hand side is differentiable in $l'$, and by \eqref{eq dfixed} with $y=\sqrt l|X|$ its derivative at $l'=l$ is the expectation of the right-hand side of \eqref{eq dfixed} at $y=\sqrt l|X|$.

For $0<\epsilon<l-1$, the difference $\Lambda(l,M)-\Lambda(l-\epsilon,M)$ is at least the corresponding difference of the right-hand side, so the lower left Dini derivative of $\Lambda(\cdot,M)$ at $l$ is at least this expectation. We show that the expectation is non-negative, and that it is positive when $\Lambda(l,M)<1-\alpha$.

If $X^2=M/l$ almost surely, then $y=\sqrt M\geq1$, and Step 2 shows that the expectation is non-negative, and positive when $M>1$. When $M=1$, $\Lambda(l,1)=\psi_{\cv_{1-\alpha}(1/\sqrt l)}(1/\sqrt l)=1-\alpha$ by the definition of $\cv_{1-\alpha}$, so there is nothing more to show.

Otherwise, by Step 4, $\cv_{1-\alpha}(1/\sqrt l)>\sqrt3$, and
\begin{align*}
    X^2\in\{0,\beta^*\},\qquad \P(X^2=\beta^*)=M/(l\beta^*),
\end{align*}
where $\beta^*>M/l$ is the point of Step 4 for $c=\cv_{1-\alpha}(1/\sqrt l)$. The expectation equals $(1-M/(l\beta^*))$ times the right-hand side of \eqref{eq dfixed} at $y=0$, plus $M/(l\beta^*)$ times its value at $y=\sqrt{l\beta^*}$. By Step~2, the first value is negative and the second is positive, since $\sqrt{l\beta^*}>\sqrt M\geq1$. The expectation is therefore strictly increasing in $M$, and it suffices to show that it is positive at $M=1$.

\filbreak
Using $\phi(c\pm\sqrt{\beta^*})=\phi(c)e^{-\beta^*/2}e^{\mp c\sqrt{\beta^*}}$ with $c=\cv_{1-\alpha}(1/\sqrt l)$, a direct computation shows that the expectation at $M=1$ equals $\phi(\cv_{1-\alpha}(1/\sqrt l))/(l^{3/2}\beta^*)$ times
\begin{align*}
    &\frac{\sqrt{\beta^*}}{\sqrt l}\,e^{-\beta^*/2}\sinh\big(\cv_{1-\alpha}(1/\sqrt l)\sqrt{\beta^*}\big)\\
    &\qquad-\tanh\Big(\frac{\cv_{1-\alpha}(1/\sqrt l)}{\sqrt l}\Big)\Big\{\beta^*-\frac1l+\frac1l\,e^{-\beta^*/2}\cosh\big(\cv_{1-\alpha}(1/\sqrt l)\sqrt{\beta^*}\big)\Big\}.
\end{align*}
Since $M/l<\beta^*$ and $M\geq1$, we have $1/\sqrt l<\sqrt{\beta^*}$, and Step 7 with $c=\cv_{1-\alpha}(1/\sqrt l)$ and $x=1/\sqrt l$ shows that this quantity is positive.

\smallskip
\noindent\textbf{Step 7.} \textit{The key inequality.} Fix $c>\sqrt3$, let $\beta^*$ be the point of Step 4, and let $\mu:=c\sqrt{\beta^*}$ and $\nu:=(e^{-\beta^*/2}\cosh\mu-1)/\mu^2$. We show that, for every $x\in(0,\sqrt{\beta^*})$,
\begin{align*}
    \tanh(cx)\big\{\beta^*-x^2+x^2e^{-\beta^*/2}\cosh\mu\big\}<x\sqrt{\beta^*}\,e^{-\beta^*/2}\sinh\mu.
\end{align*}
Dividing by $x\sqrt{\beta^*}$ and writing $v=cx\in(0,\mu)$, the inequality becomes
\begin{align*}
    \mu\Big\{\frac{\tanh v}{v}+\nu\,v\tanh v\Big\}<e^{-\beta^*/2}\sinh\mu.
\end{align*}
At $v=\mu$ the two sides are equal, because $\tanh\mu\,(1+\nu\mu^2)=\tanh\mu\,e^{-\beta^*/2}\cosh\mu$. As $v\downarrow0$, the left-hand side tends to $\mu$, and $\mu<e^{-\beta^*/2}\sinh\mu$ because $e^{-\beta^*/2}\sinh\mu=\mu\chi_c(\beta^*)/c$ and $\chi_c(\beta^*)>c$ by Step 4. The derivative of $v\mapsto\tanh v/v+\nu v\tanh v$ equals
\begin{align*}
    \big(\tanh v+v\,\mathrm{sech}^2v\big)\Big\{\nu-\frac{\sinh v\cosh v-v}{v^2(\sinh v\cosh v+v)}\Big\}.
\end{align*}
By Step 8, the subtracted function is strictly decreasing, so the derivative vanishes at most once and changes sign at most once, from negative to positive. Hence, on $(0,\mu)$, the function is strictly smaller than the larger of its limits at $0$ and at $\mu$, which is $e^{-\beta^*/2}\sinh\mu/\mu$.

\smallskip
\noindent\textbf{Step 8.} \textit{An auxiliary monotonicity.} For $v>0$ and $y=2v$,
\begin{align*}
    \frac{\sinh v\cosh v-v}{v^2(\sinh v\cosh v+v)}&=\frac{4(\sinh y-y)}{y^2(\sinh y+y)},\\
    \frac{d}{dy}\log\frac{\sinh y-y}{y^2(\sinh y+y)}&=-\frac2y+\frac{2(y\cosh y-\sinh y)}{\sinh^2y-y^2}.
\end{align*}

Since $\sinh^2y>y^2$, the logarithmic derivative is negative if and only if
\begin{align*}
    \sinh^2y+y\sinh y-y^2(\cosh y+1)>0.
\end{align*}
With $\cosh y+1=2\cosh^2v$ and $\sinh y=2\sinh v\cosh v$, the left-hand side equals $4\cosh^2v\,\{\sinh^2v+v\tanh v-2v^2\}$. We use the bounds
\begin{align*}
    \sinh^2v\geq v^2+v^4/3+2v^6/45,\qquad \tanh v\geq v-v^3/3,
\end{align*}
where the first follows from the non-negative Taylor coefficients of $\sinh^2v=(\cosh2v-1)/2$ and the second from the fact that the derivative of the difference is $v^2-\tanh^2v\geq0$. Hence the bracket is at least $2v^6/45>0$.

\filbreak
\smallskip
\noindent\textbf{Step 9.} \textit{Proof of (c).} Fix $M\geq1$. By Steps 6--8, at every $l>1$ the lower left Dini derivative of $\Lambda(\cdot,M)$ is non-negative, and it is positive when $\Lambda(l,M)<1-\alpha$.

Let $1\leq a<b$ and $\epsilon>0$, and suppose
\begin{align*}
    \Lambda(b,M)+\epsilon b<\Lambda(a,M)+\epsilon a.
\end{align*}
By continuity, the infimum $l'$ of all $l\in[a,b]$ with $\Lambda(l,M)+\epsilon l\leq\Lambda(b,M)+\epsilon b$ satisfies $l'>a$, and
\begin{align*}
    \Lambda(l,M)+\epsilon l>\Lambda(l',M)+\epsilon l',\qquad l\in[a,l').
\end{align*}
Then the lower left Dini derivative of $\Lambda(\cdot,M)$ at $l'$ is at most $-\epsilon<0$, which is a contradiction. Hence $\Lambda(b,M)\geq\Lambda(a,M)-\epsilon(b-a)$ for every $\epsilon>0$, and $\Lambda(\cdot,M)$ is non-decreasing.

If $\Lambda(\cdot,M)<1-\alpha$ on an interval and $\Lambda(a,M)=\Lambda(b,M)$ for $a<b$ in it, then $\Lambda(\cdot,M)$ is constant on $[a,b]$, and its lower left Dini derivative vanishes on $(a,b]$, which is a contradiction. Hence $\Lambda(\cdot,M)$ is strictly increasing on every interval on which $\Lambda(\cdot,M)<1-\alpha$.

For the limit, the point mass $X^2=M/l$ gives
\begin{align*}
    \Lambda(l,M)\leq\psi_{\cv_{1-\alpha}(1/\sqrt l)}((M/l)^{1/2}),
\end{align*}
and for every admissible $X$, the bound $|\partial_v\psi_c(v)|\leq\phi(0)$ gives
\begin{align*}
    \E\psi_{\cv_{1-\alpha}(1/\sqrt l)}(X)\geq\psi_{\cv_{1-\alpha}(1/\sqrt l)}(0)-\phi(0)(M/l)^{1/2}.
\end{align*}
By Lemma \ref{lemma folded}(a), $\cv_{1-\alpha}(1/\sqrt l)\to z_{1-\alpha/2}$ as $l\to\infty$, so both bounds converge to $\psi_{z_{1-\alpha/2}}(0)=1-\alpha$. This finishes the proof.

\begin{lemma}
\label{lemma Qn}
Suppose Assumptions \ref{as design GRD} (i) and \ref{as geometry GRD} hold, $f_{\s}$ is continuous at $\s_0$, $h\to0$ and \mbox{$nh^d\to\infty$},~and
\begin{align*}
    A\cap B(\s_0,\epsilon)=\{\s\in B(\s_0,\epsilon):\mathbf a^\top(\s-\s_0)\geq0\}
\end{align*}
for some $\epsilon>0$ and some unit vector $\mathbf a$. Let $\mathbb H_1:=\{\bu:\mathbf a^\top\bu\geq0\}$ and $\mathbb H_2:=\R^d\setminus\mathbb H_1$, and define
\begin{align*}
    \Gamma_j&:=\int K(\bu)\1[\bu\in\mathbb H_j]\r_S(\bu)\r_S(\bu)^\top d\bu,\qquad j=1,2,\\
    g(\bu)&:=K(\bu)\Big\{\1[\bu\in\mathbb H_1]\,\e_0^\top\Gamma_1^{-1}\r_S(\bu)-\1[\bu\in\mathbb H_2]\,\e_0^\top\Gamma_2^{-1}\r_S(\bu)\Big\}.
\end{align*}

Then $\Gamma_1$ and $\Gamma_2$ are positive definite, and
\begin{align*}
    Q_n:=nh^d\sum_{i=1}^nw_{ih}^2\xrightarrow{\P}Q:=f_{\s}(\s_0)^{-1}\int g(\bu)^2d\bu\in(0,\infty).
\end{align*}
\end{lemma}

\filbreak
\subsubsection*{Proof of Lemma \ref{lemma Qn}}
We use the notation of Lemma \ref{lemma weights} and work with $h<\min\{h_0,\epsilon\}$, so that $\1[\s_0+h\bu\in A_j]=\1[\bu\in\mathbb H_j]$ for $\|\bu\|\leq1$.

\smallskip
\noindent\textbf{Step 1.} \textit{Population weights.} Let
\begin{align*}
    g_h(\bu):=K(\bu)\Big\{\1[\bu\in\mathbb H_1]\e_0^\top\Gamma_{1,h}^{-1}\r_S(\bu)-\1[\bu\in\mathbb H_2]\e_0^\top\Gamma_{2,h}^{-1}\r_S(\bu)\Big\}
\end{align*}
and $v_i:=g_h(\bu_i)/(nh^d)$. By Lemma \ref{lemma weights}(a), $|g_h|\leq C_g\1[\|\bu\|\leq1]$ with $C_g:=\bar K\sqrt{N_S}/c_\Gamma$. On $\mathcal E_n$, Lemma \ref{lemma weights}(d) gives
\begin{align*}
    |w_{ih}-v_i|&\leq\Delta_n(nh^d)^{-1}\1[\|\bu_i\|\leq1],\\
    \Delta_n&:=2\bar K\sqrt{N_S}c_\Gamma^{-2}\sum_j\|S_{0,j}-\Gamma_{j,h}\|=O_{\P}((nh^d)^{-1/2}),
\end{align*}
where the order of $\Delta_n$ follows from Lemma \ref{lemma weights}(b). Since also $|w_{ih}|+|v_i|\leq C(nh^d)^{-1}\1[\|\bu_i\|\leq1]$, it follows that, with $Q_n^v:=nh^d\sum_iv_i^2$,
\begin{align*}
    |Q_n-Q_n^v|\leq C\Delta_nN_h/(nh^d)=o_{\P}(1)\qquad\text{on }\mathcal E_n.
\end{align*}

\smallskip
\noindent\textbf{Step 2.} \textit{Concentration.} The sum $Q_n^v=(nh^d)^{-1}\sum_ig_h(\bu_i)^2$ has mean $Q_h:=\int g_h(\bu)^2f_{\s}(\s_0+h\bu)\,d\bu$ and variance at most
\begin{align*}
    \frac{n\E g_h(\bu_1)^4}{(nh^d)^2}\leq\frac{C_g^4C_{\s}v_d}{nh^d}\to0,
\end{align*}
and hence $Q_n^v=Q_h+o_{\P}(1)$.

\smallskip
\noindent\textbf{Step 3.} \textit{Limit of $Q_h$.} Since $f_{\s}$ is bounded and continuous at $\s_0$, dominated convergence gives
\begin{align*}
    \Gamma_{j,h}=\int K(\bu)\1[\bu\in\mathbb H_j]\r_S\r_S^\top f_{\s}(\s_0+h\bu)\,d\bu\to f_{\s}(\s_0)\Gamma_j.
\end{align*}
By Lemma \ref{lemma weights}(a), $\lambda_{\min}(\Gamma_{j,h})\geq c_\Gamma$ for all small $h$, so $\lambda_{\min}(f_{\s}(\s_0)\Gamma_j)\geq c_\Gamma$, $\Gamma_j$ is positive definite, and $\Gamma_{j,h}^{-1}\to f_{\s}(\s_0)^{-1}\Gamma_j^{-1}$. Hence $g_h(\bu)\to f_{\s}(\s_0)^{-1}g(\bu)$ for every $\bu$, and dominated convergence with the bound $C_g^2C_{\s}\1[\|\bu\|\leq1]$ gives
\begin{align*}
    Q_h\to f_{\s}(\s_0)^{-2}f_{\s}(\s_0)\int g^2=Q.
\end{align*}
For positivity, let $E:=\{\bu:\|\bu\|\leq r_K,\bu\in\mathbb H_1\}$, whose Lebesgue measure is $v_dr_K^d/2$, and $\mathbf a_1:=\Gamma_1^{-1}\e_0\neq\mathbf 0$. On $E$, $g=K\mathbf a_1^\top\r_S$ and $K\geq c_K$, so Lemma \ref{lemma poly} gives
\begin{align*}
    \int g^2\geq c_K^2\|\mathbf a_1\|^2c_{\mathrm{poly}}>0.
\end{align*}
Combining Steps 1--3 and $\P(\mathcal E_n)\to1$ yields $Q_n\xrightarrow{\P}Q\in(0,\infty)$.

\newpage
\section{Inverse Moments and Regional Shocks}
\label{app inverse}
\setcounter{equation}{0}
\renewcommand\theequation{\thesection.\arabic{equation}}
\renewcommand\theHequation{\thesection.\arabic{equation}}
\setcounter{lemma}{0}
\renewcommand\thelemma{\thesection.\arabic{lemma}}
\renewcommand\theHlemma{\thesection.\arabic{lemma}}
\setcounter{proposition}{0}
\renewcommand\theproposition{\thesection.\arabic{proposition}}
\renewcommand\theHproposition{\thesection.\arabic{proposition}}

\subsection{Why the fourth-moment condition can fail}
\label{sec inverse problem}

Consider Example~\ref{ex shock GRD} with $f=(0,0)$, $c>0$ and $\zeta\sim N(0,1)$. On $\mathcal E_n'$, the regional shock adds $c\zeta$ to $A_n$ and leaves all local residuals unchanged. We show why the fourth-moment condition of Theorem~\ref{prop DA GRD} can fail for \eqref{eq sd ind GRD} even in this Gaussian model.

Suppose exactly $N_S$ treated units and $N_S+1$ control units fall in $B(\s_0,r_Kh)$, with no other units in $B(\s_0,h)$. By Assumptions~\ref{as design GRD}(i) and~\ref{as geometry GRD}, this event has positive probability for every sufficiently large $n$. Almost surely, any $N_S$ rows of either local polynomial design matrix are linearly independent. Indeed, by linear independence of the monomials, the corresponding determinant is a nonzero polynomial in the coordinates of the locations, which have a joint density.

The treated fit interpolates. On the control side, fitting $N_S$ coefficients to $N_S+1$ observations in the window leaves one residual degree of freedom. The control residual vector in the window is thus a rank-one linear transformation of the Gaussian control errors. On this event, conditionally on $\Sn$,
\begin{align*}
    \sdind^2=C(\Sn)U^2,\qquad U\sim N(0,1),
\end{align*}
where $C(\Sn)>0$ almost surely. To see why, suppose one of the $N_S+1$ control residuals vanishes. The weighted normal equations and linear independence of the remaining $N_S$ rows then force all $N_S+1$ residuals to vanish. Thus every control residual in the window is a nonzero multiple of $U$, and the control weights sum to $-1$.

Given the locations and the control errors, the variance of $A_n$ is
\begin{align*}
    v(\Sn):=\sigma^2nh^d\sum_{i:\,\s_i\in A}w_{ih}^2+c^2.
\end{align*}
Since $U$ is determined by the locations and the control errors, Jensen's inequality and iterated expectations give, for $j=1,2$,
\begin{align*}
    \E_{f,c}\Big[\Big(\frac{A_n}{\sdind}\Big)^{2j}\,\Big|\,\Sn\Big]
    \geq\Big\{\frac{v(\Sn)}{C(\Sn)}\Big\}^j\E_{f,c}[U^{-2j}\mid\Sn]=\infty.
\end{align*}
The unconditional second and fourth moments are therefore infinite, even if a positive value is assigned to \eqref{eq sd ind GRD} whenever it vanishes. The same calculation applies when $c=0$, since the treated weights sum to one.

The difficulty arises when the sampling locations leave too few residual degrees of freedom in the local polynomial fit. In the configuration above,
\begin{align*}
    \lambda_{\min}(S_{0,1})\leq\e_0^\top S_{0,1}\e_0\leq\frac{\bar K N_S}{nh^d}\longrightarrow0.
\end{align*}
Thus this configuration lies in $\mathcal E_n^c$ for all sufficiently large $n$. We therefore restrict the moment conditions to $\mathcal E_n$ and establish the coverage results under the original sampling law.

\filbreak
\subsection{A coupling of the two sampling laws}
\label{sec inverse coupling}

As in Section~\ref{sec model}, we view the indexed sample
\begin{align*}
    \Dn:=\{(\s_i,Y_i)\}_{i=1}^n
\end{align*}
as a random vector taking values in $\mathcal X_n:=(\cube\times\R)^n$. Recall from Lemma~\ref{lemma weights}(c) that
\begin{align*}
    N_h&:=\#\{i\leq n:\|\s_i-\s_0\|\leq h\},\\
    \mathcal E_n&:=\{\lambda_{\min}(S_{0,j})\geq c_\Gamma/2,\ j=1,2\}
    \cap\{N_h\leq 2C_{\s}v_dnh^d\}.
\end{align*}
Since $\mathcal E_n\in\Sn$ and $\P(\mathcal E_n)\to1$, for all sufficiently large $n$ we can define
\begin{align*}
    \P^{\mathcal E}(\cdot):=\P(\cdot\mid\mathcal E_n),\qquad
    \E^{\mathcal E}[\cdot]:=\E[\cdot\mid\mathcal E_n].
\end{align*}
We use the same superscript on $\P_{f,c}$ and $\E_{f,c}$ in Example~\ref{ex shock GRD}. When the underlying errors or the auxiliary randomization enter the argument, we use the same notation for the corresponding joint laws and expectations.

The following lemma constructs a random sample vector whose distribution under $\P$ coincides with the conditional distribution of $\Dn$ given $\mathcal E_n$. The two random vectors agree with probability approaching one at an exponential rate. This allows us to transfer coverage results obtained under $\P^{\mathcal E}$ to the original sampling law $\P$.

\begin{lemma}[Coupling]
\label{lemma inverse coupling}
Suppose Assumptions~\ref{as design GRD}(i) and~\ref{as geometry GRD} hold, $h\to0$ and $nh^d\to\infty$. For all sufficiently large $n$, there exists, on an extension of the underlying probability space, an $\mathcal X_n$-valued random vector
\begin{align*}
    \Dn^{\mathcal E}:=\{(\s_i^{\mathcal E},Y_i^{\mathcal E})\}_{i=1}^n
\end{align*}
such that, for every Borel set $H\subseteq\mathcal X_n$,
\begin{align*}
    \P(\Dn^{\mathcal E}\in H)=\P^{\mathcal E}(\Dn\in H),
\end{align*}
and, for some fixed $C_1,C_2>0$,
\begin{align}
\label{eq inverse coupling}
    \P(\Dn^{\mathcal E}\neq\Dn)=\P(\mathcal E_n^c)\leq C_1\exp(-C_2nh^d).
\end{align}
Moreover, let $\mathbf Z_m:=(Z_1,\ldots,Z_m)^\top$ consist of independent standard normal random variables and be independent of $(\Dn,\Dn^{\mathcal E})$, where the integer $m\geq1$ may depend on $n$. Then, for every event $ \mathcal B\in\sigma(\Dn,\mathbf Z_m)$, we have
\begin{align}
\label{eq inverse probability}
    \big|\P(\mathcal B)-\P^{\mathcal E}(\mathcal B)\big|\leq C_1\exp(-C_2nh^d).
\end{align}
\end{lemma}

\filbreak
\subsubsection*{Proof of Lemma \ref{lemma inverse coupling}}
\noindent\textbf{Step 1.} \textit{Probability of $\mathcal E_n^c$.} As in Lemma~\ref{lemma weights}(b), write $(S_{0,j})_{kl}=(nh^d)^{-1}\sum_{i=1}^n\xi_i$ with independent $\xi_i$ satisfying
\begin{align*}
    |\xi_i|\leq\bar K\1[\|\bu_i\|\leq1],\qquad
    \sum_{i=1}^n\mathrm{Var}(\xi_i)\leq\bar K^2C_{\s}v_dnh^d.
\end{align*}
Since $\E S_{0,j}=\Gamma_{j,h}$ and $|\xi_i-\E\xi_i|\leq2\bar K$, Bernstein's inequality gives, for $t>0$,
\begin{align*}
    \P\big(|(S_{0,j}-\Gamma_{j,h})_{kl}|>t\big)
    \leq2\exp\Big\{-\frac{t^2nh^d}{2\bar K^2C_{\s}v_d+4\bar Kt/3}\Big\}.
\end{align*}
For an $N_S\times N_S$ matrix $\M$, $\|\M\|\leq N_S\max_{k,l}|\M_{kl}|$. Setting $t=c_\Gamma/(2N_S)$ and taking a union bound over the entries and the two sides gives
\begin{align*}
    \P\Big(\max_{j=1,2}\|S_{0,j}-\Gamma_{j,h}\|>c_\Gamma/2\Big)
    \leq C_1\exp(-C_2nh^d).
\end{align*}
On the complement, Lemma~\ref{lemma weights}(a) and Weyl's inequality give $\min_{j=1,2}\lambda_{\min}(S_{0,j})\geq c_\Gamma/2$.

Since $N_h$ is binomial with mean at most $C_{\s}v_dnh^d$, Bernstein's inequality also gives
\begin{align*}
    \P(N_h>2C_{\s}v_dnh^d)\leq\exp(-3C_{\s}v_dnh^d/8).
\end{align*}
Combining the bounds gives the inequality in \eqref{eq inverse coupling} with constants independent of $f$.

\smallskip
\noindent\textbf{Step 2.} \textit{Construction of the coupled random sample vector.} Equip $\mathcal X_n$ with the Borel probability measure $H\mapsto\P^{\mathcal E}(\Dn\in H)$, take its product with the original probability space, and write $\P$ also for the product measure. We retain $\Dn$ on the original factor and let $\Dn^*$ be the coordinate on $\mathcal X_n$, so that $\Dn^*$ is independent of $\Dn$ and, for every Borel set $H\subseteq\mathcal X_n$,
\begin{align*}
    \P(\Dn^*\in H)=\P(\Dn\in H\mid\mathcal E_n).
\end{align*}
With $\mathcal E_n$ determined by the locations in the original sample, define
\begin{align*}
    \Dn^{\mathcal E}:=
    \begin{cases}
        \Dn&\text{on }\mathcal E_n,\\
        \Dn^*&\text{on }\mathcal E_n^c.
    \end{cases}
\end{align*}
Since $\mathcal E_n\in\sigma(\Dn)$ and $\Dn^*$ is independent of $\Dn$, for every Borel set $H\subseteq\mathcal X_n$,
\begin{align*}
    \P(\Dn^{\mathcal E}\in H)
    &=\P(\Dn\in H,\mathcal E_n)+\P(\Dn^*\in H,\mathcal E_n^c)\\
    &=\P^{\mathcal E}(\Dn\in H)\P(\mathcal E_n)
      +\P^{\mathcal E}(\Dn\in H)\P(\mathcal E_n^c)\\
    &=\P^{\mathcal E}(\Dn\in H).
\end{align*}
The two vectors agree on $\mathcal E_n$, while on $\mathcal E_n^c$ the locations in $\Dn$ violate at least one of the defining conditions and those in $\Dn^*$ satisfy both almost surely. Hence
\begin{align*}
    \P(\Dn^{\mathcal E}\neq\Dn)=\P(\mathcal E_n^c).
\end{align*}
Together with Step~1, this proves \eqref{eq inverse coupling}.

\smallskip
\noindent\textbf{Step 3.} \textit{Events involving the auxiliary Gaussian randomization.} For $\mathcal B\in\sigma(\Dn,\mathbf Z_m)$, there exists a Borel set $H\subseteq\mathcal X_n\times\R^m$ such that
\begin{align*}
    \mathcal B=\{(\Dn,\mathbf Z_m)\in H\}.
\end{align*}
Since $\mathbf Z_m$ is independent of $(\Dn,\Dn^{\mathcal E})$ and $\mathcal E_n\in\sigma(\Dn)$, conditioning on $\mathcal E_n$ leaves the distribution of $\mathbf Z_m$ and its independence of $\Dn$ unchanged. Step~2 therefore gives
\begin{align*}
    \P^{\mathcal E}(\mathcal B)=\P\big((\Dn^{\mathcal E},\mathbf Z_m)\in H\big).
\end{align*}
Using the same realization of $\mathbf Z_m$ for both random sample vectors, we obtain
\begin{align*}
    \big|\P(\mathcal B)-\P^{\mathcal E}(\mathcal B)\big|
    &\leq\E\big|\1[(\Dn,\mathbf Z_m)\in H]-\1[(\Dn^{\mathcal E},\mathbf Z_m)\in H]\big|\\
    &\leq\P(\Dn^{\mathcal E}\neq\Dn)\\
    &\leq C_1\exp(-C_2nh^d),
\end{align*}
where the last inequality follows from \eqref{eq inverse coupling}. This proves \eqref{eq inverse probability} and finishes the proof.

\par\smallskip
In particular, the auxiliary Gaussian randomization in \eqref{eq noise DA GRD} and \eqref{eq noise small GRD} can be generated from the same vector of independent standard normal random variables by setting, respectively,
\begin{align*}
    G_{in}^{\mathrm{DA}}=\sdDA Z_i,\qquad
    G_{in}^{(\kappa)}=\sqrt\kappa\,\sdDA Z_i,\qquad i=1,\ldots,\mnDA.
\end{align*}
Consequently, the coverage events of \eqref{eq CI recover DA GRD} and \eqref{eq CI small GRD} belong to $\sigma(\Dn,\mathbf Z_{\mnDA})$, and \eqref{eq inverse probability} applies directly to their coverage probabilities.

\subsection{Localization of the moment conditions}
\label{sec inverse localization}

Lemma~\ref{lemma inverse coupling} allows us to impose the moment conditions under $\P^{\mathcal E}$ while retaining the coverage conclusions under $\P$. An event of exponentially small probability can make an inverse moment infinite, as in Section~\ref{sec inverse problem}, whereas its contribution to a coverage probability is at most its probability.

For a studentizer $\sdDA$ that is positive $\P^{\mathcal E}$-a.s.\ for all sufficiently large $n$, write
\begin{align}
\label{eq inverse M2}
    M_{2,\mathcal E}(\sdDA):=\lim_{n\to\infty}\E^{\mathcal E}\Big[\Big(\frac{A_n}{\sdDA}\Big)^2\Big]
\end{align}
whenever the limit exists. This is the counterpart of \eqref{eq M2 GRD} under $\P^{\mathcal E}$. If $(A_n/\sdDA)^2$ is uniformly integrable under $\P$, the two limits agree whenever either exists. Indeed, $\P(\mathcal E_n)\to1$ by \eqref{eq inverse coupling}, and uniform integrability implies
\begin{align*}
    \E\Big[\Big(\frac{A_n}{\sdDA}\Big)^2\1[\mathcal E_n^c]\Big]\longrightarrow0.
\end{align*}

The intervals are computed as in \eqref{eq CI recover DA GRD} and \eqref{eq CI small GRD}. The practitioner need not know $c_\Gamma$ or $C_{\s}$, or determine whether $\mathcal E_n$ occurs. Any measurable convention for reporting the interval when the local fits or the studentizer are undefined or the studentizer vanishes gives the same asymptotic results below.

\filbreak
\begin{proposition}[Localized moment conditions]
\label{prop inverse localization}
Suppose Assumptions~\ref{as design GRD}--\ref{as smoothness GRD} hold and let $h=c_hn^{-1/(2S+d)}$. In each part, require the studentizers to be positive $\P^{\mathcal E}$-a.s.\ for all sufficiently large $n$. Retain the other conditions of the respective results except as specified below.
\begin{itemize}
    \item[(i)] (Theorem~\ref{prop DA GRD} and Corollary~\ref{corollary DA GRD}) The unconditional coverage expansion in Theorem~\ref{prop DA GRD} holds with its fourth-moment condition replaced by
    \begin{align}
    \label{eq inverse fourth}
        \sup_{n\geq n_0}\sup_{f\in\F}\E^{\mathcal E}\Big[\Big(\frac{A_n}{\sdDA}\Big)^4\Big]<\infty
    \end{align}
    for some integer $n_0$, and with $\E$ in $\mathbf{CE}_{\mathrm{lead}}$ replaced by $\E^{\mathcal E}$. The order of $\mathbf{CE}_{\mathrm{remainder}}$ is unchanged. If \eqref{eq inverse fourth} holds for both studentizers, Corollary~\ref{corollary DA GRD} holds with $M_2$ replaced throughout by $M_{2,\mathcal E}$.
    \item[(ii)] (Theorems~\ref{th ln selection} and~\ref{th small ln} and Remark~\ref{rem rate recovery}) The asymptotic coverage bounds in Theorem~\ref{th ln selection}(ii)--(iii) and Theorem~\ref{th small ln}(i)--(ii) hold with $M_2$ replaced by $M_{2,\mathcal E}$. In particular, if
    \begin{align*}
        M_{2,\mathcal E}(\sdDA)\leq1,
    \end{align*}
    the solution $l^*$ of \eqref{eq ln problem} gives asymptotic coverage of at least $1-\alpha-\gamma$ for \eqref{eq CI recover DA GRD} and, when $\alpha\in(0,1/2)$, for \eqref{eq CI small GRD} with every fixed $\kappa\in(0,1]$ satisfying $\kappa\geq\kappa_0$ as defined in \eqref{eq kappa0}. If $\sdDA=O_{\P}(1)$, the radius is $O_{\P}(n^{-S/(2S+d)})$ as in Remark~\ref{rem rate recovery}. This part does not require \eqref{eq inverse fourth}.
\end{itemize}
\end{proposition}

\subsubsection*{Proof of Proposition \ref{prop inverse localization}}

\smallskip
\noindent\textbf{Step 1.} \textit{Part (i).} Since $\mathcal E_n\in\Sn$, conditioning on $\mathcal E_n$ leaves the law of the injected noise given $\Dn$ unchanged. As in the proof of Theorem~\ref{prop DA GRD}, let
\begin{align*}
    \delta:=\Big(\frac{\mnDA}{nh^d}\Big)^{1/2}\frac{A_n}{\sdDA},\qquad
    x:=\cv_{1-\alpha}\big(1/\sqrt{\lnDA}\big).
\end{align*}
On $\mathcal E_n$, conditionally on $\Dn$, the coverage probability of \eqref{eq CI recover DA GRD} equals $\Phi(x-\delta)+\Phi(x+\delta)-1$. Applying \eqref{eq Phi expansion} and taking expectations under $\P^{\mathcal E}$ gives
\begin{align*}
    &\P^{\mathcal E}\big(\theta(\s_0)\in\mathbf{CI}_{\mathrm{recover}}^{\mathrm{DA}}(\alpha)\big)\\
    &\qquad=2\Phi(x)-1-x\phi(x)\frac{\mnDA}{nh^d}\E^{\mathcal E}\big(A_n/\sdDA\big)^2+O\Big(\frac{(\mnDA)^2}{(nh^d)^2}\Big),
\end{align*}
uniformly in $f$ by \eqref{eq inverse fourth}, where the second moment is also bounded uniformly in $f$ by the Cauchy--Schwarz inequality.

Applying Lemma~\ref{lemma folded}(a) to $2\Phi(x)-1$ and $x\phi(x)$ and \eqref{eq inverse probability} to the coverage event gives
\begin{align*}
    &\P\big(\theta(\s_0)\in\mathbf{CI}_{\mathrm{recover}}^{\mathrm{DA}}(\alpha)\big)\\
    &\quad=1-\alpha+\frac{\za\phi(\za)}{\lnDA}
    \Big[1-\frac{\mnDA\lnDA}{nh^d}\E^{\mathcal E}\big(A_n/\sdDA\big)^2\Big]\\
    &\qquad\quad+O\Big(\frac{1}{(\lnDA)^2}+\frac{\mnDA}{nh^d\,\lnDA}+\frac{(\mnDA)^2}{(nh^d)^2}+\exp(-C_2nh^d)\Big).
\end{align*}
Since $\mnDA=\lfloor nh^d/\lnDA\rfloor+1\to\infty$, we have $\lnDA=o(nh^d)$ and consequently
\begin{align*}
    \exp(-C_2nh^d)=o\big((\lnDA)^{-2}\big),
\end{align*}
so the unconditional expansion retains the remainder order in Theorem~\ref{prop DA GRD}.

For Corollary~\ref{corollary DA GRD}, take $\lnDA=l_n$ and $\mnDA=m_n$. Subtracting the two expansions gives
\begin{align*}
    &\P\big(\theta(\s_0)\in\mathbf{CI}_{\mathrm{recover}}^{\mathrm{DA}}(\alpha)\big)
    -\P\big(\theta(\s_0)\in\mathbf{CI}_{\mathrm{recover}}^{\mathrm{ind}}(\alpha)\big)\\
    &\qquad=\za\phi(\za)\frac{m_n}{nh^d}
    \big\{M_{2,\mathcal E}(\sdind)-M_{2,\mathcal E}(\sdDA)+o(1)\big\},
\end{align*}
since $1/l_n\leq m_n/(nh^d)\to0$. When the difference of the two limits is strictly positive, the expression in braces exceeds half that difference for all sufficiently large $n$, which gives the inequality in Corollary~\ref{corollary DA GRD}.

\smallskip
\noindent\textbf{Step 2.} \textit{Part (ii).} Let $m=\lfloor nh^d/l^*\rfloor+1$ and, on $\mathcal E_n$, write
\begin{align*}
    X_n:=\Big(\frac{m}{nh^d}\Big)^{1/2}\frac{A_n}{\sdDA},\qquad
    M_n:=\frac{l^*m}{nh^d}\E^{\mathcal E}\big(A_n/\sdDA\big)^2.
\end{align*}
Then $\E^{\mathcal E}X_n^2=M_n/l^*$ and $M_n\to M_{2,\mathcal E}(\sdDA)$. Under $\P^{\mathcal E}$, $Z:=-m^{-1/2}\sum_{i=1}^m Z_i$ is still standard normal and independent of $X_n$ by Step~3 of the proof of Lemma~\ref{lemma inverse coupling}. Hence, with $\Lambda_\kappa$ as in the proof of Theorem~\ref{th small ln},
\begin{align*}
    \P^{\mathcal E}\big(\theta(\s_0)\in\mathbf{CI}_{\mathrm{small}}^{\mathrm{DA}}(\alpha,\kappa)\big)
    &=\P^{\mathcal E}\big(|X_n+\sqrt\kappa Z|\leq\cv_{1-\alpha}(1/\sqrt{l^*})\big)\\
    &\geq\Lambda_\kappa(M_n).
\end{align*}
For $\kappa=1$, the same argument applies to \eqref{eq CI recover DA GRD} for every $\alpha\in(0,1)$. Thus \eqref{eq inverse probability} and the continuity bound (F2) in the proof of Theorem~\ref{th small ln} give
\begin{align*}
    \liminf_{n\to\infty}\P\big(\theta(\s_0)\in\mathbf{CI}_{\mathrm{small}}^{\mathrm{DA}}(\alpha,\kappa)\big)
    \geq\Lambda_\kappa\big(M_{2,\mathcal E}(\sdDA)\big).
\end{align*}
If $M_{2,\mathcal E}(\sdDA)\leq1$, monotonicity in $M$ bounds the right-hand side below by $\Lambda_\kappa(1)$. For $\kappa=1$, we have $\Lambda_1(1)\geq1-\alpha-\gamma$ by \eqref{eq ln problem}, and for $\alpha\in(0,1/2)$ and every fixed $\kappa\in(0,1]$ with $\kappa\geq\kappa_0$, the same bound follows from \eqref{eq ln constraint kappa} and Theorem~\ref{th small ln}(ii).

Finally, on $\mathcal E_n$, \eqref{eq CI small GRD} gives
\begin{align*}
    \mathrm{radius}\big(\mathbf{CI}_{\mathrm{small}}^{\mathrm{DA}}(\alpha,\kappa)\big)
    =\sdDA(nh^d)^{-1/2}\sqrt{l^*}\,\cv_{1-\alpha}\big(1/\sqrt{l^*}\big)\{1+o(1)\}.
\end{align*}
Since $\P(\mathcal E_n)\to1$, the rate under $\P$ follows as in Remark~\ref{rem rate recovery}. This finishes the proof.

\paragraph{Finite-sample protection} Theorem~\ref{th small noise} uses the conditional law of the injected noise given $\Dn$. Since $\mathcal E_n$ is determined by $\Dn$, this law and the tolerance in \eqref{eq:small-protection GRD} are unchanged on $\mathcal E_n$. Under the original positivity condition of Theorem~\ref{th small noise}, its finite-sample conclusions hold as stated.

\paragraph{Verification for the studentizer in \eqref{eq sd ind GRD}} We now verify \eqref{eq inverse fourth} in Example~\ref{ex shock GRD}. On $\mathcal E_n$, a number of treated units of order $nh^d$ must carry weights of absolute value at least a fixed multiple of $(nh^d)^{-1}$. Fitting the local polynomial removes at most $N_S$ directions of variation from these units.

\begin{samepage}
\begin{lemma}[Inverse moments in Example~\ref{ex shock GRD}]
\label{lemma inverse moments}
Let the errors follow Example~\ref{ex shock GRD}. Suppose Assumptions~\ref{as design GRD}--\ref{as smoothness GRD} hold and let $h=c_hn^{-1/(2S+d)}$. For every fixed $c\geq0$, there exists an integer $n_0$ such that
\begin{align}
\label{eq inverse eighth}
    \sup_{n\geq n_0}\sup_{f\in\F}\E_{f,c}^{\mathcal E}\big(\sdind^{-8}\big)<\infty.
\end{align}
If $c=0$ or $\E|\zeta|^4<\infty$, then $\sdind$ satisfies \eqref{eq inverse fourth}.
\end{lemma}
\end{samepage}

\subsubsection*{Proof of Lemma \ref{lemma inverse moments}}

\smallskip
\noindent\textbf{Step 1.} \textit{Weights on the treated side.} We work on $\mathcal E_n$, where Lemma~\ref{lemma weights}(d) gives
\begin{align*}
    \sum_{i:\,\s_i\in A}w_{ih}=1,\qquad \max_i|w_{ih}|\leq\frac{C_W}{nh^d}.
\end{align*}
Let $a=(4C_{\s}v_d)^{-1}$ and define
\begin{align*}
    J_n:=\Big\{i:\s_i\in A\cap B(\s_0,h),\ |w_{ih}|\geq\frac{a}{nh^d}\Big\}.
\end{align*}
Since $N_h\leq 2C_{\s}v_dnh^d$, the sum of the absolute weights of the treated units outside $J_n$ is at most $aN_h/(nh^d)\leq1/2$. It follows that
\begin{align}
\label{eq inverse weights}
    \frac12\leq\sum_{i\in J_n}|w_{ih}|\leq\frac{C_W|J_n|}{nh^d},
    \qquad |J_n|\geq\frac{nh^d}{2C_W}.
\end{align}

\smallskip
\noindent\textbf{Step 2.} \textit{Inverse moments.} Let $X_{J_n}$ have rows $\r_S(\bu_i)^\top$, $i\in J_n$, and let
\begin{align*}
    \mathbf m_{J_n}:=(m_1(\s_i))_{i\in J_n},\qquad
    \mathbf g_{J_n}:=(g_i)_{i\in J_n},\qquad
    \widehat{\e}_{J_n}:=(\hat e_i)_{i\in J_n}.
\end{align*}
Let $P_{J_n}$ be the orthogonal projection onto the orthogonal complement of the column space of $[X_{J_n},\mathbf m_{J_n}]$. By \eqref{eq inverse weights}, for some fixed $b>0$ and all sufficiently large $n$,
\begin{align*}
    r_n:=\mathrm{rank}(P_{J_n})\geq|J_n|-N_S-1\geq bnh^d.
\end{align*}
The fitted values on $J_n$ lie in the column space of $X_{J_n}$, and so does the regional shock, since the first column of $X_{J_n}$ is the vector of ones. Hence
\begin{align*}
    P_{J_n}\widehat{\e}_{J_n}=P_{J_n}\mathbf g_{J_n}.
\end{align*}
By \eqref{eq sd ind GRD} and the definition of $J_n$,
\begin{align}
\label{eq inverse projection}
    \begin{aligned}
        \sdind^2&=nh^d\sum_iw_{ih}^2\hat e_i^2\\
        &\geq\frac{a^2}{nh^d}\|\widehat{\e}_{J_n}\|^2
        \geq\frac{a^2}{nh^d}\|P_{J_n}\mathbf g_{J_n}\|^2.
    \end{aligned}
\end{align}
For each fixed $f$, the projection $P_{J_n}$ is determined by the locations, so conditionally on $\Sn$ and $\zeta$,
\begin{align*}
    \sigma^{-2}\|P_{J_n}\mathbf g_{J_n}\|^2\sim\chi^2_{r_n}.
\end{align*}
In particular, $\sdind>0$ almost surely on $\mathcal E_n$ for all sufficiently large $n$. For $r_n>8$, the inverse fourth moment of a $\chi^2_{r_n}$ variable and \eqref{eq inverse projection} give
\begin{align}
\label{eq inverse conditional}
    \E_{f,c}\big[\sdind^{-8}\mid\Sn,\zeta\big]
    \leq\frac{(nh^d)^4}{a^8\sigma^8(r_n-2)(r_n-4)(r_n-6)(r_n-8)}
    \leq C
\end{align}
on $\mathcal E_n$, uniformly in $f$ and $n$. Taking expectations given $\mathcal E_n$ proves \eqref{eq inverse eighth}.

\filbreak
\smallskip
\noindent\textbf{Step 3.} \textit{Fourth moment of the studentized estimation error.} On $\mathcal E_n$, \eqref{eq A rep} gives
\begin{align*}
    A_n=(nh^d)^{1/2}B_h+(nh^d)^{1/2}\sum_iw_{ih}g_i+c\zeta.
\end{align*}
By \eqref{eq B bias bound},
\begin{align*}
    \sup_{f\in\F}(nh^d)^{1/2}|B_h|
    \leq 2C_WM_Sc_h^{(2S+d)/2}\rho_S(h)\to0.
\end{align*}
Conditionally on $\Sn$ and $\zeta$, the middle term is $N(0,\sigma^2Q_n)$, with $Q_n\leq C_W$ by Lemma~\ref{lemma weights}(d). Thus, on $\mathcal E_n$,
\begin{align*}
    \big\{\E_{f,c}[A_n^8\mid\Sn,\zeta]\big\}^{1/2}
    \leq C(1+c^4|\zeta|^4).
\end{align*}
By the conditional Cauchy--Schwarz inequality and \eqref{eq inverse conditional},
\begin{align*}
    \E_{f,c}\Big[\Big(\frac{A_n}{\sdind}\Big)^4\,\Big|\,\Sn,\zeta\Big]
    &\leq\big\{\E_{f,c}[A_n^8\mid\Sn,\zeta]\big\}^{1/2}
    \big\{\E_{f,c}[\sdind^{-8}\mid\Sn,\zeta]\big\}^{1/2}\\
    &\leq C(1+c^4|\zeta|^4).
\end{align*}
The bound is uniform in $f$, and since $\zeta$ is independent of $\mathcal E_n$, taking expectations given $\mathcal E_n$ proves \eqref{eq inverse fourth} when $c=0$ or $\E|\zeta|^4<\infty$. This finishes the proof.
\end{document}